\documentclass[aps,prd,superscriptaddress,showpacs,nofootinbib,amsfonts,amssymb,amsmath,notitlepage,balancelastpage,floatfix,10pt]{revtex4-1}

\usepackage{graphicx}
\usepackage{wrapfig}
\usepackage{bm}
\usepackage{color}
\usepackage{comment}
\usepackage{xcolor}
\usepackage[normalem]{ulem}
\usepackage{hyperref}
\usepackage{mathrsfs}
\usepackage{mhchem}
\usepackage{booktabs}
\usepackage{xifthen}
\usepackage[nameinlink]{cleveref}
\hypersetup{
colorlinks=true,
citecolor=blue,
citebordercolor=red,
linktoc=all,
linkcolor=blue,
urlcolor=blue
}

\newcommand{\p}{\partial}

\newcommand{\al}[1]{\begin{align}#1\end{align}}
\newcommand{\nn}{\nonumber\\}

\newcommand{\df}{\text{d}}

\newcommand{\Tr}{{\rm Tr}\,}
\newcommand{\tr}{{\rm tr}\,}
\newcommand{\pmat}[1]{\begin{pmatrix}#1\end{pmatrix}}

\newcommand{\fn}[1]{\!\left(#1\right)}

\newbox{\ORCIDicon}
\sbox{\ORCIDicon}{\large
                 \includegraphics[width=0.8em]{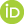}}

\begin{document}

\title{Asymptotic freedom in quantum pregeometry}

\author{Christof \surname{Wetterich}\,\href{https://orcid.org/0000-0002-2563-9826}{\usebox{\ORCIDicon}}\,}
\email{c.wetterich@thphys.uni-heidelberg.de}
\affiliation{Institut f\"ur Theoretische Physik, Universit\"at Heidelberg, Philosophenweg 16, 69120 Heidelberg, Germany}
\author{Masatoshi \surname{Yamada}\,\href{https://orcid.org/0000-0002-1013-8631}{\usebox{\ORCIDicon}}\,}
\email{m.yamada@kwansei.ac.jp}
\affiliation{Department of Physics and Astronomy, Kwansei Gakuin University, Sanda, Hyogo, 669-1330, Japan}

\date{\today}

\begin{abstract}
Yang-Mills pregeometry formulates a fundamental diffeomorphism invariant model as a Yang-Mills gauge theory coupled to vector matter fields.
In a euclidean setting the ``Lorentz" gauge group is $SO(4)$.
The metric and the Einstein-Hilbert action of general relativity emerge as an effective low energy theory.
Within a simple truncation of the functional renormalization flow, corresponding to a simple classical action for pregeometry, we find an ultraviolet fixed point with asymptotic freedom for the gauge coupling.
If this feature can be confirmed, Yang-Mills pregeometry would be a valid model of a quantum field theory for quantum gravity.
\end{abstract}

\maketitle

\section{Introduction}

Quantum gravity may be described as a quantum field theory for the metric or the vierbein if the running couplings are asymptotically safe~\cite{Hawking:1979ig,Reuter:1996cp,Souma:1999at}.
Asymptotic safety is based on an ultraviolet (UV) fixed point which renders a model nonperturbatively renormalizable, in contrast to the perturbative nonrenormalizability of quantum gravity~\cite{tHooft:1974toh,Goroff:1985sz,Goroff:1985th}.
By using modern functional renormalization group methods~\cite{Wetterich:1992yh,Morris:1993qb,Ellwanger:1993mw,Reuter:1993kw,Morris:1998da,Berges:2000ew,Aoki:2000wm,Bagnuls:2000ae,%
  Polonyi:2001se,Pawlowski:2005xe,Gies:2006wv,Delamotte:2007pf,Sonoda:2007av,Igarashi:2009tj,%
  Rosten:2010vm,Braun:2011pp,Dupuis:2020fhh} the evidence for the existence of such a UV fixed point has become rather convincing~\cite{Lauscher:2002sq,Codello:2006in,%
Falls:2013bv,Falls:2014tra,Falls:2017lst,Falls:2018ylp,Kluth:2020bdv,Kluth:2022vnq,%
Dietz:2012ic,Dietz:2013sba,%
DeBrito:2018hur,Ohta:2013uca,Ohta:2015zwa,%
Benedetti:2009rx,Benedetti:2009gn,Benedetti:2010nr,Groh:2011vn,%
Manrique:2010am,%
Donkin:2012ud,%
Christiansen:2012rx,Christiansen:2014raa,Christiansen:2016sjn,Christiansen:2017bsy,%
Eichhorn:2018akn,Eichhorn:2018ydy,%
Codello:2013fpa,Demmel:2014hla,Biemans:2016rvp,Gies:2016con,deBrito:2020rwu,deBrito:2020xhy,deBrito:2021pmw,%
Gonzalez-Martin:2017gza,Baldazzi:2021orb,Pawlowski:2020qer,Falls:2020qhj,Knorr:2021slg,%
Mitchell:2021qjr,Morris:2022btf,Sen:2021ffc,Saueressig:2023tfy,Becker:2024tuw,Kawai:2024rau,Kawai:2025wkp,Saueressig:2025ypi,Pawlowski:2025etp}.
This includes formulations based on the vierbein or the Einstein-Cartan variables~\cite{Daum:2010qt,Daum:2013fu,Harst:2012ni,Harst:2014vca,Harst:2015eha,Dona:2012am}.
For reviews see Refs.~\cite{Niedermaier:2006ns,Codello:2008vh,Reuter:2012id,Reuter:2019byg,Percacci:2017fkn,Eichhorn:2017egq,Eichhorn:2018yfc,Bonanno:2020bil,Pawlowski:2023gym}.
What has not yet been found is a simple microscopic or ``classical" action which defines the functional integral independently of the implicit definition as a solution of the functional flow.
This is by itself not a problem.
Many different microscopic actions can be attracted towards the scaling solution of asymptotic safety.
This is the usual universality for critical phenomena.
Some of these microscopic actions may be simple.
Not knowing them explicitly does not prevent the computation of macroscopic observables.

Nevertheless, knowledge of an explicit microscopic action would be of great value in many aspects.
It would open the way of investigating a proposed model by methods different from functional flow equations, for example by lattice simulation.
A microscopic action based on a Yang-Mills theory~\cite{Yang:1954ek} for the Lorentz gauge symmetry has been proposed in Refs.~\cite{Matsuzaki:2020qzf,Wetterich:2021ywr}.
Gauge theories of the Lorentz or Poincar\'e group have a long history~\cite{Utiyama:1956sy,Kibble:1961ba,Sciama:1964wt,Hehl:1976kj,Hayashi:1979wj,Percacci:1984ai,Wetterich:1984uc,Wetterich:2020cxq}, see Refs.~\cite{Peldan:1993hi,Blagojevic:2013xpa} for reviews.
In a euclidean setting one deals with an $SO(4)$ gauge theory coupled to a matter field in the vector representation.
The particular form of the couplings to the matter field implements diffeomorphism symmetry.
The quantum field theory for a Minkowski spacetime can be obtained by analytic continuation~\cite{Wetterich:2019qzx,Fehre:2021eob}.

The $SO(4)$ Yang-Mills theory for quantum gravity is a form of pregeometry.
The metric is not a fundamental object---it rather emerges in the ``low energy sector", typically for momenta of the order of the Planck mass and below.
Pregeometry uses fields different from the metric or the vierbein for the formulation of a fundamental theory.
It has a long history.
Pregeometry has taken many forms, ranging from the early scalar~\cite{Akama:1979tm,Akama:1981kq}, composite fields~\cite{Terazawa:1977xa,Akama:1978collective,Akama:1978unified,Kawati:1979md,Terazawa:1980vf,Maitiniyazi:2025pvv}, topological~\cite{Floreanini:1990cf,Akama:1990ur,Akama:1991np,Akama:1994ehj}, and Chern--Simons~\cite{Akama:1991pv} models to settings in which gravity emerges from a symmetry-breaking phase transition~\cite{Floreanini:1989hq,Percacci:1990wy,Floreanini:1991cw,Floreanini:1991gi,Floreanini:1993na,Floreanini:1994ypa,Floreanini:1995ie,Nesti:2007jz,Chkareuli:2011uc,Chkareuli:2017ufz,Chkareuli:2017nzo,Volovik:2021wut,Volovik:2023pcm,Maitiniyazi:2024zty}.
In particular, it has been suggested that a fundamental setting can be based on fermions \cite{Akama:1978pg,Amati:1981tu,Denardo:1986tf,Wetterich:2003wr,Hebecker:2003iw,Wetterich:2012ag}, see also Refs.~\cite{Diakonov:2011im,Vladimirov:2012vw}.

The question arises if such a model of pregeometry can define an ultraviolet complete quantum field theory.
This requires the presence of a UV fixed point for the functional renormalization flow of the model.
In this paper we address this issue for the diffeomorphism invariant Yang-Mills pregeometry~\cite{Akama:1981dk,Matsuzaki:2020qzf,Wetterich:2021ywr}, see Refs.~\cite{Wetterich:2021hru,Wetterich:2021cyp,Maitiniyazi:2023hts,Maitiniyazi:2026cuq} for related works in different models.
Within a simple truncation we find such a UV fixed point.
The gauge coupling of the $SO(4)$ gauge group is asymptotically free, with an anomalous dimension induced by the fluctuations of the matter fields which have a ``nonuniversal coupling" dictated by diffeomorphism symmetry.
(A UV completion by asymptotic freedom rather than by a nontrivial fixed point has been discussed before for higher-derivative gravity~\cite{Fradkin:1981hx,Fradkin:1981iu,Tseytlin:1981ks,Sen:2021ffc}.)
In this version of pregeometry we can formulate the functional integral with a rather simple microscopic action.
If the presence of the asymptotically free fixed point is found to be robust with respect to more extended truncations, our model could constitute a fundamental formulation of quantum gravity with a simple microscopic action.
The more familiar setting in terms of a metric and the Einstein-Hilbert action emerges in the low energy limit as a result of the flow away from the UV fixed point.
This is somewhat analogous to the emergence of mesons and hadrons from a more fundamental model for gluons and quarks.

\section{Overview}

The microscopic action of Yang-Mills quantum gravity contains a covariant kinetic term for the gauge fields $\tilde A_\mu{}^{mn}$ and four ``matter" vector fields $\tilde e_\mu{}^m$
\al{
S&=\int_x \left[ \frac{Z}{8} \tilde F_{\mu\nu mn} \tilde F_{\rho\sigma}{}^{mn} + \frac{Y}{4}\tilde D_\mu \tilde e_\nu{}^m \tilde D_{\rho} \tilde e_{\sigma m} \right] G^{\mu\nu\rho\sigma}\,,
\label{eq:UVaction}
}
with
\al{
G^{\mu\nu\rho\sigma} = \tilde e \, \tilde e_a{}^\mu \tilde e_b{}^\nu \tilde e_p{}^\rho  \tilde e_q{}^\sigma \delta^{ap}\delta^{bq}\,,
}
involving the inverse of $\tilde e_\mu{}^m$,
\al{
&\tilde e_m{}^\mu \tilde e_\mu{}^n=\delta^n_m\,,&
&\tilde e_\mu{}^m \tilde e_m{}^\nu = \delta_\mu^\nu\,.
}
We restrict the values of the vector fields such that the determinant $\tilde e=\det (\tilde e_\mu{}^m)$ is positive, $\tilde e>0$.
In consequence, the euclidean action $S$ is positive~\cite{Wetterich:2021ywr}, $S\geq 0$, and a functional integral based on $S$ is well defined if an appropriate regularization can be found.
Both the vector field $A_\mu$ and $\tilde e_\mu$ have the canonical dimension of mass such that $Z$ and $Y$ are dimensionless.
Correspondingly, $S$ is invariant under rescaling of coordinates and fields according to canonical dimension, $\tilde e_\mu{}^m \to \lambda \tilde e_\mu{}^m$, $\tilde A_\mu{}^{mn}\to \lambda \tilde A_\mu{}^{mn}$ and $x^\mu \to \lambda^{-1} x^\mu$.
Multiplicative rescaling of $\tilde e_\mu$ alone rescales $Y$ and one could set $Y=1$.
The covariant derivative $\tilde D_\mu$ and the field strength $F_{\mu\nu}$ take a standard form (see below) such that $S$ is invariant under $SO(4)$-gauge transformations. 
If we rescale $\tilde A_\mu$ in order to realize $Z=1$ the gauge field dependence in $\tilde D_\mu$ will contain the gauge coupling $g$, with 
\al{
g^2=1/Z\,.
}

Diffeomorphism symmetry is implemented by the particular form of $G^{\mu\nu\rho\sigma}$.
In the limit 
\al{
G^{\mu\nu\rho\sigma} = \delta^{\mu\rho}\delta^{\nu\sigma}\,,
\label{eq:tensorialstruc}
}
the action describes a Yang-Mills gauge theory with matter fields consisting of a vector field in the vector representation of $SO(4)$.
The gauge interaction takes the usual universal form, arising only from covariant derivatives.
For a diffeomorphism invariant setting $G^{\mu\nu\rho\sigma}$ involves the field $\tilde e_\mu{}^m$ and its inverse $\tilde e_m{}^\mu$.
The form \labelcref{eq:tensorialstruc} can be achieved for 
\al{
\tilde e_\alpha{}^a = \bar m \,\delta_\alpha{}^a\,,
\label{eq:tensorialstrucSimp}
}
with arbitrary $\bar m$.
For such values of the vector field the term $\sim Y$ in the action vanishes.
Then $S=0$ for $\tilde A_\mu=0$.
The choice \labelcref{eq:tensorialstrucSimp}, together with $\tilde A_\mu=0$, realizes a one-parameter family of absolute minima of $S$.
(By gauge and diffeomorphism transformations it extends to corresponding orbits of the symmetry group.)
We can include the limit $\bar m\to 0$, for which the value of $\tilde e_\mu{}^m$ vanishes. 
This limit is not trivial.

The field dependence of $G^{\mu\nu\rho\sigma}$ introduces additional interactions for the gauge fields.
They are not related to covariant derivatives and therefore do not take the universal form of the coupling of matter to gauge fields.
We may write the vector fields in the form 
\al{
\label{eq:etildeexpanded}
\tilde e_\mu{}^m = \bar m \, \delta_\mu^m + \frac{1}{2} \tilde H_\mu{}^m\,.
}
The expansion of $G^{\mu\nu\rho\sigma}$ generates terms involving $\tilde H/\bar m$, $\tilde H^2/\bar m^2$ etc.
Then the term $\sim Z$ in the action will induce a coupling of the form $\tilde F^2 \tilde H^2/\bar m^2$.
In perturbation theory loops involving the $\tilde H$ field are ultraviolet divergent.
For example, the graph
\al{
 \vcenter{\hbox{\includegraphics[width=24.9mm]{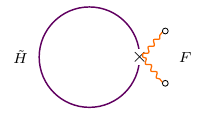}}}
 \label{eq:graphexample}
}
induces a contribution to $Z$ proportional to $\int_q (\bar m^2 q^2)^{-1}$, which amounts to a quadratically divergent momentum integral.
This makes it obvious that nonperturbative techniques, as the functional renormalization group, are needed for an investigation of Yang-Mills quantum gravity as a quantum field theory.
For the functional flow equations the momentum integrals are ultraviolet finite.
The graph \labelcref{eq:graphexample} will lead to a contribution $k\p_k Z \sim k^2/\bar m^2$, with $k$ the infrared cutoff scale (renormalization scale).
For $\bar m^2/k^2 \ll 1$ one sees the possible strong enhancement of the dependence of the gauge coupling $g^2=Z^{-1}$ on $k$.
Our investigation will reveal that these effects become actually dominant when $\bar m^2/k^2$ tends to zero.
For the investigation of an ultraviolet fixed point one employs dimensionless renormalized fields.
This corresponds to $\bar m^2\sim k^2$.
Contributions of the type \eqref{eq:graphexample} will lead to an anomalous dimension for the running of the gauge coupling.
This dominates the flow of $g^2$ for small $g^2$ and leads to asymptotic freedom for the gauge coupling.

It is our aim to compute the flowing action $\Gamma_k$ which becomes the quantum effective action in the limit of vanishing infrared cutoff $k\to 0$.
We will work in the truncation \labelcref{eq:UVaction}, where $S$ is replaced by $\Gamma_k$, and $Z$ and $Y$ become $k$-dependent.
In the presence of $k$ we have to deal with three mass scales: the squared momentum $q^2$, the squared mass $\bar m^2$ which characterizes the size of $\tilde e_\mu{}^m$, and the renormalization scale $k^2$.
The logarithmic flow of dimensionless couplings will depend on the dimensionless ratios $q^2/\bar m^2$ and $\bar m^2/k^2$.
The ``short distance behavior" for $q^2/\bar m^2\gg 1$ may differ from the ``long distance behavior" for $q^2/\bar m^2\ll 1$.
We will mainly investigate here the long distance behavior $q^2\ll \bar m^2$ for which external momenta are small as compared to $\bar m^2$.
The couplings $Z$ and $Y$ are defined correspondingly in a derivative expansion, corresponding to functions $Z(q^2/\bar m^2)$ and $Y(q^2/\bar m^2)$ in the limit $q^2/\bar m^2\to 0$.
(In a gauge invariant formulation one extends \cref{eq:UVaction} to terms of the form $FZF$, with $Z$ a function of covariant Laplacians.)
It is rather likely that the high momentum behavior of these functions differs substantially from the low momentum behavior.
For example, if the field dependence of $G^{\mu\nu\rho\sigma}$ becomes subleading in the short distance limit, we deal with a usual Yang-Mills theory with inverse propagators $\sim q^2$.

An expectation value of the vector field $\tilde e_\mu{}^m$ of the form \labelcref{eq:tensorialstrucSimp} amounts to a spontaneous breaking of the local gauge and diffeomorphism symmetry.
Only a global $SO(4)$ symmetry remains preserved---this corresponds to the global $SO(1,3)$ Lorentz symmetry after analytic continuation.
One will therefore classify the fluctuations into representations of this ``euclidean Lorentz group".
This will reveal a rather rich spectrum~\cite{Wetterich:2021ywr,Wetterich:2021hru}.
In particular, the gauge bosons acquire a mass $\sim \bar m$ due to a new type of ``Higgs mechanism".
The vector fields define a metric as a bilinear,
\al{
\tilde g_{\mu\nu} = \tilde e_\mu{}^m \tilde e_{\nu m}\,,
}
which carries the dimension of mass squared. For the expectation value \labelcref{eq:tensorialstrucSimp} it corresponds to flat space, $\tilde g_{\mu\nu}=\bar m^2\delta_{\mu\nu}$.
Dividing out the field value we can work with a dimensionless vector field and a dimensionless metric,
\al{
&e_\mu{}^m = \frac{\sqrt{Y}}{k}\,\tilde e_\mu{}^m\,,&
&g_{\mu\nu} = e_\mu{}^m e_{\nu m}\,.
\label{hateandhatg}
}
With a constraint $D_\nu e_\mu{}^m=0$ this plays the role of the vierbein in Cartan's formulation of general relativity.
The tensor $G^{\mu\nu\rho\sigma}$ takes the same form for $\tilde e_\mu{}^m$ or $e_\mu{}^m$.
Therefore, the term $\sim ZF^2$ remains the same under the replacement $\tilde e_\mu{}^m\to e_\mu{}^m$, while $Y$ is replaced by $k^2$.
The flow equations at fixed $e_\mu{}^m$ are related to the ones at fixed $\tilde e_\mu{}^m$ by a variable transformation.
Since $\sqrt{Y}/k$ depends on $k$, the flow at fixed $e_\mu{}^m$ corresponds to a trajectory in field space for $\tilde e_\mu{}^m$.

One starts with $\Gamma_k=S$ in the ultraviolet limit $k\to \infty$.
With very large (infinite) infrared cutoff $k$ no fluctuations are included.
As $k$ is lowered towards zero, the fluctuation effects are included stepwise.
This leads to a flow of $Z(k)$ and $Y(k)$.
In addition, the fluctuations will induce additional invariants, as
\al{
\Gamma_{k,R} = -\frac{\gamma}{2}\int_x \tilde e\,F_{\mu\nu mn} \tilde e^{m \mu} \tilde e^{n\nu}\,,
\qquad\qquad
M^2= \gamma\,\bar m^2 \,.
\label{eq:EHterm}
}
Containing only one derivative this invariant will dominate at long distances.
It will produce the Einstein-Hilbert action of general relativity, with $M$ the (reduced) Planck mass.
After analytic continuation a ground state with flat Minkowski space is stable provided ($g^2=Z^{-1}$)~\cite{Wetterich:2021ywr,Wetterich:2021cyp}
\al{
\frac{1}{1+g^2} < \frac{\gamma}{Y} < 1\,.
}
The precise form of the ``window of stability" may be influenced by terms not included in the simplest truncation of the term \labelcref{eq:UVaction,eq:EHterm}.
If the flow ends in the infrared in the stable region, one obtains a consistent low energy theory for general relativity.

\section{Quantum gravity as \texorpdfstring{$SO(4)$}{}-gauge theory}

The starting effective action is the truncation \labelcref{eq:UVaction},
\al{
\Gamma_k&=\int_x\,\tilde e\left[
\frac{Z}{8}\tilde F_{\mu\nu mn} \tilde F^{\mu\nu mn} 
+\frac{Y}{4} \tilde{D}_\mu \tilde e_\nu{}^m \tilde{D}^\mu \tilde e_m{}^\nu \right] \,,
\label{eq: starting effective action tilde}
}
where we have used the short-hand notation $\int_x =\int \df^4x$. The vector fields
$\tilde e_\mu{}^m$ carry the canonical dimension of mass, while the two couplings are
dimensionless and $k$-dependent, $Z=Z(k)$ and $Y=Y(k)$. They are the only running quantities of our
truncation, and the flow equations for $Z$ and $Y$ at fixed $\tilde e_\mu{}^m$ are the primary
objects of this work.

The determinant $\tilde e$ can be written as 
\al{
\tilde e = \det \fn{\tilde e_\mu {}^m}
= \frac{1}{4!}\epsilon^{\mu\nu\alpha\beta} \tilde e_\mu{}^m \tilde e_\nu{}^n \tilde e_\alpha{}^a \tilde e_\beta{}^b\epsilon_{mnab} \,.
}

The field strength $\tilde F_{\mu\nu}{}^{m}{}_{n}$ and the covariant derivatives are given respectively by
\al{
&\tilde F_{\mu\nu}{}^m{}_n = \p_\mu \tilde A_{\nu}{}^m{}_n -\p_\nu \tilde A_{\mu}{}^m{}_n + [\tilde A_\mu, \tilde A_\nu]^m{}_n\,,\\[2ex]
&\tilde U_{\mu\nu}{}^m=\tilde{D}_\mu \tilde e_\nu{}^m = \p_\mu \tilde e_\nu{}^m - \widetilde\Gamma_{\mu\nu}{}^\rho \tilde e_\rho{}^m +  \tilde A_\mu{}^m{}_n \tilde e_\nu{}^n
=\left( \omega_{\mu n}{}^{m} + \tilde A_\mu{}^m{}_n\right)  \tilde e_\nu{}^n\,.
}
They involve the gauge fields $\tilde A_\mu{}^{m}{}_n=(A_\mu^i\Sigma^i)^m{}_n$ with $\Sigma^i$ being $SO(4)$ generators and $[\tilde A_\mu, \tilde A_\nu]^m{}_n=\tilde A_{\mu}{}^{mk} \tilde A_{\nu kn} - \tilde A_{\nu}{}^{mk} \tilde A_{\mu kn}$. We raise greek indices with
\al{
&\tilde g^{\mu\nu} = \tilde e_m{}^\mu \tilde e_n{}^\nu \delta^{mn}\,,&
& \tilde e_m{}^\mu \tilde e_\mu{}^n =\delta_m^n\,,
}
and latin indices with $\delta^{mn}$.
The spacetime connection is defined by 
\al{
\widetilde\Gamma_{\mu \nu \rho}&= \frac{1}{2}\Big[ \tilde e_{\mu m}(\p_\nu \tilde e_\rho{}^m -\p_\rho \tilde e_\nu{}^m) + \tilde e_{\nu m} (\p_\mu \tilde e_\rho{}^m - \p_\rho \tilde e_\mu{}^m) 
+ \tilde e_{\rho m} (\p_\mu \tilde e_\nu{}^m + \p_\nu \tilde e_\mu{}^m) \Big]\,,
}
while the spin connection reads
\al{
\omega_{\mu \nu\rho} &= \tilde e_{\rho m}\p_\mu \tilde e_\nu{}^m - \widetilde\Gamma_{\mu\nu\rho} \nn
&= \frac{1}{2}\Big[ \tilde e_{\mu m}(\p_\rho \tilde e_\nu{}^m-\p_\nu \tilde e_\rho{}^m ) + \tilde e_{\nu m} (\p_\rho \tilde e_\mu{}^m - \p_\mu \tilde e_\rho{}^m )
+ \tilde e_{\rho m} (\p_\mu \tilde e_\nu{}^m - \p_\nu \tilde e_\mu{}^m) \Big]\,.
}

\section{Simplified flow equation}

To derive the flow equations for $Z$ and $Y$, we employ the simplified version of the functional renormalization group~\cite{Wetterich:2024sfe}.
Its form is given by
\al{
k\p_k \Gamma_k[\varphi] &= k^{6}\,\Tr\bigg\{ \Big(1-\frac{1}{2}E[\varphi]\Big)
\Big(\Gamma^{(2)}_R[\varphi]+k^2\Big)^{-3}\bigg\} + \delta_k \,,
\label{eq: simplified flow eq}
}
with renormalized second derivative of $\Gamma_k$
\al{
\Gamma^{(2)}_R[\varphi]= N^{-1}[\varphi]\,\Gamma^{(2)}_k[\varphi]\,\big(N^{T}\big)^{-1}[\varphi]\,,
}
and generalized anomalous dimension
\al{
E[\varphi]=-N^{-1}\p_t\big(N N^{T}\big)\big(N^T\big)^{-1}[\varphi]\,.
\label{eq: GammaR def}
}
Here $\varphi$ is a collective notation for the fields $\tilde A_\mu$ and $\tilde e_\mu$.
In our truncation $N[\varphi]$ does not depend on $\varphi$.
The factor $NN^T$ corresponds to the prefactor of the kinetic term for different field components, e.g., $Z$ for the gauge fields.
Correspondingly, $\Gamma_R^{(2)}$ is the second functional derivative of $\Gamma_k$, with the prefactors omitted.
Then $E[\varphi]$ is given by $\varphi$-independent anomalous dimensions of the different fields.
The measure contribution $\delta_k$ accounts for the regularization of the functional measure.
In a gauge fixed version it describes the contributions from gauge fluctuations and Faddeev-Popov ghosts.
It does not depend on the specific form of $\Gamma_k$.
This simple approximation permits the evaluation of the trace by heat kernel methods.

The simplified flow equation is an approximation to the exact functional flow equation~\cite{Wetterich:2024sfe}.
It preserves the gauge symmetries.
Thus $\Gamma_k$ remains a gauge-invariant functional for all $k$, both for the $SO(4)$ and diffeomorphism transformations.
It depends on the same fields as $S$, without a doubling into fluctuation and background fields.
This simplifies greatly the computations for our model of pregeometry which has a rather complex particle spectrum and interactions.
The validity of our approximation to the exact functional flow becomes questionable if the size of the anomalous dimensions becomes large.
For small anomalous dimensions we can consider $E[\varphi]$ as a correction to a lowest order approximation with $E[\varphi]=0$.

The flow equation \labelcref{eq: simplified flow eq} is a functional flow equation, with $\Gamma_k$ describing at every $k$ the dependence of the flowing action on arbitrary values of the fields $\varphi$.
We will extract flow equations for $Z$ and $Y$ by evaluating the flow equation for different field configurations.
The value of $\bar m$ in \cref{eq:etildeexpanded} sets an important scale.
One expects that the value of the coupling $g^2$ depends on $\bar m$.
(This is similar to the dependence of the gauge couplings in the standard model on the value of the Higgs field.)
We will therefore have to specify for which value of $\bar m$ the couplings are evaluated.
If $\bar m$ depends on $k$ the configuration \labelcref{eq:tensorialstrucSimp} denotes a $k$-dependent trajectory in the space of field configurations.

We will consider two field configurations.
The first takes $\tilde e_\mu{}^m=\bar m\delta_\mu^m$ with nonvanishing gauge field $\tilde A_\mu$.
The latter is chosen such that its field strength obeys
\al{
\label{eq:BGset}
\bar F_{\mu\nu ab} \bar F^{\rho\sigma}{}^{ab} =2\bar F^2 \left( \delta_{\mu\rho} \delta_{\nu \sigma } -\delta_{\mu\sigma} \delta_{\nu\rho} \right) \,.
}
For this, the kinetic term for the (background) gauge field becomes
\al{
\Gamma_F &=3Z\int_x\, \bar F^2\,,
}
while the kinetic term for the (background) vector fields becomes, for
$\tilde e_\mu{}^m=\bar m\,\delta_\mu^m$,
\al{
\Gamma_U&=\frac{Y\bar m^2}{4}\int_x\,
\bar A_\mu{}^{mn} \bar A^\mu{}_{mn}  \,.
}
A single power $\bar m^2$ of the field value remains: the determinant $\tilde e$ supplies
$\bar m^4$, the two covariant derivatives $\tilde D_\mu\tilde e_\nu{}^m$ and
$\tilde D^\mu\tilde e_m{}^\nu$ supply $\bar m$ and $\bar m^{-1}$, and raising the index $\mu$ with
$\tilde g^{\mu\nu}$ supplies $\bar m^{-2}$. 

The flow equations for $Z$ and $Y$ are extracted from these two terms. We evaluate $\p_t\Gamma_k$ on
this background and expand to second order in $\bar A_\mu{}^{mn}$, where it
contains the two invariants $\int_x\bar F^2$ and $\int_x{\mathcal A}^2$ with
${\mathcal A}^2=\bar A_\mu{}^{mn}\bar A^\mu{}_{mn}$. Comparing with $\Gamma_F$ and $\Gamma_U$ above, with $\p_t = k\p_k$, we extract
\al{
&\p_t Z=\frac{1}{3}\frac{\delta}{\delta \bar F^2}\big(\p_t\Gamma_k\big)\,,&
&\p_t Y=\frac{4}{\bar m^2}\,\frac{\delta}{\delta {\mathcal A}^2}\big(\p_t\Gamma_k\big)\,.
\label{eq: projections main}
}
The second projection is taken at fixed $\tilde e_\mu{}^m$, that is at fixed $\bar m$.
 
\Cref{eq:BGset} can be realized by the gauge field configuration, with $r^2=x^\mu x_\mu$,
\al{
\bar A_{\nu ab} =\frac{2}{c+r^2} x^\rho (\delta_{\rho a}\delta_{\nu b} -\delta_{\rho b} \delta_{\nu a})
= \sqrt{\frac{\bar F}{c}}x^\rho (\delta_{\rho a}\delta_{\nu b} -\delta_{\rho b} \delta_{\nu a})
\,,
}
where
\al{
\bar F= \frac{4c}{(c+r^2)^2}\,.
}
For this configuration the field strength is covariantly conserved 
\al{
D^\mu \bar F_{\mu\nu ab} =0\,.
\label{app: eq: DF zero}
}
One finds
\al{
\bar A_{\rho\nu\sigma} \bar A_\mu{}^{\nu\sigma} =\frac{8}{(c+r^2)^2} (r^2\delta_{\mu\rho} - x_\mu x_\rho)
=\frac{2\bar F}{c} (r^2\delta_{\mu\rho} - x_\mu x_\rho)
\,,
}
and
\al{
\bar A_{\mu\nu\sigma}\bar A^{\mu\nu\sigma} = \frac{24r^2}{(c+r^2)^2}
= \frac{6\bar Fr^2}{c}
\,.
}
The different dependence of these invariants on $r$ allows us to extract separately the flow equations for $Z$ and $Y$.
 
Our second configuration takes a gauge field $\bar A_\mu{}^{mn}=0$.
For $\bar A_\mu{}^{mn}=0$ the covariant derivative $\tilde U_{\mu\nu}{}^m$ involves the spin connection,
\al{
\Gamma_U\Big|_{\bar A=0}&= \frac{Y}{4}\int_x\,\tilde e\,\tilde g^{\mu\rho}\,
\omega_\mu{}^{mn}\,\omega_{\rho mn} \,.
\label{eq: GammaU A0}
}
A nonzero spin connection is realized for a configuration
\al{
&\tilde e_\mu{}^m = \bar m\,\delta_\mu^m + \frac{1}{2} \bar{\tilde H}^{\text{(A)}}_{\mu\nu}\delta^{m\nu}\,,&
&\bar{\tilde H}^{\text{(A)}}_{\mu\nu} = - \bar{\tilde H}^{\text{(A)}}_{\nu\mu}\,.
}
With $\omega_\mu{}^{mn}=\frac{1}{2\bar m}\p_\mu\bar{\tilde H}^{\text{(A)}mn}$ and
$\tilde e\,\tilde g^{\mu\rho}=\bar m^2\delta^{\mu\rho}$, \cref{eq: GammaU A0} reduces to
$\frac{Y}{16}\int_x\p_\mu\bar{\tilde H}^\text{(A)}_{\nu\rho}\p^\mu\bar{\tilde H}^{\text{(A)}\nu\rho}$. The spin
connection is invariant under a constant rescaling of the vector fields, so that here the field
value drops out, in contrast to $\Gamma_U$ above.
We expand the flow equation to second order in $\bar{\tilde H}^{\text{(A)}}_{\mu\nu}$, $\p_t\Gamma_k=\int_p{\mathcal C}(p^2)\,\bar{\tilde H}^\text{(A)}_{\nu\rho}(-p)\bar{\tilde H}^{\text{(A)}\nu\rho}(p)+\cdots$.
From there we extract the flow equation for $Y$ as
\al{
\p_t Y = 16\, \frac{\p {\mathcal C}}{\p p^2}\Big|_{p=0}\,.
\label{eq: ptm2 from H}
}
We present the flow equation for $Y$ according to this second field configuration in \Cref{app: sec: m2 from H}.

We need to compute the second functional derivative $\Gamma_k^{(2)}$ for these configurations.
For this purpose we split the fields into a background and fluctuations:
\al{
&\tilde e_\mu{}^m=  \bar m\,\bar e_\mu{}^m + \frac{1}{2}\tilde H_{\mu\nu} \bar e^{m\nu}\,,\\[1ex]
&\tilde A_{\mu}{}^m{}_n= \bar A_{\mu}{}^m{}_n + a_{\mu}{}^m{}_n\,.
}
Here, $\bar e_\mu{}^m$ and $\bar A_{\mu}{}^m{}_n$ are background matter vector and $SO(4)$-gauge fields, respectively. 
For the configuration $\bar e_\mu{}^m=\delta_\mu^m$ the background covariant derivative reads $\bar{D}_\mu \bar e_\nu{}^m = \bar  A_\mu{}^m{}_\nu$.
The fluctuation field $\tilde H_{\mu\nu}$ can be symmetrized and anti-symmetrized as follows:
\al{
&\tilde H^\text{(S)}_{\mu \nu}  = \tilde H_{(\mu \nu)} =\frac{\tilde H_{\mu \nu} +\tilde H_{\nu \mu} }{2}\,,&
&\tilde H^\text{(A)}_{\mu \nu}  = \tilde H_{[\mu \nu]} =\frac{\tilde H_{\mu \nu} - \tilde H_{\nu \mu} }{2}\,. 
\label{eq: antisymmetric component}
}
Only the ten components of $\tilde H^\text{(S)}_{\mu\nu}$ enter the metric linearly,
\al{
\tilde g_{\mu\nu}=\tilde e_\mu{}^m \tilde e_\nu{}^n\delta_{mn}
=\bar m^2\delta_{\mu\nu}+\bar m\,\tilde H^\text{(S)}_{\mu\nu}+\frac{1}{4}\tilde H_\mu{}^\rho \tilde H_{\nu\rho}\,.
}
The six components of $\tilde H^\text{(A)}_{\mu\nu}$ are the local-Lorentz directions of the
vierbein: an $SO(4)$ transformation with parameter $\epsilon_{\mu\nu}$ shifts
$\tilde H^\text{(A)}_{\mu\nu}\to \tilde H^\text{(A)}_{\mu\nu}-2\bar m\,\epsilon_{\mu\nu}$ and leaves
$\tilde H^\text{(S)}_{\mu\nu}$ invariant.
They are the Goldstone modes of the local $SO(4)$ broken by $\langle \tilde e_\mu{}^m\rangle$.
For $\bar m^2\neq0$ they are absorbed into the longitudinal part of $a_\mu{}^{mn}$, which thereby acquires a
mass of order $\bar m$. 
The symmetric part is split further as
\al{
\tilde H^\text{(S)}_{\mu \nu} = f_{\mu\nu} + l_{\mu\nu}\,,
}
where $f_{\mu\nu}$ is a transverse piece with $\p^\mu f_{\mu\nu}=0$, while $l_{\mu\nu}=\p_\mu\xi_\nu+\p_\nu\xi_\mu$ is a longitudinal piece 
which is the diffeomorphism gauge degree of freedom.
The gauge field fluctuations $a_\mu{}^{mn}$ decompose into a transverse part $a^T_\mu{}^{mn}$ and a longitudinal part $D_\mu\phi^{mn}$.
Instead of gauge fixing and ghosts we evaluate the flow directly for the $6+6+18=30$ physical fluctuations $(f_{\mu\nu},\tilde H^\text{(A)}_{\mu\nu},a^T_\mu{}^{mn})$, with the Jacobians of this decomposition contained in the measure term~\cite{Wetterich:2016ewc,Wetterich:2016qee}.
The Hessian in this field basis is displayed in \Cref{app: simplified flow}.

\section{Flow equation for $Z$ and $Y$}

This section displays and investigates the flow equations for the two couplings of our truncation,
$Z$, or equivalently the gauge coupling 
\al{
g^2=\frac{1}{Z}\,,
} 
and $Y$.
We focus on the result extracted from the configuration \labelcref{eq:tensorialstrucSimp} with nonzero $\bar A_\mu$.
The flow equations take a simple form in terms of the combination 
\al{
w=\frac{Y\bar m^2}{Zk^2}\,,
\label{eq: w def}
}
which compares the size of the vector field to the infrared cutoff.
They read
\al{
&\p_t Z=\Big(1-\frac{\eta_Z}{2}\Big){\mathcal I}_Z+\Big(1-\frac{\eta_Y}{2}\Big){\mathcal I}_m
+\big(\eta_Z-\eta_Y\big){\mathcal I}_\eta+\frac{1}{12\pi^2}\,,
\label{eq:flowZ}
}
and 
\al{
\p_t Y = \frac{g^2 Y}{w}\,B = \frac{Y}{Zw}\,B\,,
\label{eq:flowY}
}
with
\al{
B = \Big(1-\frac{\eta_Z}{2}\Big){\mathcal J}_Z
+\Big(1-\frac{\eta_Y}{2}\Big){\mathcal J}_m+\big(\eta_Z-\eta_Y\big){\mathcal J}_\eta\,.
\label{eq:Bterm}
}
The last term of $\p_t Z$ is the measure contribution.

The dependence of the flow generators on $w$ is given by the weight functions
\begin{subequations}
\al{
{\mathcal I}_Z&=\frac{1}{2048\pi^2w}\bigg[\frac{840+5469w+3014w^2+1699w^3+346w^4}{(1+w)^3}
+\big(56+99w-150w^2\big)T(w)\bigg]\,,\\
{\mathcal I}_m&=-\frac{1}{512\pi^2w}\bigg[\frac{98+251w+267w^2+120w^3}{1+w}
+\big(14+33w-45w^2\big)T(w)\bigg]\,,\\
{\mathcal I}_\eta&=\frac{1}{512\pi^2w}\bigg[\frac{63+145w+125w^2+30w^3}{(1+w)^2}
+\big(-7+24w\big)T(w)\bigg]\,,\\
{\mathcal J}_Z&=\frac{1}{64\pi^2}\bigg[\frac{5+72w+78w^2+28w^3}{(1+w)^2}+3\big(1+3w\big)T(w)\bigg]\,,\\
{\mathcal J}_m&=-\frac{3}{256\pi^2}\Big[\big(23+8w\big)+\big(1+3w\big)T(w)\Big]\,,\\
{\mathcal J}_\eta&=\frac{1}{512\pi^2}\bigg[\frac{23+175w+112w^2}{1+w}+3\big(3+w\big)T(w)\bigg]\,,
}
\label{eq: threshold functions}
\end{subequations}
with
\al{
T(w)=\frac{\arctan\sqrt{w}}{\sqrt{w}}\,.
}
The dependence of these weight functions on $w$ is displayed in \Cref{fig:thresholds} in \Cref{sec:Plots of threshold functions}.

The anomalous dimensions are defined by
\al{
\label{eq:AD}
\eta_Z&= -\p_t\ln Z  = -\frac{\p_t Z}{Z} \,,&
\eta_Y&=-\p_t\ln Y\,,
}
and the flow of $w$ follows from \cref{eq: w def} at fixed $\tilde e_\mu{}^m$,
\al{
\frac{\p_t w}{w}=-2+\eta_Z-\eta_Y\,.
\label{eq: ptw}
}
The identification of $\eta_Y$ with the anomalous dimension of the vierbein fluctuation is shown in \cref{app: eq: etam is etaY}.

The detailed derivation of these flow equations is displayed in the appendices.
For the time being we only mention characteristic features.
We observe a pole in the flow equation for $Z$ for $w\to 0$.
This arises from the enhancement due to the nonuniversal interaction of the gauge bosons described in the introduction.
In the limit $w\to 0$ we can neglect mixing effects between the different fluctuations.
The flow generators for $Z$ can then be divided into a part coming from the gauge boson fluctuations, and a (``singular") part from the fluctuations of $f_{\mu\nu}$.
\al{
&\p_t Z= \underbrace{\Big(1-\frac{\eta_Z}{2}\Big)\frac{7}{4\pi^2}+\frac{1}{12\pi^2}}_\text{$a^T+\text{measure}$}
+\underbrace{\Big(1-\frac{\eta_Z}{2}\Big)\frac{7}{32\pi^2\,w}
-\Big(1-\frac{\eta_Z}{2}\Big)\frac{13}{48\pi^2}
-\Big(1-\frac{\eta_Y}{2}\Big)\frac{17}{48\pi^2}
+\big(\eta_Z-\eta_Y\big)\frac{17}{192\pi^2}}_{f} \,.
\label{eq: w0 limit}
}
The contribution from the gauge fluctuations reads
\al{
\Big(1-\frac{\eta_Z}{2}\Big)\frac{7}{4\pi^2} +\frac{1}{12\pi^2}
\ \xrightarrow{\ \eta_Z\to0\ }\ \frac{11}{6\pi^2}=\frac{22}{3}\,\frac{1}{4\pi^2}\,,
\label{eq: YM main}
}
which agrees with the $SO(4)$ gauge one-loop beta function.
For $w\to 0$ one has
\al{
&\p_t w=\big(-2+ \eta_Z\big)w -\Big(1-\frac{\eta_Y}{2}\Big)\frac{5}{32\pi^2 Z}\,.
\label{eq:w limit}
}

\section{Asymptotic freedom}

We have to specify the trajectories of $\tilde e_\mu{}^m$ on which we evaluate the flow of $Z$ and $Y$.
For the investigation of an ultraviolet fixed point one considers fixed dimensionless renormalized
fields $e_\mu{}^m$ of \cref{hateandhatg}.
We will fix the trajectory by choosing the configuration
\al{
&e_\mu{}^m= \delta_\mu^m\,,&
&\bar m = \frac{k}{\sqrt{Y}}\,.
\label{eq:settinge}
}
This identifies
\al{
w = \frac{1}{Z} = g^2\,.
}

For small gauge couplings $g^2 \ll 1$ one approaches the limit $w\to 0$.
In this limit one has
\al{
\p_t Z = \left( 1- \frac{\eta_Z}{2}\right) \frac{7Z}{32\pi^2}\,,
}
and $\eta_Z$ obeys
\al{
\eta_Z = - \frac{7}{32\pi^2}\left( 1- \frac{\eta_Z}{2}\right) \,,
}
or
\al{
\eta_Z = - \frac{7}{32\pi^2}\left( 1- \frac{7}{64\pi^2}\right)^{-1} \,.
}
Translating to the flow of the gauge coupling one finds
\al{
\p_t g^2 = \eta_Z g^2\,.
}
With $\eta_Z <0$ the $SO(4)$ gauge interactions are asymptotically free.
For the UV limit $k\to \infty$ the gauge coupling vanishes as
\al{
g^2(k) = g_0^2 \left( \frac{k}{k_0}\right)^{\eta_Z}\,.
}
\begin{figure}
\centering
\includegraphics[width=0.5\textwidth]{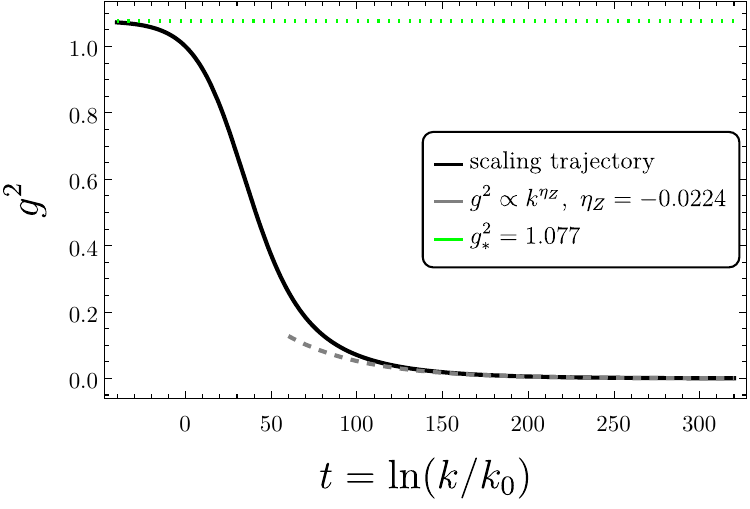}
\caption{Flow of the gauge coupling $g^2=1/Z$ on the trajectory
\labelcref{eq:settinge}, for which $w=g^2$. The scale $k_0$ is fixed by
$g^2(k_0)=1$; on this trajectory the only remaining freedom is a shift of $t$.
The dashed line is the ultraviolet power law $g^2\propto k^{\eta_Z}$ with
$\eta_Z=-0.0224$. For decreasing $k$ the coupling approaches $g_*^2=1.077$, where
$\eta_Z$ vanishes, see \Cref{fig:anomalousdim}. Our truncation is not supposed to
be valid in this region.}
\label{fig:gflows}
\end{figure}

The anomalous dimension of $Y$ is defined by $\eta_Y=-\p_t\ln Y$, such that \cref{eq:flowY} amounts to $\eta_Y=-B/(Zw)$.
On the trajectory \labelcref{eq:settinge} one has $Zw=1$, and therefore
\al{
&\p_t Y  = - \eta_Y\, Y\,,& &\eta_Y=-B\,.
\label{eq:etaYisB}
}
The flow equations \labelcref{eq:flowZ,eq:flowY} have been derived at fixed $\tilde e_\mu{}^m$.
Since $Z$ is invariant under a constant rescaling of $\tilde e_\mu{}^m$, its flow is the same at fixed $e_\mu{}^m$.
If we evaluate $\Gamma_k$ at fixed $e_\mu{}^m$ we replace in \cref{eq:UVaction} the prefactor $Y$ by $k^2$.

For small $w$ or small $g^2$ the anomalous dimension $\eta_Y$ becomes
\al{
\eta_Y = \frac{5}{32\pi^2}\left( 1 + \frac{5}{64\pi^2}\right)^{-1} \approx 0.0157\,.
\label{eq:Bvalue}
}
\begin{figure}
\centering
\includegraphics[width=0.5\textwidth]{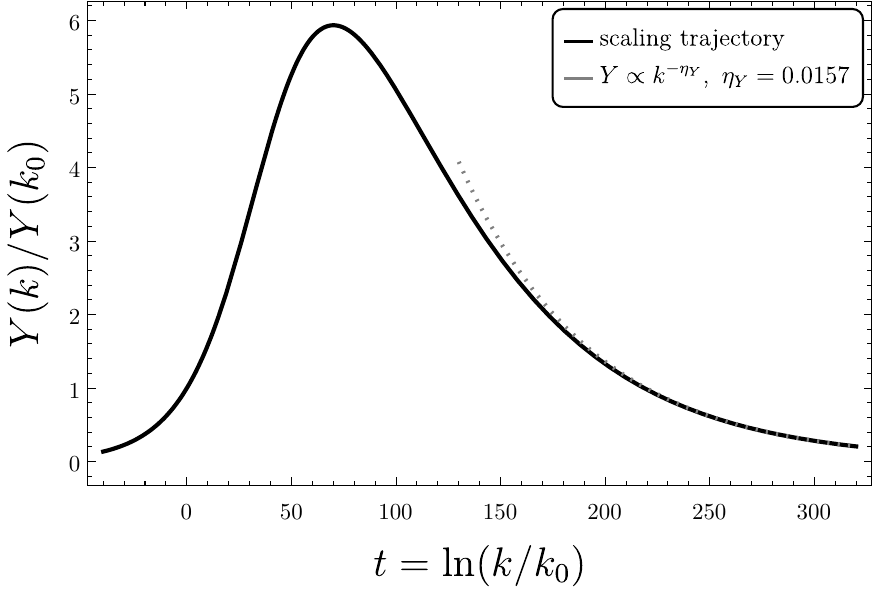}
\caption{Flow of $Y$ on the trajectory \labelcref{eq:settinge}, in units
$Y(k_0)=1$ with $k_0$ as in \Cref{fig:gflows}. It obeys $\p_t Y=-\eta_Y Y$ with
$\eta_Y$ of \cref{eq:Bterm} evaluated at $w=g^2$. In the ultraviolet
$Y\propto k^{-\eta_Y}$ with $\eta_Y=0.0157$ in \cref{eq:Bvalue} (dotted), such
that $Y$ vanishes for $k\to\infty$. The maximum at $\ln(k/k_0)=70$ is the scale
where $\eta_Y$ changes sign, $g^2=0.183$, see \Cref{fig:anomalousdim}.}
\label{fig:m2flow}
\end{figure}
\begin{figure}
\centering
\includegraphics[width=0.45\textwidth]{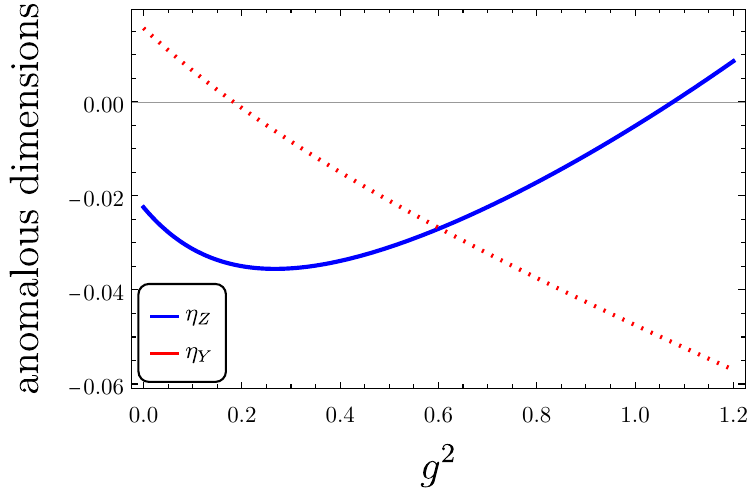}
\hspace{5ex}
\includegraphics[width=0.45\textwidth]{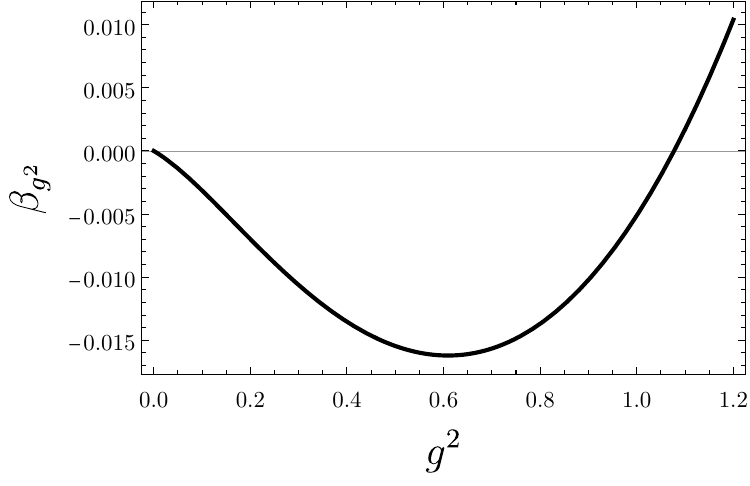}
\caption{Left: The anomalous dimensions $\eta_Z$ of \cref{eq:AD} and $\eta_Y$ of
\cref{eq:Bterm} on the trajectory \labelcref{eq:settinge}, where
both are functions of $g^2=w$ alone. For $g^2\to0$ they approach $-0.0224$ and
$0.0157$. The anomalous dimension $\eta_Z$ vanishes at $g_*^2=1.077$, and $\eta_Y$
changes sign at $g^2=0.183$.
Right: The shape of the beta function for $g^2$ as a function of $g^2$.
The vanishing points $g_*^2=0$ and $g_*^2=1.077$ are the UV and IR fixed points, respectively.
}
\label{fig:anomalousdim}
\end{figure}
On the trajectory \labelcref{eq:settinge} in field space, corresponding to $\tilde e_\mu{}^m=(k/\sqrt{Y}) \delta_\mu^m$, the coupling $Y$ vanishes asymptotically for $k\to \infty$

\section{Conclusions}

We have investigated the functional flow equations for a Yang-Mills theory of euclidean pregeometry in a simple truncation with only two couplings.
The gauge coupling of the $SO(4)$-gauge interaction is asymptotically free.
For small $g^2$ its flow is dominated by an anomalous dimension which is induced by the fluctuations of the matter vector field,
\al{
k\p_k g^2 = \bar \eta_Z g^2\,,
\qquad\qquad
\bar \eta_Z = -\frac{7}{32\pi^2}\,.
\label{eq:resultgauge}
}
In contrast to a Yang-Mills theory in flat space, whose matter fluctuations induce a term $k\p_k g^2\sim g^4$, the non universal gauge interaction required by diffeomorphism symmetry dominates for $g^2\to 0$.
As a result of \eqref{eq:resultgauge} the gauge coupling is a relevant parameter for deviations from the ultraviolet fixed point at $g^2_*=0$.
(See Refs.~\cite{Daum:2009dn,Daum:2010bc} for the nonabelian gauge coupling in the asymptotic safety scenario for quantum gravity.)

The functional flow equation for $g^2$ permits us to follow the flow of $g^2$ as the renormalization scale $k$ is lowered.
We display $g^2(k)$ in \Cref{fig:gflows}.
Within our truncation we also observe an infrared stable fixed point at $g_*^2=1.077$.
This becomes visible from the beta function shown in \Cref{fig:anomalousdim}.
We expect, however, that the flow of the gauge coupling will be affected by the dominance of terms of the type \labelcref{eq:EHterm} in the infrared.
Below the Planck mass, $k^2\ll M^2$, the running of $g^2$ is expected to stop due to the decoupling of the massless modes (metric), with gravitational interactions suppressed by $q^2/M^2$.
Since $M^2$ presumably corresponds to a relevant coupling, it cannot be predicted.
Then the low energy value of $g^2$, which corresponds to $g^2(k^2\approx M^2)$ in \Cref{fig:gflows}, is a free parameter in the range $0<g^2_{\rm IR}< g_*^2$.

The second coupling in our truncation obeys near the ultraviolet fixed point
\al{
k\p_k Y = -\eta_Y Y\,,
\qquad \qquad
\eta_Y= \frac{5}{32\pi^2}\left( 1 + \frac{5}{64\pi^2}\right)^{-1}\,.
}
We show the flow of $Y$ in \Cref{fig:m2flow}.
For the ultraviolet fixed point $Y$ vanishes.

The ultraviolet fixed point takes in our truncation a rather simple structure.
It describes a free Yang-Mills theory, for which diffeomorphism symmetry is implemented by suitable couplings to the matter vector field.
The coefficient for the kinetic term of the matter field in \cref{eq:UVaction} is arbitrary.
A simple microscopic action of this type may serve as an interesting starting point for the definition of a regularized functional integral,  for example by lattice regularization~\cite{Hamber:1984tm,Hamber:1990dt,Ambjorn:2012jv,Loll:2019rdj,Laiho:2016nlp}.
If this can be found, emerging quantum gravity may not only be seen by solving functional flow equations.
It could be investigated by completely different methods for functional integrals.

A next necessary step in this direction needs to construct a complete trajectory from the UV fixed point for $k\to \infty$ to the far infrared for $k\to 0$ where all quantum fluctuations are included. 
This requires an extension of our truncation, to which we plan to turn in the future.
A systematic expansion with up to two derivatives will also include terms quadratic in $F$ with different index structures. 
For a realistic model one further has to include fermions and the gauge interactions and scalars of the standard model or some high energy extension of it.

\begin{acknowledgements}
Claude and ChatGPT were used to perform various algebraic computations and to correct mistakes.
\end{acknowledgements}

\begin{appendix}

\section{Structure of flow equation}

\subsection{Renormalized fields}

To understand the structure of the flow equations \labelcref{eq:flowZ,eq:flowY}, we define canonically normalized variables,
\al{
&\tilde A_{R\mu}{}^{mn}=\sqrt{Z}\,\tilde A_\mu{}^{mn}\,,&
&H_{R\mu\nu}=\sqrt{Y}\,\tilde H_{\mu\nu}\,,&
&g=\frac{1}{\sqrt{Z}}\,,&
&\mu=\frac{\sqrt{Y}\,\bar m}{\sqrt{Z}}\,,
\label{eq: renormalized fields}
}
so that 
\al{
&\tilde e_\mu{}^m=\bar m\,\delta_\mu^m+ \frac{H_{R\mu}{}^m}{2\sqrt{Y}}\,,&
&\sqrt{Z}\,\tilde F_{\mu\nu}=\p_\mu\tilde A_{R\nu}-\p_\nu\tilde A_{R\mu} +g\big[\tilde A_{R\mu},\tilde A_{R\nu}\big]\equiv\tilde F_{R\mu\nu}\,.
}
The same normalization applies to the background and the fluctuation separately,
$\bar A_{R\mu}{}^{mn}=\sqrt{Z}\,\bar A_\mu{}^{mn}$ and $a_{R\mu}{}^{mn}=\sqrt{Z}\,a_\mu{}^{mn}$, and
correspondingly $\bar F_{R\mu\nu}{}^{mn}=\sqrt{Z}\,\bar F_{\mu\nu}{}^{mn}$.
The effective action \labelcref{eq: starting effective action tilde} is given by
\al{
\Gamma_k=\int_x\bigg[\frac{\tilde e}{8}\,\tilde F_{R\mu\nu mn}\tilde F_R^{\mu\nu mn}
+\frac{1}{4}\bigg(\delta^{\mu\rho}+\frac{G^{\mu\rho}_{(1)}}{\sqrt{Y}\,\bar m}+\frac{G^{\mu\rho}_{(2)}}{Y\bar m^2}\bigg)
\bigg(\varpi_\mu+\frac{\Omega_\mu}{\sqrt{Y}\,\bar m}-\mu\tilde A_{R\mu}\bigg)^{mn}
\bigg(\varpi_\rho+\frac{\Omega_\rho}{\sqrt{Y}\,\bar m}-\mu\tilde A_{R\rho}\bigg)_{mn}\bigg]\,,
\label{eq: renormalized action}
}
where the tensors $\varpi_\mu{}^{mn}$, $\Omega_\mu{}^{mn}$, $G^{\mu\rho}_{(1)}$ and $G^{\mu\rho}_{(2)}$ and the expansion in the fluctuations that produces them, are given in \cref{eq:severaltensors} in \Cref{app: sec: free parts}.

The gauge
field enters the vierbein term only through $\mu\tilde A_R$, so that all of its vertices carry
positive powers of $\mu$. Every vierbein fluctuation beyond the two that build the kinetic term
$\varpi\!\cdot\!\varpi$ costs a factor $1/(\sqrt{Y}\,\bar m)$, and in the gauge term, where the vierbein appears only
through $\tilde e$ and $\tilde g^{\mu\nu}$, already the first two do,
\al{
\frac{\tilde e}{8}\,\tilde F_R\tilde F_R\bigg|_{H_R^2}\sim\frac{\bar F_R^2}{Y\bar m^2}H_R^2=\frac{\bar F^2}{\mu^2}H_R^2\,.
\label{eq: 1/m vertex}
}
This is the origin of the $1/w$ in \cref{eq: w0 limit}. Measured in units of $k$ the strength of
\cref{eq: 1/m vertex} is
\al{
\frac{k^2}{Y\bar m^2}=\frac{g^2}{w}\,,
\label{eq: expansion parameter}
}
which grows without bound as $w\to0$: the vierbein fluctuations are strongly coupled there, whereas
the gauge fluctuations remain weakly coupled as long as $g^2$ is small. The rest of this subsection
makes this explicit at the level of the Hessian, and shows that the $1/w$ pole is not a divergence
of the loop integral but a threshold effect of the infrared cutoff.

The flow of $Y$ contains no $Z$. Since $1/w=Zk^2/Y\bar m^2$, this is the
same statement as the absence of $Y\bar m^2$ in the denominator. The two background legs that build
${\mathcal A}^2=\bar A_\mu{}^{mn}\bar A^\mu{}_{mn}$ enter the vierbein term as $\mu\bar A_R=\sqrt{Y}\,\bar m\,\bar A$ and
therefore carry $Y\bar m^2$, which cancels the $1/Y\bar m^2$ of the two vierbein fluctuations,
\al{
\frac{1}{4}\frac{G^{\mu\rho}_{(2)}}{Y\bar m^2}\big(\mu\bar A_{R\mu}\big)^{mn}\big(\mu\bar A_{R\rho}\big)_{mn}
=\frac{1}{4}G^{\mu\rho}_{(2)}\bar A_\mu{}^{mn}\bar A_{\rho mn}\,,
\label{eq: A2 vertex}
}
in contrast to \cref{eq: 1/m vertex}, where the background enters as $\bar F_R=\sqrt Z\bar F$ and
brings no power of $\bar m$. Together with the positive powers of $\mu$ noted above, no vertex feeding
${\mathcal A}^2$ carries a negative power of $\bar m$, and
\al{
\bar m^2\,\p_t Y=k^2\bigg[\Big(1-\frac{\eta_Z}{2}\Big){\mathcal J}_Z
+\Big(1-\frac{\eta_Y}{2}\Big){\mathcal J}_m+\big(\eta_Z-\eta_Y\big){\mathcal J}_\eta\bigg]\,,
\label{eq: ptm2 main}
}
with the ${\mathcal J}$ finite for $w\to0$, in contrast to the ${\mathcal I}$.

\subsection{Hessian}
The rescaling \labelcref{eq: renormalized fields} is implemented by a matrix $N$ with
\al{
&N N^{T}=\text{diag}\bigg(\frac{Y}{4}E^{(\mu\nu)}_{(\rho\sigma)}\,,\
\frac{Y}{8}K^{[\mu\nu]}_{[\rho\sigma]}\,,\ \frac{Z}{2}\,\delta^\mu_\nu K^{[mn]}_{[pq]}\bigg)\,,
\label{app: eq: NN}
}
where the tensors are defined in \cref{eq:identitiestensors} in \Cref{app: sec: free parts}.
This brings the diagonal blocks to canonical form, makes $E=\text{diag}(\eta_Y,\eta_Y,\eta_Z)$, and
gives, in the basis $(f_{\mu\nu},\,l_{\mu\nu},\,\tilde H^\text{(A)}_{\mu\nu},\,a^T_\mu{}^{mn})$,
\al{
&\Gamma^{(2)}_R=\pmat{
-\p^2+\Delta{\mathbb E}_f& V_{fl}& V_{f\text{A}}& {\mathcal W}+V_{fa}\\[1ex]
\cdot& {\mathcal L}+\Delta{\mathbb E}_l& {\mathcal W}_l+V_{l\text{A}}& V_{la}\\[1ex]
\cdot& \cdot& -\p^2+\Delta{\mathbb E}_\text{A}& V_{\text{A}a}\\[1ex]
\cdot& \cdot& \cdot& -D^2+\mu^2+\Delta{\mathbb E}_a}\,.
\label{eq: GammaR matrix main}
}
Here ${\mathcal L}$ is the longitudinal part of $\varpi^\text{(S)}\!\cdot\!\varpi^\text{(S)}$,
carrying the non-minimal $\p_\mu\p_\nu$ structure that vanishes on $f_{\mu\nu}$. Only the gauge
fluctuation keeps a mass, $\mu^2=Y\bar m^2/Z$, and only it feels $D_\mu$.

The second row and column are the gauge directions $l_{\mu\nu}=\p_\mu\xi_\nu+\p_\nu\xi_\mu$ and
$\phi^{mn}$ of \cref{app: eq: TL decomposition}, and they do not decouple: with
$\varpi^{(l)}_\mu{}^{mn}=\frac{1}{2}\p_\mu\Lambda^{mn}$ and
$\Lambda^{mn}=\p^n\xi^m-\p^m\xi^n$ not transverse, the free mixing ${\mathcal W}_l$ is nonzero, while
$V_{fl}={\mathcal O}(\bar A,\bar F^2)$ and $V_{la}={\mathcal O}(\bar A,\bar F)$ vanish at zero background. They are
removed by the gauge condition rather than by a decoupling: $\p^\mu \tilde H^\text{(S)}_{\mu\nu}=0$ and
$D^\mu a_\mu{}^{mn}=0$ are algebraic, $l_{\mu\nu}=\phi^{mn}=0$, and their Jacobians belong to
$\p_t\Gamma_k|_\text{meas}$, see \Cref{app: simplified flow}. The flow is governed by the remaining
$3\times3$ block.

The endomorphisms collect the background dependent parts of the diagonal blocks,
\al{
&\Delta{\mathbb E}_a=2\big(\bar F^{\mu\nu ad}\delta^{bc}-\bar F^{\mu\nu ac}\delta^{bd}\big)={\mathcal O}(\bar F)\,,&
&\Delta{\mathbb E}_f,\ \Delta{\mathbb E}_\text{A}={\mathcal O}(\bar A)+{\mathcal O}\big(\bar F^2/\mu^2\big)\,,
\label{eq: DeltaE main}
}
the last term being absent in $\Delta{\mathbb E}_\text{A}$, and the off-diagonal entries are
\al{
&\big({\mathcal W}^Tf\big)_\mu{}^{mn}=-\frac{\mu}{\sqrt{2}}\big(\p^nf_\mu{}^m-\p^mf_\mu{}^n\big)\,,\\
&V_{\text{A}a}=-2\mu\,\bar A_\mu{}^\nu{}_\sigma\,a^{T\mu\sigma\rho}\tilde H^\text{(A)}_{\nu\rho}\,,\\
&V_{fa}=\underbrace{\sqrt{2}\,\mu\,G^{\mu\rho}_{(1)}\bar A_\mu{}^{mn}a^T_{\rho mn}}_{\textstyle V^\text{(A)}_{fa}}
+\underbrace{\frac{1}{\sqrt{2}\,\mu}D_\mu a^T_{\nu ab}\Big[f^\tau{}_\tau \bar F^{\mu\nu ab}
-2f^{\mu\rho}\bar F_\rho{}^{\nu ab}+2f^{\nu\rho}\bar F_\rho{}^{\mu ab}\Big]}_{\textstyle V^\text{(F)}_{fa}}\,,&&
\label{eq: mixing main}
}
with $V_{f\text{A}}={\mathcal O}(\bar A)$. Only ${\mathcal W}$ survives at zero background and is kept in
the propagator; the $\Delta{\mathbb E}_I$ and $V_{IJ}$ are treated perturbatively.

On the background \labelcref{eq:BGset}, where
${\mathcal F}_{\mu\rho}=\bar F_{\mu\nu ab}\bar F_\rho{}^{\nu ab}=6\bar F^2\delta_{\mu\rho}$ and
${\mathcal F}^2=24\bar F^2$, the physical diagonal blocks read
\al{
&\frac{1}{2}f\,\Gamma^{(2)}_R\Big|_{ff}f
=\Big[\varpi^{(f)}\!\cdot\!\varpi^{(f)}-2\,\Omega_{ff}{}_\mu{}^{mn}\bar A^\mu{}_{mn}
-2G^{\mu\rho}_{(1)}\bar A_\mu{}^{mn}\varpi^{(f)}_{\rho mn}+G^{\mu\rho\,ff}_{(2)}\bar A_\mu{}^{mn}\bar A_{\rho mn}\Big]
+\frac{\bar F^2}{4\mu^{2}}\Big[8\,f^{\mu\nu}f_{\mu\nu}-2\big(f^\mu{}_\mu\big)^2\Big]\,,
\label{eq: GammaR ff main}\\[2ex]
&\frac{1}{2}\tilde H^\text{(A)}\,\Gamma^{(2)}_R\Big|_\text{AA}\tilde H^\text{(A)}
=2\Big[\varpi^\text{(A)}\!\cdot\!\varpi^\text{(A)}-2\,\Omega_\text{AA}{}_\mu{}^{mn}\bar A^\mu{}_{mn}
+G^{\mu\rho\,\text{AA}}_{(2)}\bar A_\mu{}^{mn}\bar A_{\rho mn}\Big]\,,\\[2ex]
&\frac{1}{2}a^T\,\Gamma^{(2)}_R\Big|_{a^Ta^T}\,a^T=a^T_{\mu ab}({\mathcal D}_T)^{abcd,\mu\nu}a^T_{\nu cd}+ \mu^2 a^{T\mu mn}a^T_{\mu mn}\,,
}
obtained from $(\Gamma^{(2)}_R)_{IJ}=(c_Ic_J)^{-1/2}{\mathcal M}_{IJ}$ with the blocks
${\mathcal M}_{IJ}$ of \cref{app: eq: Hessian matrix} and the tensors $\varpi$, $\Omega$, $G_{(1)}$,
$G_{(2)}$, ${\mathcal D}_T$ of \cref{eq:severaltensors}. The $\Gamma_F$ contribution cancels in the
$\tilde H^\text{(A)}$ block, since
${\mathcal F}_{\mu\rho}\tilde H^{\text{(A)}\rho\sigma}\tilde H^\text{(A)}{}_\sigma{}^\mu
=6\bar F^2\tilde H^\text{(A)}_{\rho\sigma}\tilde H^{\text{(A)}\sigma\rho}$ compensates the ${\mathcal F}^2$ term, and in
the $ff$ block it reduces the four $\Gamma_F$ structures to the two terms above.

\subsection{Powers of the mass}
The counting of \cref{eq: renormalized action} is now explicit. The vierbein term produces
\al{
&{\mathcal W}\sim\mu\sqrt{z}\,,&
&\bar{\mathbb E}_a=\mu^2\,,&
&V^\text{(A)}_{fa},\ V_{\text{A}a}\sim\mu \bar A\,,
\label{eq: GammaU vertices}
}
with $z=q^2$, and the gauge term
\al{
&\Delta{\mathbb E}_f\Big|_{{\mathcal F}^2}\sim\frac{\bar F^2}{\mu^2}\,,&
&V^\text{(F)}_{fa}\sim\frac{\sqrt{z}\,\bar F}{\mu}\,,
\label{eq: GammaF vertices}
}
as in the last term of \cref{eq: GammaR ff main} and in \cref{eq: mixing main}. These are the only
inverse powers of the mass, and they are \cref{eq: 1/m vertex} with one and with two vierbein
fluctuations, respectively.

A contribution to $\p_tZ$ needs two of the couplings \labelcref{eq: GammaF vertices}, either one
insertion of $\Delta{\mathbb E}_f$ or two of $V^\text{(F)}_{fa}$, and is therefore proportional to
$k^2/\mu^2=1/w$. In the anomalous dimension this is \cref{eq: expansion parameter},
\al{
\eta_Z\Big|_\text{pole}=-\Big(1-\frac{\eta_Z}{2}\Big)\frac{7}{32\pi^2}\,\frac{g^2}{w}\,.
}

\subsection{Feynman rules}
The Feynman rules below are read off from \cref{eq: GammaR matrix main}. 
First, we depict the propagators:
\al{
&\vcenter{\hbox{\includegraphics{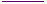}}}\ \ f_{\mu\nu}:\ \ \gamma_f= \bigg[\big(q^2+k^2\big)-\frac{{\mathcal W}{\mathcal W}^T}{q^2+\mu^2+k^2}\bigg]^{-1} =\frac{q^2+\mu^2+k^2}{\Delta}\,,\nn
&\vcenter{\hbox{\includegraphics{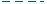}}}\ \ \tilde H^\text{(A)}_{\mu\nu}:\ \ \gamma_\text{A}=\frac{1}{q^2+k^2}\,,\nn
&\vcenter{\hbox{\includegraphics{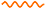}}}\ \ a^T_\mu{}^{mn}:\ \ \gamma_a=\frac{1}{q^2+\mu^2+k^2}
\bigg(1+\frac{\mu^2q^2}{\Delta}\,P^\parallel\bigg)\,,&&\nn
&\vcenter{\hbox{\includegraphics{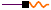}}}\ \ f\!-\!a^T\ \text{mixing}:\ \ \gamma_{\mathcal W}=-\frac{1}{\Delta}\,,
\label{eq: feynman lines}
}
with $\Delta=(q^2+k^2)^2+\mu^2k^2$ and
\al{
&P^\parallel=\frac{{\mathcal W}^T{\mathcal W}}{\mu^2q^2}\,,&
&P^\perp={\mathbf 1}-P^\parallel\,,&
&\tr P^\parallel=6\,,
\label{eq: Ppar main}
}
the projector on the six gauge directions that ${\mathcal W}$ connects to $f_{\mu\nu}$. All eighteen
gauge modes carry the mass $\mu$, but only those six receive the correction in
\cref{eq: feynman lines}, which at $k=0$ turns $\gamma_a$ into $1/q^2$ there. The remaining twelve
are annihilated by the mixing, ${\mathcal W}P^\perp=0$, so that a line attached to a ${\mathcal W}$
is always $P^\parallel$. 
Note here that a mass appears in \cref{eq: GammaR matrix main} only in the $a^Ta^T$ entry, and among the channels
only $\gamma_\perp$ has a pole at $q^2=-\mu^2$.
The $\mu^2$ in the numerator of $\gamma_f$ is not a mass.
The determinant of the $f\oplus P^\parallel a^T$ block is $(q^2+k^2)^2+\mu^2k^2$, which is $q^4$ at $k=0$, so that $\gamma_f$ and $\gamma_\parallel$ both have their pole at $q^2=0$ and neither
$f_{\mu\nu}$ nor $P^\parallel a^T$ propagates massively.

The propagator is a matrix on $f\oplus P^\parallel a^T$, and
${\mathcal W}$ sits in every one of its entries. In the basis $(f,\hat{\mathcal W}^Tf)$ with
$\hat{\mathcal W}={\mathcal W}/(\mu\sqrt{q^2})$,
\al{
&G=\pmat{\gamma_f& \mu\sqrt{q^2}\,\gamma_{\mathcal W}\\[1ex]
\mu\sqrt{q^2}\,\gamma_{\mathcal W}& \gamma_\parallel}\,.
\label{eq: G 2x2}
}
From this, the $n$ propagators on the $f$ line are constructed as a chain with both ends on $f$, given by the series:
\al{
\vcenter{\hbox{\includegraphics{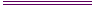}}}\ \ =\ \ \vcenter{\hbox{\includegraphics{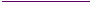}}}\ \ +\ \ \vcenter{\hbox{\includegraphics{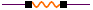}}}\ \ +\ \ \vcenter{\hbox{\includegraphics{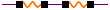}}}\ \ +\ \cdots
= \big[G^n\big]_{ff} \,,
\label{eq: chain}
}
that is $\big[G^n\big]_{ff}$ and not $\gamma_f^{\,n}$. 

The Faddeev--Popov determinants \labelcref{app: eq: FP triangular}, which arise here as the Jacobians
of the decomposition \labelcref{app: eq: TL decomposition} rather than from a gauge fixing, are
represented as a dotted line (\includegraphics{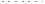}).

Finally, we summarize vertices and the regulator insertion.
A cross ($\times$) is an entry of $V$. 
\al{
&\vcenter{\hbox{\includegraphics{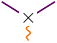}}}\ \ \Delta{\mathbb E}_f\ \ (\bar A,\,\bar A\bar A)\,,&
&\vcenter{\hbox{\includegraphics{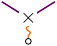}}}\ \ \Delta{\mathbb E}_f\ \ (\bar F\bar F;\ \mu^{-2})\,,\nn[2ex]
&\vcenter{\hbox{\includegraphics{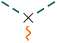}}}\ \ \Delta{\mathbb E}_\text{A}\ \ (\bar A,\,\bar A\bar A)\,,&
&\vcenter{\hbox{\includegraphics{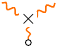}}}\ \ \Delta{\mathbb E}_a\ \ (\bar F)\,,\nn[2ex]
&\vcenter{\hbox{\includegraphics{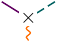}}}\ \ V_{f\text{A}}\ \ (\bar A)\,,&
&\vcenter{\hbox{\includegraphics{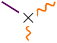}}}\ \ V^\text{(A)}_{fa}\ \ (\bar A;\ \mu)\,,\nn[2ex]
&\vcenter{\hbox{\includegraphics{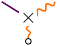}}}\ \ V^\text{(F)}_{fa}\ \ (\bar F;\ \mu^{-1})\,,&
&\vcenter{\hbox{\includegraphics{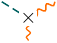}}}\ \ V_{\text{A}a}\ \ (\bar A;\ \mu)\,,
\label{eq: feynman vertices}
}
where the two stubs are the lines that meet, the bracket lists the external legs and, where it is not
unity, the power of $\mu$ the vertex carries; the explicit expressions are
\cref{eq: DeltaE main,eq: mixing main}. One external leg is drawn per vertex, a wavy line ending in a
small circle for $\bar F$ and a plain wavy line for $\bar A$; a vertex of second order in the background
carries two. Only $\Delta{\mathbb E}_f$ and $V^\text{(F)}_{fa}$ carry inverse powers of $\mu$,
and $\Delta{\mathbb E}_\text{A}$ has no $\bar F\bar F$ entry, which is why $\tilde H^\text{(A)}$ does not contribute
to $\p_tZ$.

A cross-circle ($\otimes$) is the regulator insertion of
\cref{eq: simplified flow eq}, weighted by $1-\eta_X/2$ with $\eta_X$ the anomalous dimension of the
line it sits on; it is absent from the perturbative expressions and appears only after $\p_t$ is
taken.

\subsection{One-loop effects on gauge coupling}
Both structures are visible already without the infrared cutoff. 
\al{
\Gamma_k^{\text{1-loop}}=\frac12\Tr\ln\Gamma^{(2)}_R
=\frac{1}{2}\Tr\ln{\mathcal D}+\frac{1}{2}\Tr\big[GV\big]
-\frac{1}{4}\Tr\big[\big(GV\big)^2\big]+\cdots\,.
\label{eq: one loop expansion}
} 
Its $\int_x{\mathcal F}^2$ part follows from the standard heat kernel coefficient~\cite{Vassilevich:2003xt},
\al{
\frac{1}{2}\Tr_{a^T}\ln\big(-D^2+\Delta{\mathbb E}_a+\mu^2\big)\bigg|_{{\mathcal F}^2}
&=-\frac{1}{64\pi^2}\ln\frac{\Lambda^2}{k^2}\int_x\tr_T\Big[\Delta{\mathbb E}_a^2
+\frac{1}{6}\big[D_\mu,D_\nu\big]\big[D^\mu,D^\nu\big]\Big]\nn
&=-\frac{7}{64\pi^2}\,\ln\frac{\Lambda^2}{k^2}\int_x{\mathcal F}^2
=\vcenter{\hbox{\includegraphics[width=27.6mm]{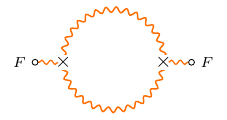}}}\,,
\label{eq: gauge log}
}
where $\tr_T[\Delta{\mathbb E}_a^2]=8{\mathcal F}^2$ and $\tr_T[D_\mu,D_\nu][D^\mu,D^\nu]=-6{\mathcal F}^2$ were used; see \cref{app: eq: gauge traces}.

The Faddeev--Popov determinants \labelcref{app: eq: FP triangular} contribute to the flow equation for $Z$ with the opposite sign and carry no endomorphism such that 
$\frac{1}{6}\tr_\text{adj}[D_\mu,D_\nu][D^\mu,D^\nu]=-\frac{1}{3}{\mathcal F}^2$.
Thus one finds
\al{
\Gamma_k^{\text{1-loop}}\bigg|_{a^T+\text{meas}}
=-\frac{1}{64\pi^2}\Big(7+\frac{1}{3}\Big)\ln\frac{\Lambda^2}{k^2}\int_x{\mathcal F}^2
= \vcenter{\hbox{\includegraphics[width=27.6mm]{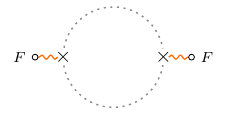}}}\,,
\label{eq: YM log}
}
from which one reads off $Z(k)=Z_\Lambda+\frac{22}{3}\frac{1}{4\pi^2}\ln(k/\Lambda)$, and its scale derivative $\p_t$ produces
\al{
\p_tZ \bigg|_{a^T+\text{meas}}
=\vcenter{\hbox{\includegraphics[width=27.6mm]{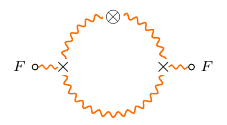}}} + \vcenter{\hbox{\includegraphics[width=27.6mm]{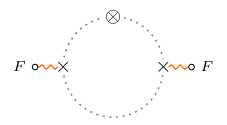}}}
= \frac{22}{3}\frac{1}{4\pi^2}\,,
}
which is \cref{eq: YM main}. 

The vierbein sector enters through the last two terms of \cref{eq: one loop expansion}. The first
carries the $ff$ propagator $\gamma_f$ of \cref{eq: feynman lines} and the endomorphism trace
$\tr_6[\Delta{\mathbb E}_f]|_{{\mathcal F}^2}=\frac{7}{8}{\mathcal F}^2/\mu^2$, the second the three index traces $T_{f\parallel}$,
$T_{\parallel{\mathcal W}}$ and $T_{{\mathcal W}{\mathcal W}}$ (defined in \cref{app: eq: V traces F})
contracted with $\gamma_f$, $\gamma_\parallel$ and $\gamma_{\mathcal W}$,
\al{
\frac{1}{2}\Tr\big[G\,\Delta{\mathbb E}_f\big]\bigg|_{{\mathcal F}^2}
&=\frac{7}{16\mu^2}\bigg(\int_x{\mathcal F}^2\bigg)\int\frac{\df^4q}{(2\pi)^4}\,\gamma_f
=\frac{7}{256\pi^2}\bigg[\frac{\Lambda^2}{\mu^2}+\ln\frac{\Lambda^2}{k^2}\bigg]\int_x{\mathcal F}^2
=\vcenter{\hbox{\includegraphics[width=21.2mm]{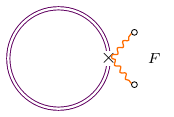}}}\,,\\
-\frac{1}{4}\Tr\big[(GV)^2\big]\bigg|_{{\mathcal F}^2}
&=-\frac{1}{4}\bigg(\int_x{\mathcal F}^2\bigg)\int\frac{\df^4q}{(2\pi)^4}
\bigg[\frac{7q^2}{4\mu^2\Delta}+\frac{q^2\big(7q^2-8\tilde L\big)}{2\Delta^2}\bigg]\nn
&=-\frac{1}{256\pi^2}\bigg[\frac{7\Lambda^2}{\mu^2}-2\ln\frac{\Lambda^2}{k^2}\bigg]\int_x{\mathcal F}^2
=\vcenter{\hbox{\includegraphics[width=27.6mm]{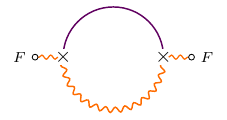}}}
+\vcenter{\hbox{\includegraphics[width=25.8mm]{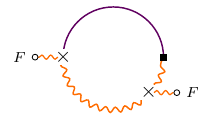}}}
+\vcenter{\hbox{\includegraphics[width=24.0mm]{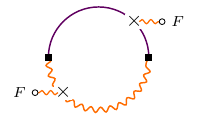}}}\,,
\label{eq: quadratic divergences}
}
with $\tilde L=q^2+k^2$ and $\Delta=\tilde L^2+\mu^2k^2$ at $k=0$. Since $\gamma_f$ has its pole at
$q^2=0$, the mass $\mu$ does not cut off the logarithm; the infrared cutoff is $k$, and $\mu$ enters
only the quadratic divergences. 
The quadratic divergences cancel, while the logarithmic divergences are
\al{
\Gamma_k^{\text{1-loop}}\bigg|_{f}=\frac{1}{256\pi^2}
\Big(7+2\Big)\ln\frac{\Lambda^2}{k^2}\int_x{\mathcal F}^2
=\frac{9}{256\pi^2}\,\ln\frac{\Lambda^2}{k^2}\int_x{\mathcal F}^2\,.
\label{eq: f log}
}
At $k\neq0$ the same graphs are evaluated with the full $\Delta$. In addition the projector on the
six physical modes $f_{\mu\nu}$ depends on the loop momentum and therefore feels the background,
which the constant-$\bar A$ treatment above misses; this adds $c_{ff}$ and $c_\text{mix}$ of
\cref{app: eq: cw}. For $\eta_Z=\eta_Y=0$ one obtains
\al{
\p_t Z\bigg|_{f}&
=\vcenter{\hbox{\includegraphics[width=23.5mm]{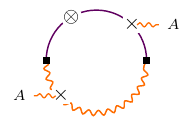}}}
+\vcenter{\hbox{\includegraphics[width=24.0mm]{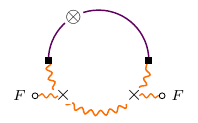}}}
+\vcenter{\hbox{\includegraphics[width=21.2mm]{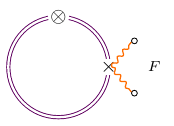}}}
+\vcenter{\hbox{\includegraphics[width=14.6mm]{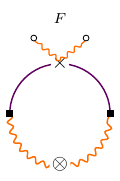}}}\nn
&\quad
+\vcenter{\hbox{\includegraphics[width=27.6mm]{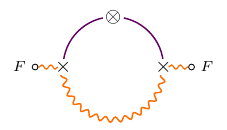}}}
+\vcenter{\hbox{\includegraphics[width=27.6mm]{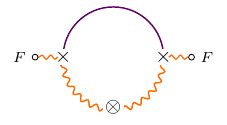}}}
+\vcenter{\hbox{\includegraphics[width=25.8mm]{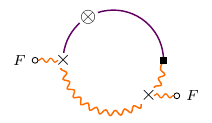}}}\nn
&\quad
+\vcenter{\hbox{\includegraphics[width=24.0mm]{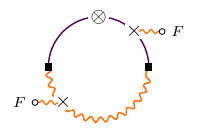}}}
+\vcenter{\hbox{\includegraphics[width=27.6mm]{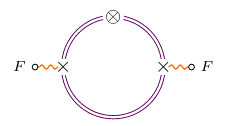}}}
+\vcenter{\hbox{\includegraphics[width=24.0mm]{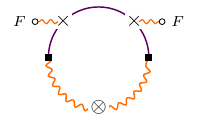}}}\nn
&=\frac{7}{32\pi^2w}-\frac{5}{8\pi^2}\,,
\label{eq: f loop}
}
the $f$ bracket of \cref{eq: w0 limit}. These are all ten graphs of the vierbein sector. The first
two and the last vanish in this limit: the threshold functions $H(w)$ of $\Tr_f\ln S$ and $H_E(w)$ of
the ${\mathcal W}$ dressing of $\Delta{\mathbb E}_a^2$, both given in
\cref{app: eq: threshold summary}, start at order $w^2$ and $w$, and
$c_\text{mix}$ at order $w$. The third and the fourth are ${\mathcal Q}$ and
${\mathcal Q}_\text{mix}$ of \cref{app: eq: calQ,app: eq: calQZ}, the fifth and the sixth the two insertions on
$\big(V^\text{(F)}_{fa}\big)^2$; at $\eta_Z=\eta_Y=0$ the latter two are equal.

The two terms have a different status. The constant is the logarithm \labelcref{eq: f log},
$-9/(16\pi^2)$, plus $-1/(16\pi^2)$ from $c_{ff}$, and is universal: the perturbative expression and
the flow agree term by term, here and in \cref{eq: YM log}. The pole has no perturbative counterpart
at all. It would need the quadratic divergence, which cancels, and is produced by the infrared cutoff
alone, which breaks that cancellation because
$q^2\gamma_\parallel=q^2(q^2+k^2)/[(q^2+k^2)^2+\mu^2k^2]$ is no longer unity.

For $\eta_Z,\eta_Y\neq0$ the insertion carries $1-\eta_X/2$ with $\eta_X$ the anomalous dimension of
the line it sits on, since $E=\text{diag}(\eta_Y,\eta_Y,\eta_Z)$, and the pole of
\cref{eq: f loop} resolves into
\al{
\p_t Z\bigg|_{1/w}&=
\vcenter{\hbox{\includegraphics[width=21.2mm]{dia07.pdf}}}
+\vcenter{\hbox{\includegraphics[width=14.6mm]{dia08.pdf}}}
+\vcenter{\hbox{\includegraphics[width=27.6mm]{dia09.pdf}}}
+\vcenter{\hbox{\includegraphics[width=27.6mm]{dia26.pdf}}}\nn
&=-\Big(1-\frac{\eta_Y}{2}\Big)\frac{7}{32\pi^2w}+0
+\Big(1-\frac{\eta_Y}{2}\Big)\frac{7}{32\pi^2w}
+\Big(1-\frac{\eta_Z}{2}\Big)\frac{7}{32\pi^2w}
=\Big(1-\frac{\eta_Z}{2}\Big)\frac{7}{32\pi^2w}\,.
\label{eq: pole split}
}
Each of the two structures appears twice, with the insertion on the vierbein and on the gauge line.
The second graph is ${\mathcal Q}_\text{mix}$, which vanishes for $w\to0$ and does not reach the
pole. The first and the third cancel, so that the pole is the fourth alone, with the insertion on the
gauge line: this is why it carries $1-\eta_Z/2$ and no $\eta_Y$.
\Cref{app: sec: full result} groups the same terms as in \cref{app: eq: weight split}.

\section{Derivation of flow equations}

In this appendix we show the explicit derivation of the flow equations for the two couplings $Z$ and
$Y$ of the truncation \labelcref{eq:UVaction}. We follow the line of the introduction: the action is
written with the tensor $G^{\mu\nu\rho\sigma}$ whose field dependence carries the nonuniversal gauge
interactions, and the expansion around the background \labelcref{eq:tensorialstrucSimp}
as well as the whole computation is carried out for the dimensionful vector fields $\tilde e_\mu{}^m$. The
Hessian is the second variation with respect to $\tilde e_\mu{}^m$, taken on the background
\labelcref{eq:tensorialstrucSimp} with arbitrary $\bar m$, so that the coupling $Y$ stands in front
of the vierbein kinetic term and the field value $\bar m$ appears only where it is required on
dimensional grounds.

\subsection{Action and choice of the field variable}
\label{app: sec: action}
Our starting effective action is given by
\al{
\Gamma_k&= \Gamma_F + \Gamma_U\,,
\label{App eq: starting action}
}
with
\al{
&\Gamma_F =\frac{Z}{8}\int_x\,\tilde F_{\mu\nu mn} \tilde F_{\rho\sigma}{}^{mn}\,
G^{\mu\nu\rho\sigma}\,,&
&\Gamma_U= \frac{Y}{4}\int_x\, \tilde{D}_\mu \tilde e_\nu{}^m \tilde{D}_{\rho} \tilde e_{\sigma m}\,
G^{\mu\nu\rho\sigma}\,,
\label{app: eq: GammaFU tilde}
}
and
\al{
G^{\mu\nu\rho\sigma}=\tilde e\,\tilde e_a{}^\mu \tilde e_b{}^\nu \tilde e_p{}^\rho
\tilde e_q{}^\sigma \delta^{ap}\delta^{bq}\,.
\label{app: eq: G def}
}
The vector fields $\tilde e_\mu{}^m$ carry the dimension of mass and are the field arguments of
$\Gamma_k$; they are held fixed along the flow. The two running couplings $Z$ and $Y$ are
dimensionless.

The flow of $Y$ is obtained on the background \labelcref{eq:tensorialstrucSimp},
\al{
\tilde e_\mu{}^m = \bar m\,\delta_\mu^m + \frac{1}{2}\tilde H_{\mu\nu}\delta^{m\nu}\,,
\label{app: eq: tilde split}
}
with arbitrary $\bar m$, together with a background gauge field. The whole computation is driven by
the field dependence of $G^{\mu\nu\rho\sigma}$. At $\tilde H_{\mu\nu}=0$ the four powers of
$\tilde e_\mu{}^m$ in the determinant cancel against the four inverse vector fields,
$G^{\mu\nu\rho\sigma}=\delta^{\mu\rho}\delta^{\nu\sigma}$, and \cref{app: eq: GammaFU tilde} is a
Yang-Mills action for $\bar A_\mu{}^{mn}$ together with four matter vectors in the vector representation
of $SO(4)$. Away from it,
the deviation of $G^{\mu\nu\rho\sigma}$ from $\delta^{\mu\rho}\delta^{\nu\sigma}$ generates the
vertices $\tilde H/\bar m$, $\tilde H^2/\bar m^2$, and so on. In particular the term $\sim Z$
produces the coupling $\bar F^2\tilde H^2/\bar m^2$ announced in the introduction, which does not take
the universal form of a minimal coupling to gauge fields. It is the origin of the pole $\sim1/w$ in
the flow of $Z$, with $w=Y\bar m^2/(Zk^2)$ of \cref{eq: w def}.

For the evaluation of \cref{app: eq: GammaFU tilde} we use the identities
\al{
&\tilde e(\tilde e_m{}^\mu \tilde e_n{}^\nu - \tilde e_n{}^\mu \tilde e_m{}^\nu)=\frac{1}{2}\tilde e_\rho{}^p \tilde e_\sigma{}^q \epsilon^{\mu\nu\rho\sigma} \epsilon_{mnpq}\,,\\[2ex]
&\tilde e\,\tilde e_m{}^\mu =\frac{1}{6} \tilde e_\nu{}^n \tilde e_\rho{}^p \tilde e_\sigma{}^q \epsilon^{\mu\nu\rho\sigma} \epsilon_{mnpq}\,,
}
which hold for the dimensionful vector fields since both sides have the same degree of homogeneity
in $\tilde e_\mu{}^m$. With these identities we can write
 \al{
 \Gamma_F &= \frac{Z}{8}\int_x \tilde e\,\delta^{mp} \delta^{nq} \tilde e_m{}^\mu \tilde e_n{}^\nu \tilde e_p{}^\rho \tilde e_q{}^\sigma  \tilde F_{\mu\nu ab}\tilde F_{\rho\sigma}{}^{ab}\nn
 &=\frac{Z}{32}\int_x \tilde F_{\mu\nu ab}\tilde F_{\rho\sigma}{}^{ab} \epsilon^{\mu\nu\alpha\beta}  \epsilon_{mnpq}
 \tilde e_\alpha{}^p \tilde e_\beta{}^q \tilde e^{ m\rho}\tilde e^{n\sigma}  \,,
 \label{app: eq: GammaF tilde explicit}
 }
 and
 \al{
&\Gamma_U= \frac{Y}{4}\int_x \tilde e\, \left( \tilde D_\mu \tilde e_\nu{}^a \tilde D_\rho \tilde e_{\sigma a} \right) \tilde e_m{}^\mu \tilde e_n{}^\nu \tilde e_p{}^\rho \tilde e_q{}^\sigma \delta^{mp}\delta^{nq} \nn
 &= \frac{Y}{24} \int \tilde D_\mu \tilde e_\nu{}^q \tilde D_\rho \tilde e_{\sigma q} \epsilon^{\mu\alpha\beta\gamma} \epsilon_{mabc} \tilde e_\alpha{}^a \tilde e_\beta{}^b \tilde e_\gamma{}^c \tilde e_n{}^\nu \tilde e^{m\rho} \tilde e^{n\sigma} \,.
 \label{app: eq: GammaU tilde explicit}
 }

The dependence on the size of the vector fields is now fixed by homogeneity: $\Gamma_F$ is invariant
under a constant rescaling of $\tilde e_\mu{}^m$, while $\Gamma_U$ scales with two powers. In
particular $G^{\mu\nu\rho\sigma}$ has degree zero, so that it -- and with it every tensor of
degree zero built from the vector fields alone -- can depend on the size of the
vector fields only through the dimensionless ratio
\al{
\frac{\tilde H_{\mu\nu}}{\bar m}\,.
\label{app: eq: field ren}
}
All expressions below are
written in terms of the dimensionful $\tilde e_\mu{}^m$, $\tilde g_{\mu\nu}$ and $\tilde e$, so that
the powers of $\bar m$ appear explicitly. All variations are taken with respect to $\tilde
e_\mu{}^m$, that is with respect to
the dimensionful fluctuation $\tilde H_{\mu\nu}$ of \cref{app: eq: tilde split}, and the Hessian is
obtained from \cref{app: eq: GammaFU tilde} as it stands. The coupling $Y$ then multiplies the
vierbein kinetic term with no field value attached to it, and $\bar m$ enters in only two ways:
through the ratio \labelcref{app: eq: field ren} inside the scale invariant tensors, where every
power of $\tilde H_{\mu\nu}$ comes with one inverse power of $\bar m$, and through the combination
$\bar m\,a_\mu{}^{mn}$ by which the gauge fluctuation couples to the background value. Since $\bar m$
is a $k$-independent field value, no restriction on $\bar m$ is needed and the projection on the
vierbein kinetic term measures the flow of $Y$ itself. We quote the result as the flow of $Y$ in
\Cref{app: sec: full flow}. The only scale that enters the propagators is
\al{
\mu^2=\frac{Y\bar m^2}{Z}\,,\qquad w=\frac{\mu^2}{k^2}\,,
\label{app: eq: mu2 def}
}
the mass acquired by the gauge bosons on the background \labelcref{app: eq: tilde split}.
In order to proceed the computations towards deriving flow equations, we split the vierbein and the
$SO(4)$ gauge field into background and fluctuation fields such that
\al{
&\tilde e_\mu{}^m= \bar m\,\bar e_\mu{}^m + \frac{1}{2}\tilde H_{\mu\nu} \bar e^{m\nu}\,,\\[1ex]
&\tilde A_\mu{}^{m}{}_n= \bar A_\mu{}^{m}{}_n + a_\mu{}^{m}{}_n\,.
}
The first line is \cref{app: eq: tilde split} for a general background vierbein; it is the split
used in the main text.
Here and hereafter quantities with a bar such as the fields and the covariant derivatives are defined with these background fields.
The expansion of the inverse vierbein field reads from $\delta_\mu^\nu = \delta_{m}^n \tilde e_\mu {}^m\tilde e_n{}^\nu$ as
\al{
\tilde e_m{}^\mu=\frac{1}{\bar m}\Big(\bar e_m{}^\mu - \frac{1}{2\bar m} \bar e_{m \nu} \tilde H^{\nu\mu}  + \frac{1}{4\bar m^2} \bar e_{m}{}^\alpha \tilde H_{\alpha\sigma} \tilde H^{\sigma \mu} +\cdots\Big)\,.
}
In this work we choose the background vierbein field as the flat spacetime solution
\al{
\bar e_\mu{}^m =\delta^m_\mu\,.
\label{app: eq: flat BG}
}
This choice entails a flat background metric in euclidean spacetime
\al{
\bar g_{\mu\nu}= \delta_{mn}  \bar e_\mu{}^m  \bar e_{\nu} {}^n=\delta_{\mu\nu} \,.
}
It is the absolute minimum $\tilde e_\mu{}^m=\bar m\,\delta_\mu^m$ of the introduction, and it breaks
the local $SO(4)$ and the diffeomorphisms spontaneously down to a global $SO(4)$. The fluctuations
are therefore classified by representations of this group, which is the organizing principle of the
field basis used in \Cref{app: simplified flow}.

Furthermore, the vierbein fluctuation field is expanded into symmetric and antisymmetric parts such that
\al{
\tilde H_{\mu\nu}= \tilde H^\text{(S)}_{\mu\nu} + \tilde H^\text{(A)}_{\mu\nu} \,,
\label{app: vierbein into S and A}
}
where $\tilde H^\text{(S)}_{\mu\nu}$ and $\tilde H^\text{(A)}_{\mu\nu}$ are defined in \cref{eq: antisymmetric component}.
Obviously, one has $\tilde H^{\mu}{}_\mu=\tilde H^\text{(S)}{}^{\mu}{}_\mu$.
The symmetric tensor $\tilde H^\text{(S)}_{\mu\nu}$ has 10 degrees of freedom and corresponds to the metric fluctuation in ordinary metric theories.

\subsection{Variations}
We here list useful formulas in order to obtain the Hessian from \cref{app: eq: GammaFU tilde} by
varying $\tilde e_\mu{}^m$ and $\tilde A_\mu{}^m{}_n$, that is with respect to $\tilde H_{\mu\nu}$ and
$a_\mu{}^m{}_n$. The tensors built from the vector fields alone are invariant under a constant
rescaling, so that each power of $\tilde H_{\mu\nu}$ in them is accompanied by one inverse power of
$\bar m$ according to \cref{app: eq: field ren}.
To this end, we note first that
\al{
\epsilon^{\mu\nu\alpha\beta}\epsilon_{mnab}=\det \pmat{
\delta^\mu_m & \delta^\mu_n & \delta^\mu_a & \delta^\mu_b \\[1ex]
\delta^\nu_m & \delta^\nu_n & \delta^\nu_a & \delta^\nu_b \\[1ex]
\delta^\alpha_m & \delta^\alpha_n & \delta^\alpha_a & \delta^\alpha_b \\[1ex]
\delta^\beta_m & \delta^\beta_n & \delta^\beta_a & \delta^\beta_b
}\,.
}
More specifically, one has
\al{
&\epsilon^{mnab}\epsilon_{mnab} =24\,,\nn
&\epsilon^{\mu nab}\epsilon_{mnab} =6\delta^\mu_m\,,\nn
&\epsilon^{\mu \nu ab}\epsilon_{mnab} =2(\delta^\mu_m \delta^\nu_n - \delta^\mu_n \delta^\nu_m)\,,\nn
&\epsilon^{\mu \nu \alpha b}\epsilon_{mnab}= \delta^\mu_m \delta^\nu_n \delta^\alpha_a - \delta^\mu_m \delta^\nu_a \delta^\alpha_n - \delta^\mu_n \delta^\nu_m \delta^\alpha_a + \delta^\mu_a \delta^\nu_m \delta^\alpha_n
-\delta^\mu_a \delta^\nu_n \delta^\alpha_m + \delta^\mu_n \delta^\nu_a\delta^\alpha_m\,.
}
We employ in quadratic order
\al{
\tilde e_\alpha{}^p \tilde e_\beta{}^q \tilde e_m{}^\rho \tilde e_n{}^\sigma 
&=\delta_\alpha^p \delta_\beta^q \delta^\rho_m \delta^\sigma_n
+\frac{1}{2\bar m} \left( \tilde H_\alpha{}^p \delta_\beta^q \delta_m^\rho \delta_n^\sigma + \tilde H_\beta{}^q \delta_\alpha^p \delta_m^\rho \delta_n^\sigma - \tilde H_m{}^\rho \delta_\alpha^p \delta_\beta^q \delta_n^\sigma - \tilde H_n{}^\sigma \delta_\alpha^p \delta_\beta^q \delta_m^\rho \right)\nn
&\quad
+\frac{1}{4\bar m^2} \Big( \tilde H_\alpha{}^p \tilde H_\beta{}^q \delta_m^\rho \delta_n^\sigma - \tilde H_\alpha{}^p \tilde H_m{}^\rho \delta_\beta^q \delta_n^\sigma  - \tilde H_\alpha{}^p \tilde H_n{}^\sigma \delta_\beta^q \delta_m^\rho - \tilde H_\beta{}^q \tilde H_m{}^\rho \delta_\alpha^p \delta_n^\sigma - \tilde H_\beta{}^q \tilde H_n{}^\sigma \delta_\alpha^p \delta_m^\rho  \nn
&\qquad + \tilde H_m{}^\rho \tilde H_n{}^\sigma \delta_\alpha^p \delta_\beta^q + \tilde H_m{}^\tau \tilde H_\tau{}^\rho \delta_\alpha^p \delta_\beta^q \delta_n^\sigma + \tilde H_n{}^\tau \tilde H_\tau{}^\sigma \delta_\alpha^p \delta_\beta^q \delta_m^\rho \Big)\,,
}
and 
\al{
\epsilon^{\mu\nu\alpha\beta} \epsilon_{mnpq} \tilde e_\alpha{}^p \tilde e_\beta{}^q \tilde e^{m\rho} \tilde e^{n\sigma} 
= 2\left( \delta^{\mu\rho}\delta^{\nu\sigma} -\delta^{\mu\sigma} \delta^{\nu\rho} \right) + \frac{M_1}{\bar m} +\frac{M_2}{\bar m^2}\,.
}
The term linear in $\tilde H$ is given by
\al{
M_1=\tilde H_\tau{}^\tau \left( \delta^{\mu\rho} \delta^{\nu\sigma} -\delta^{\mu\sigma}\delta^{\nu\rho} \right)
-2 \left( \tilde H^{\text{(S)}\mu\rho}\delta^{\nu\sigma} + \tilde H^{\text{(S)}\nu\sigma} \delta^{\mu\rho} - \tilde H^{\text{(S)}\mu\sigma} \delta^{\nu\rho} - \tilde H^{\text{(S)}\nu\rho}\delta^{\mu\sigma}  \right)
}
while the quadratic term reads
\al{
M_2&= \bigg[\bigg\{ \frac{1}{8} \left( \tilde H_\tau{}^\tau \tilde H_\lambda{}^\lambda - \tilde H_{\lambda\tau} \tilde H^{\tau\lambda} \right) \delta^{\mu\rho}\delta^{\nu\sigma} + \tilde H^{\text{(S)}\mu\rho} \tilde H^{\text{(S)}\nu\sigma} \nn
&\quad
+\left( \frac{3}{2}\tilde H^{\text{(S)}\rho\tau} \tilde H^{\text{(S)}}{}_\tau{}^\mu +\frac{1}{2}\tilde H^{\text{(S)}\rho\tau} \tilde H^{\text{(A)}}{}_\tau{}^\mu -\frac{1}{2}\tilde H^{\text{(A)}\rho\tau} \tilde H^{\text{(S)}}{}_\tau{}^\mu +\frac{1}{2}\tilde H^{\text{(A)}\rho\tau} \tilde H^{\text{(A)}}{}_\tau{}^\mu -\tilde H_\tau{}^\tau \tilde H^{\text{(S)}\mu\rho} \right) \delta^{\nu\sigma} \nn
&\qquad
- (\rho \leftrightarrow \sigma) \bigg\} - (\mu\leftrightarrow \nu) \bigg]\,.
}

With
\al{
\tilde F_{\mu\nu mn} =\bar F_{\mu\nu mn} +D_\mu a_{\nu mn} -D_\nu a_{\mu mn} + a_{\mu m}{}^p a_{\nu pn} -a_{\nu m}{}^p a_{\mu pn}\,,
}
and covariant derivative
\al{
D_\mu a_{\nu mn} =\p_\mu a_{\nu mn} + \bar A_{\mu m}{}^p a_{\nu pn} + \bar A_{\mu n}{}^p a_{\nu mp}\,,
}
we can expand $\Gamma_F$ up to quadratic order
\al{
\Gamma_F = \Gamma_F^{(0)} + \Gamma_F^{(1)} + \Gamma_F^{(2)}\,.
}
The first term does not involve $\tilde H$,
\al{
\Gamma_F^{(0)}  = \frac{Z}{8}\int_x \Big[ \bar F_{\mu\nu ab} \bar F^{\mu\nu ab} + 4D_\mu a_{\nu ab} \bar F^{\mu\nu ab} + (D_\mu a_{\nu ab} - D_\nu a_{\mu ab})(D^\mu a^{\nu ab} -D^\nu a^{\mu ab}) + 4a_{\mu a}{}^p a_{\nu pb} \bar F^{\mu\nu ab} \Big]\,. 
}
This is the standard result for a Yang-Mills theory in flat space. By partial integration we can write this in the form
\al{
\Gamma_F^{(0)} = \int_x \left[ \frac{Z}{8}\bar F_{\mu\nu ab}\bar F^{\mu\nu ab} -\frac{Z}{2}a_{\nu ab}D_\mu \bar F^{\mu\nu ab} \right] +\Gamma_{F,2}^{(0)} \,,
}
with 
\al{
\Gamma_{F,2}^{(0)} = \frac{Z}{4}\int_x a_{\mu ab} (\mathcal D_T)^{abcd,\mu\nu} a_{\nu cd}
}
where
\al{
(\mathcal D_T)^{abcd,\mu\nu} = - \left[ (D^\rho D_\rho)^{abcd}\delta^{\mu\nu} -(D^\mu D^\nu)^{abcd} + [D^\mu, D^\nu]^{abcd} + \bar F^{\mu\nu ac} \delta^{bd} - \bar F^{\mu\nu ad} \delta^{bc} \right]\,.
}
Using 
\al{
[D^\mu, D^\nu]a_{\nu cd} =\bar F^{\mu\nu}{}_c{}^a a_{\nu ad} + \bar F^{\mu\nu}{}_d{}^a a_{\nu ca}\,,
}
one finds that $\mathcal D_T$ involves the transverse covariant Laplacian according to ($D^2=D^\rho D_\rho$)
\al{
(\mathcal D_T)^{abcd,\mu\nu} = - (D^2 \delta^{\mu\nu} -D^\mu D^\nu)^{abcd} + 2 \left(\bar F^{\mu\nu ad}\delta^{bc} -\bar F^{\mu\nu ac}\delta^{bd}\right)\,.
}

For the term linear in $\tilde H$ one has
\al{
\Gamma_F^{(1)} = \frac{Z}{16\bar m}\int_x\left[ \tilde H_\tau{}^\tau \bar F_{\mu\nu ab} \bar F^{\mu\nu ab} -4 \tilde H^{\text{(S)}\mu\rho}\bar F_{\mu\nu ab} \bar F_\rho{}^{\nu ab} \right] + \Gamma_{F,2}^{(1)}\,,
}
with 
\al{
\Gamma_{F,2}^{(1)} =\frac{Z}{4\bar m} \int_x D_\mu a_{\nu ab}\left[ \tilde H_\tau{}^\tau \bar F^{\mu\nu ab} -2\tilde H^{\text{(S)} \mu\rho} \bar F_\rho{}^{\nu ab} +2 \tilde H^{\text{(S)}\nu \rho}\bar F_\rho{}^{\mu ab}\right]\,.
}
Finally, the quadratic term in $\tilde H$ reads
\al{
\Gamma_F^{(2)} &=\frac{Z}{16\bar m^2} \int_x \Bigg[ 2 \bar F_{\mu\nu ab}\bar F_{\rho\sigma}{}^{ab} \tilde H^{\text{(S)}\mu\rho}\tilde H^{\text{(S)}\nu\sigma} +\bar F_{\mu\nu ab} \bar F_\rho{}^{\nu ab}\Big\{ 3 \tilde H^{\text{(S)}\rho\sigma} \tilde H^{\text{(S)}}{}_\sigma{}^\mu -2 \tilde H^{\text{(S)}\mu\rho}\tilde H_\sigma{}^\sigma  \nn
&\qquad
+ \tilde H^{\text{(A)}\rho\sigma}\tilde H^{\text{(A)}}{}_\sigma{}^\mu + 2\tilde H^{\text{(S)}\rho\sigma} \tilde H^{\text{(A)}}{}_\sigma{}^\mu \Big\}
+\frac{1}{4} \bar F_{\mu\nu ab}\bar F^{\mu\nu ab} \Big( \tilde H_\rho{}^\rho \tilde H_\sigma{}^\sigma - \tilde H_{\rho\sigma} \tilde H^{\sigma \rho}\Big) \Bigg]\,.
\label{app: eq: Gamma2F}
}
We observe that for $\bar F_{\mu\nu ab}\bar F_\rho{}^{\nu ab}\sim \delta_{\mu\rho}$ the antisymmetric fluctuation $\tilde H^{\text{(A)}}$ decouples from the other fluctuations.

The expansion of $\Gamma_U$ up to quadratic order in the fluctuations can be partly taken from Ref.~\cite{Wetterich:2021ywr},
\al{
\Gamma_U =\Gamma_U^{(0)} + \Gamma_U^{(1)} + \Gamma_U^{(2)}\,,
}
where
\al{
\Gamma^{(0)}_U& = \frac{Y}{4} \int_x \Bigg[ -\frac{1}{2}\tilde H^{\text{(S)}}_{\mu\nu} (\p^2 \delta_\rho^\nu -\p^\nu \p_\rho) \tilde H^{\text{(S)}\rho\mu} -\frac{1}{4} \tilde H^{\text{(A)}}_{\mu\nu} \p^2 \tilde H^{\text{(A)}\mu\nu} -\tilde H^{\text{(A)}}_{\mu\nu} \p^\nu \p_\rho \tilde H^{\text{(S)}\rho\mu} \nn
&\qquad
+\bar m\,a^{\mu\nu\rho} \left(  \p_\nu \tilde H^{\text{(S)}}_{\mu\rho}  -\p_\rho \tilde H^{\text{(S)}}_{\mu\nu} -\p_\mu \tilde H^{\text{(A)}}_{\nu\rho} \right) + \bar m^2\,a^{\mu\nu\rho} a_{\mu\nu\rho}\Bigg] \,.
} 
Here $\Gamma_U^{(1)}$ comprises the terms linear in $\bar A_{\mu\nu\rho}$, while $\Gamma_U^{(2)}$ includes the terms quadratic in $\bar A_{\mu\nu\rho}$. 
The terms linear and quadratic in $\bar A$ are most easily extracted from 
\al{
\Gamma_U =\frac{Y}{4\bar m^2}\int_x \tilde e\, \tilde U^{\mu mn}\tilde U_{\mu mn}\,,
}
where
\al{
\tilde U_{\mu mn} = \bar m\Big[ - (\bar A_{\mu mn} + a_{\mu mn}) + \omega_{\mu mn}\Big]\,,
}
and
\al{
\omega_{\mu mn} = \frac{1}{2}\tilde e_m{}^\nu \p_\mu \tilde H_{\nu  n} - \widetilde \Gamma_{\mu mn}\,.
}
The Levi-Civita connection does not involve the gauge fields
\al{
\widetilde \Gamma_{\mu mn} = \tilde e_m{}^\nu \tilde e_n{}^\rho \widetilde \Gamma_{\mu \nu\rho}\,,
}
with
\al{
&\widetilde \Gamma_{\mu\nu\rho} = \frac{1}{2} (\p_\mu \tilde g_{\nu\rho} + \p_\nu \tilde g_{\mu\rho} -\p_\rho \tilde g_{\mu\nu})\,,&
&\tilde g_{\mu\nu} =\tilde e_\mu{}^m \tilde e_{\nu m}\,.
}
Its expansion starts with terms linear in $\tilde H$ according to 
\al{
\p_\rho \tilde g_{\mu\nu} = \bar m\,\p_{\rho} \tilde H^{\text{(S)}}_{\mu\nu} +\frac{1}{4}(\tilde H_{\mu}{}^\sigma \p_\rho \tilde H_{\nu \sigma} + \tilde H_\nu{}^\sigma \p_\rho \tilde H_{\mu \sigma})\,,
}
where we recall that for $\tilde H$, $\bar A$, $a$, the indices are changed with $\bar e_\mu{}^m= \delta_{\mu}^m$ and $\delta_{\mu\nu}$ according to the flat background.

The expansion of 
\al{
\Gamma_U =\frac{Y}{4} \int_x \tilde e\, \tilde g^{\mu\rho}\Big\{ \omega_\rho{}^{mn}\omega_{\mu mn} + (\bar A_\rho{}^{mn} + a_\rho{}^{mn})(\bar A_{\mu mn} + a_{\mu mn}) - 2 \omega_{\rho}{}^{mn}(\bar A_{\mu mn} + a_{\mu mn})\Big\}
}
needs $\tilde e\, \tilde g^{\mu\nu}$ in second order in $\tilde H$
\al{
\frac{\tilde e\, \tilde g^{\mu\rho}}{\bar m^2} &= \delta^{\mu\rho} +\frac{1}{\bar m}\Big(- \tilde H^{\text{(S)}\mu\rho} +\frac{1}{2}\tilde H_\sigma{}^\sigma \delta^{\mu\rho}\Big) \nn
&\quad+\frac{1}{\bar m^2}\Big[-\frac{1}{2}\tilde H_\sigma{}^\sigma \tilde H^{\text{(S)}\mu\rho} +\frac{1}{8} (\tilde H_\tau{}^\tau \tilde H_\sigma{}^\sigma - \tilde H_\tau{}^\sigma \tilde H_\sigma{}^\tau) \delta^{\mu \rho}
+\frac{1}{4} (\tilde H^\mu{}_\sigma \tilde H^{\sigma \rho} +\tilde H^\rho{}_\sigma \tilde H^{\sigma\mu} + \tilde H_\sigma{}^\mu \tilde H^{\sigma\rho})\Big]\,.
\label{app: eq: eg expansion}
}
Here we employ
\al{
\frac{\tilde e}{\bar m^4}&= 1 +\frac{1}{2\bar m}\tilde H_\mu{}^\mu + \frac{1}{8\bar m^2} \left( \tilde H_\mu{}^\mu \tilde H_\nu{}^\nu  -\tilde H_\mu{}^\nu \tilde H_\nu{}^\mu \right)\nn
&= 1 +\frac{1}{2\bar m}\tilde H_\mu{}^\mu + \frac{1}{8\bar m^2} \left(\tilde H_\mu{}^\mu \tilde H_\nu{}^\nu - \tilde H^{\text{(S)}\mu \nu} \tilde H^{\text{(S)}}_{\mu\nu} + \tilde H^{\text{(A)}\mu \nu} \tilde H^{\text{(A)}}_{\mu\nu}\right)\,,
}
and
\al{
\bar m^2\,\tilde g^{\mu\nu} = \delta^{\mu\nu} - \frac{1}{\bar m}\tilde H^{\text{(S)}\mu\nu} +\frac{1}{4\bar m^2}\Big\{ \tilde H^\mu{}_\sigma \tilde H^{\sigma \nu} + \tilde H^\nu{}_\sigma \tilde H^{\sigma \mu} + \tilde H_\sigma{}^\mu \tilde H^{\sigma \nu} \Big\}\,.
}
For the terms $\sim \omega^2$, $a^2$, $\omega a$ we can take $\tilde e\, \tilde g^{\mu\rho} =\bar m^2\delta^{\mu\rho}$. This yields $\Gamma_U^{(0)}$. The term quadratic in $\bar A$ needs \cref{app: eq: eg expansion} up to the order $\tilde H^2$,
\al{
\Gamma_U^{(2)} &=\frac{Y\bar m^2}{4} \int_x \bigg\{ \bar A^{\alpha\beta\gamma} \bar A_{\alpha\beta\gamma} \left[1 +\frac{1}{2\bar m}\tilde H_\sigma{}^\sigma +\frac{1}{8\bar m^2}\left(\tilde H_\rho{}^\rho \tilde H_\sigma{}^\sigma  - \tilde H^{\text{(S)}\mu \nu} \tilde H^{\text{(S)}}_{\mu\nu} + \tilde H^{\text{(A)}\mu \nu} \tilde H^{\text{(A)}}_{\mu\nu} \right) \right] \nn
&\qquad
- \bar A_\rho{}^{\alpha\beta} \bar A_{\mu\alpha\beta} \Big[ \frac{1}{\bar m}\tilde H^{\text{(S)}\mu\rho} \left(1 +\frac{1}{2\bar m}\tilde H_\sigma{}^\sigma \right)
-\frac{1}{4\bar m^2} \Big( 3 \tilde H^{\text{(S)}\mu}{}_\sigma \tilde H^{\text{(S)}\rho\sigma} - \tilde H^{\text{(A)}\mu}{}_\sigma \tilde H^{\text{(A)}\rho\sigma} + 2\tilde H^{\text{(S)}\mu}{}_\sigma \tilde H^{\text{(A)}\sigma\rho}\Big)\Big] \bigg\}\,.
}

Finally, the term linear in $\bar A$ needs \cref{app: eq: eg expansion} up to linear order
\al{
\Gamma_U^{(1)}=\frac{Y\bar m^2}{2}\int_x \left[ \delta^{\mu \rho} \left( 1+ \frac{1}{2\bar m}\tilde H_\sigma{}^\sigma \right) -\frac{1}{\bar m}\tilde H^{\text{(S)}\mu\rho} \right] (a_\rho{}^{mn} - \omega_\rho{}^{mn}) \bar A_{\mu mn}\,.
}
We need the expansion of $\omega_\rho{}^{mn}$ up to quadratic order in $\tilde H$. From
\al{
\omega_{\mu\nu\rho}=\frac{1}{2}\Big\{ \tilde e_{\mu p}(\p_\rho \tilde e_\nu{}^p -\p_\nu \tilde e_\rho{}^p) + \tilde e_{\nu p}(\p_\rho \tilde e_{\mu}{}^p - \p_\mu \tilde e_\rho{}^p) + \tilde e_{\rho p}(\p_\mu \tilde e_\nu{}^p - \p_\nu \tilde e_\mu{}^p) \Big\}
}
we infer
\al{
\omega_\mu{}^{mn} &=\frac{1}{4} \Big\{ \tilde e_{\mu p} \tilde e^{m \nu} \tilde e^{n \rho} (\p_\rho \tilde H_\nu{}^p -\p_\nu \tilde H_\rho{}^p) 
+ \tilde e^{n \nu} (\p_\nu \tilde H_\mu{}^m -\p_\mu \tilde H_\nu{}^m) + \tilde e^{m\nu} (\p_\mu \tilde H_\nu{}^n -\p_\nu \tilde H_\mu{}^n) \Big\}\nn
&= \frac{1}{2\bar m}\Big\{ \p^n \tilde H^{\text{(S)}}{}_\mu{}^m  -\p^m \tilde H^{\text{(S)}}{}_\mu{}^n + \p_\mu \tilde H^{\text{(A)}mn} \Big\} \nn
&\quad
+ \frac{1}{8\bar m^2} \Big\{ 2\tilde H^{m\nu} \p_\nu \tilde H^{\text{(S)}}{}_\mu{}^n - \tilde H^{m\nu}\p_\mu \tilde H_\nu{}^n + \tilde H^{n\nu}\p^m \tilde H_{\nu\mu} 
-\tilde H_{\mu\nu}\p^m \tilde H^{n\nu} - (m \leftrightarrow n) \Big\}\,.
}
This yields
\al{
\Gamma_U^{(1)} &=\frac{Y\bar m^2}{4} \int_x \bigg\{ \frac{1}{\bar m}( \p_\nu \tilde H^{\text{(S)}}_{\mu\rho}  -\p_\rho \tilde H^{\text{(S)}}_{\mu\nu} - \p_\mu \tilde H^{\text{(A)}}_{\nu\rho} ) \left[ \left(1 +\frac{1}{2\bar m}\tilde H_\sigma{}^\sigma \right)\bar A^{\mu\nu\rho} - \frac{1}{\bar m}\tilde H^\text{(S)}{}^\mu{}_\sigma \bar A^{\sigma \nu\rho} \right] \nn
&\qquad
-\frac{1}{4\bar m^2} \Big\{ 2\tilde H^{m\nu} \p_\nu \tilde H^{\text{(S)}}{}^{\mu n} - \tilde H^{m\nu}\p^\mu \tilde H_\nu{}^n + \tilde H^{n\nu}\p^m \tilde H_{\nu}{}^\mu 
-\tilde H^\mu{}_{\nu}\p^m \tilde H^{n\nu} - (m \leftrightarrow n) \Big\}\bar A_{\mu mn}
\nn
&\qquad+ 2a_{\mu\nu\rho}\left[ \left( 1 +\frac{1}{2\bar m}\tilde H_\sigma{}^\sigma\right) \bar A^{\mu\nu\rho} -\frac{1}{\bar m}\tilde H^{\text{(S)}}{}^\mu{}_\sigma \bar A^{\sigma \nu\rho} \right] \bigg\}\,.
}

\subsection{Background gauge field}
\label{app: sec: bg gauge field}

For the extraction of the flow of $Z$ and $Y$ we use the background gauge fields of
\cref{eq:BGset}, for which
\al{
&\bar F_{\mu\nu ab} \bar F_\rho{}^{\nu ab} =6 \bar F^2 \delta_{\mu\rho}\,,&
&\bar F_{\mu\nu ab} \bar F^{\mu\nu ab}=24\bar F^2\,.
\label{app: eq: F contractions}
}
Throughout the appendix we work with the explicit solution
\al{
\bar F_{\mu\nu ab} =\bar F\left( \delta_{\mu a}\delta_{\nu b} -\delta_{\mu b}\delta_{\nu a}\right)\,,
\label{eq: background used}
}
realized by the gauge field configuration given in the main text, with $\bar F=4c/(c+r^2)^2$ and the
covariantly conserved field strength \labelcref{app: eq: DF zero}.

On this background only the symmetric fluctuation $\tilde H^{\text{(S)}}_{\mu\nu}$ and the gauge field
fluctuations $a_{\nu ab}$ contribute to $\Gamma_F$. This contribution is the same as for Einstein
gravity with metric fluctuation $\tilde g_{\mu\nu}=\bar m^2\delta_{\mu\nu}+\bar m\,\tilde H^{\text{(S)}}_{\mu\nu}$. In
$\Gamma_U^{(2)}$, on the other hand, the mixing term between $\tilde H^{\text{(S)}}$ and $\tilde H^{\text{(A)}}$
does not vanish, because of the contribution $\sim x_\mu x_\rho$ to
$\bar A_{\rho\nu\sigma}\bar A_\mu{}^{\nu\sigma}$.

\section{Hessians}
Here, we summarize the action in second-order of fluctuation fields. From $\Gamma_F$,
\al{
&\Gamma_F^{(aa)}= \frac{Z}{4}\int_x a_{\mu ab} (\mathcal D_T)^{abcd,\mu\nu} a_{\nu cd}\,,\\
&\Gamma_F^{(aH)}= \frac{Z}{4\bar m}\int_xD_\mu a_{\nu ab}\Big[ \tilde H_\tau{}^\tau \bar F^{\mu\nu ab} -2 \tilde H^{\text{(S)}\mu\rho} \bar F_\rho{}^{\nu ab} + 2 \tilde H^{\text{(S)}\nu \rho}\bar F_\rho{}^{\mu ab} \Big]\,,\\
&\Gamma_F^{(HH)}= \frac{Z}{16\bar m^2} \int_x \Bigg[ 2 \bar F_{\mu\nu ab}\bar F_{\rho\sigma}{}^{ab} \tilde H^{\text{(S)}\mu\rho}\tilde H^{\text{(S)}\nu\sigma} +\bar F_{\mu\nu ab} \bar F_\rho{}^{\nu ab}\Big\{ 3 \tilde H^{\text{(S)}\rho\sigma} \tilde H^{\text{(S)}}{}_\sigma{}^\mu -2 \tilde H^{\text{(S)}\mu\rho}\tilde H_\sigma{}^\sigma 
+ \tilde H^{\text{(A)}\rho\sigma}\tilde H^{\text{(A)}}{}_\sigma{}^\mu + 2\tilde H^{\text{(S)}\rho\sigma} \tilde H^{\text{(A)}}{}_\sigma{}^\mu \Big\}\nn
&\qquad \qquad  +\frac{1}{4} \bar F_{\mu\nu ab}\bar F^{\mu\nu ab} \Big( \tilde H_\rho{}^\rho \tilde H_\sigma{}^\sigma - \tilde H_{\rho\sigma} \tilde H^{\sigma \rho}\Big) \Bigg]\,,
}
while from $\Gamma_U$,
\al{
&\Gamma_U^{(aa)}= \frac{Y\bar m^2}{4} \int_x  a^{\mu\nu\rho} a_{\mu\nu\rho}\,, \\
&\Gamma_U^{(aH)}=\frac{Y\bar m}{4} \int_x a^{\mu\nu\rho} \bigg\{  \left(  \p_\nu \tilde H^{\text{(S)}}_{\mu\rho}  -\p_\rho \tilde H^{\text{(S)}}_{\mu\nu}  \right) + \tilde H^{\text{(S)}}{}_\sigma{}^\sigma \bar A_{\mu\nu\rho} - 2\tilde H^{\text{(S)}}{}_{\mu\sigma} \bar A^{\sigma }{}_{\nu\rho} \bigg\}
- \frac{Y\bar m}{4} \int_x \bigg\{ a^{\mu\nu\rho} \left( \p_\mu \tilde H^{\text{(A)}}_{\nu\rho} \right) \bigg\} 
\,,
 \\
&\Gamma^{(HH)}_U= \frac{Y}{4} \int_x \bigg\{ -\frac{1}{2}\tilde H^{\text{(S)}}_{\mu\nu} (\p^2 \delta_\rho^\nu \delta_\sigma^\mu -\p^\nu \p_\rho \delta_\sigma^\mu) \tilde H^{\text{(S)}\rho\sigma} -\frac{1}{4} \tilde H^{\text{(A)}}_{\mu\nu} \p^2 \tilde H^{\text{(A)}\mu\nu} -\tilde H^{\text{(A)}}_{\mu\nu} \p^\nu \p_\rho \tilde H^{\text{(S)}\rho\mu} 
\bigg\}\nn
&\qquad\qquad
+\frac{Y}{4} \int_x \bigg\{ ( \p_\nu \tilde H^{\text{(S)}}_{\mu\rho}  -\p_\rho \tilde H^{\text{(S)}}_{\mu\nu} - \p_\mu \tilde H^{\text{(A)}}_{\nu\rho} ) \left[ \frac{1}{2}\tilde H_\sigma{}^\sigma \bar A^{\mu\nu\rho} - \tilde H^\text{(S)}{}^\mu{}_\sigma \bar A^{\sigma \nu\rho} \right] \nn
&\qquad\qquad\qquad
-\frac{1}{4} \Big\{ 2\tilde H^{m\nu} \p_\nu \tilde H^{\text{(S)}}{}^{\mu n} - \tilde H^{m\nu}\p^\mu \tilde H_\nu{}^n + \tilde H^{n\nu}\p^m \tilde H_{\nu}{}^\mu 
-\tilde H^\mu{}_{\nu}\p^m \tilde H^{n\nu} - (m \leftrightarrow n) \Big\}\bar A_{\mu mn}\bigg\}\nn
&\qquad \qquad
+
\frac{Y}{4} \int_x \bigg\{ \bar A^{\alpha\beta\rho} \bar A_{\alpha\beta\rho} \left[ \frac{1}{8}\left(\tilde H_\rho{}^\rho \tilde H_\sigma{}^\sigma  - \tilde H^{\text{(S)}\mu \nu} \tilde H^{\text{(S)}}_{\mu\nu} + \tilde H^{\text{(A)}\mu \nu} \tilde H^{\text{(A)}}_{\mu\nu} \right) \right] \nn
&\qquad\qquad\qquad
- \bar A_\rho{}^{\nu\sigma} \bar A_{\mu\nu\sigma} \Big[  \frac{1}{2} \tilde H^{\text{(S)}\mu\rho}  \tilde H_\sigma{}^\sigma
-\frac{1}{4} \Big( 3 \tilde H^{\text{(S)}\mu}{}_\sigma \tilde H^{\text{(S)}\rho\sigma} - \tilde H^{\text{(A)}\mu}{}_\sigma \tilde H^{\text{(A)}\rho\sigma} + 2\tilde H^{\text{(S)}\mu}{}_\sigma \tilde H^{\text{(A)}\sigma\rho}\Big)\Big] \bigg\}\,.
}

\subsection{The Hessian in the basis $(\tilde H^{(\rm S)}_{\mu\nu},\,\tilde H^{(\rm A)}_{\mu\nu},\,a_{\mu mn})$}
It is convenient to organize $\Gamma_U$ by writing it in terms of
\al{
&\Gamma_U=\frac{Y}{4\bar m^2}\int_x \tilde e\,\tilde g^{\mu\rho}\, \tilde U_\mu{}^{mn} \tilde U_{\rho mn}\,,&
&\tilde U_{\mu mn}= \bar m\big(\omega_{\mu mn}-\bar A_{\mu mn}-a_{\mu mn}\big)\,,
}
and expanding the two $\tilde H$-dependent factors,
\al{
&\bar m\,\omega_\mu{}^{mn}=\varpi_\mu{}^{mn}+\frac{\Omega_\mu{}^{mn}}{\bar m}+{\mathcal O}\big(\tilde H^3/\bar m^2\big)\,,\\
&\frac{\tilde e\,\tilde g^{\mu\rho}}{\bar m^2}=\delta^{\mu\rho}+\frac{G^{\mu\rho}_{(1)}}{\bar m}+\frac{G^{\mu\rho}_{(2)}}{\bar m^2}+{\mathcal O}\big(\tilde H^3/\bar m^3\big)\,,
}
with
\begin{subequations}
\label{eq:severaltensors}
\al{
\varpi_\mu{}^{mn}&=\underbrace{\frac{1}{2}\left( \p^n \tilde H^\text{(S)}{}_\mu{}^m -\p^m \tilde H^\text{(S)}{}_\mu{}^n \right)}_{\textstyle \varpi^\text{(S)}_\mu{}^{mn}}
+\underbrace{\frac{1}{2}\p_\mu \tilde H^{\text{(A)}mn}}_{\textstyle \varpi^\text{(A)}_\mu{}^{mn}}\,,
\\[1ex]
\Omega_\mu{}^{mn}&=\frac{1}{8}\Big\{ 2\tilde H^{m\nu}\p_\nu \tilde H^\text{(S)}{}_\mu{}^n - \tilde H^{m\nu}\p_\mu \tilde H_\nu{}^n
+\tilde H^{n\nu}\p^m \tilde H_{\nu\mu}-\tilde H_{\mu\nu}\p^m \tilde H^{n\nu}-(m\leftrightarrow n)\Big\}\,,
\\[1ex]
G^{\mu\rho}_{(1)}&=\frac{1}{2}\tilde H^{\text{(S)}\sigma}{}_\sigma\,\delta^{\mu\rho}-\tilde H^{\text{(S)}\mu\rho}\,,
\\[1ex]
G^{\mu\rho}_{(2)} &=\frac{1}{8}\Big[ (\tilde H^{\text{(S)}\sigma}{}_\sigma)^2 - \tilde H^\text{(S)}_{\sigma\tau}\tilde H^{\text{(S)}\tau\sigma}
-\tilde H^\text{(A)}_{\sigma\tau}\tilde H^{\text{(A)}\tau\sigma}\Big]\delta^{\mu\rho}
-\frac{1}{2}\tilde H^{\text{(S)}\sigma}{}_\sigma \tilde H^{\text{(S)}\mu\rho}\nn
&\quad
+\frac{1}{4}\Big[ 3\tilde H^{\text{(S)}\mu}{}_\sigma \tilde H^{\text{(S)}\sigma\rho}+\tilde H^{\text{(A)}\mu}{}_\sigma \tilde H^{\text{(A)}\sigma\rho}
+\tilde H^{\text{(S)}\mu}{}_\sigma \tilde H^{\text{(A)}\sigma\rho}-\tilde H^{\text{(A)}\mu}{}_\sigma \tilde H^{\text{(S)}\sigma\rho}\Big]\,.
}
\end{subequations}
Then the part of $\Gamma_U$ quadratic in the fluctuations is written as 
\al{
\Gamma_U\Big|_\text{quad}&=\frac{Y}{4}\int_x\Big[ (\varpi-\bar m a)_\mu{}^{mn}(\varpi-\bar m a)^\mu{}_{mn}
-2\,\Omega_\mu{}^{mn}\bar A^\mu{}_{mn}
-2\,G^{\mu\rho}_{(1)}\bar A_\mu{}^{mn}(\varpi-\bar m a)_{\rho mn}
+G^{\mu\rho}_{(2)}\bar A_\mu{}^{mn}\bar A_{\rho mn}\Big]\,.
}
Since $\Omega$ and $G_{(2)}$ are quadratic in $\tilde H$, they split as
$\Omega=\Omega_\text{SS}+\Omega_\text{SA}+\Omega_\text{AA}$ and
$G_{(2)}=G_{(2)}^\text{SS}+G_{(2)}^\text{SA}+G_{(2)}^\text{AA}$ according to how many
$\tilde H^\text{(S)}$ and $\tilde H^\text{(A)}$ they contain, while $G_{(1)}$ involves only $\tilde H^\text{(S)}$.
Introducing the notations $X\!\cdot\!Y=X_\mu{}^{mn}Y^\mu{}_{mn}$, ${\mathcal F}_{\mu\rho}=\bar F_{\mu\nu ab}\bar F_\rho{}^{\nu ab}$ and ${\mathcal F}^2=\bar F_{\mu\nu ab}\bar F^{\mu\nu ab}$, the Hessian reads
\al{
\Gamma_k^{(2)}=\frac{1}{2}\int_x
\pmat{
\tilde H^\text{(S)}_{\mu\nu} & \tilde H^\text{(A)}_{\mu\nu} & a_{\mu mn}}
\pmat{
{\mathcal M}_\text{SS} & {\mathcal M}_\text{SA} & {\mathcal M}_\text{Sa}\\[1ex]
{\mathcal M}_\text{SA}^{T} & {\mathcal M}_\text{AA} & {\mathcal M}_\text{Aa}\\[1ex]
{\mathcal M}_\text{Sa}^{T} & {\mathcal M}_\text{Aa}^{T} & {\mathcal M}_{aa}}
\pmat{\tilde H^\text{(S)}_{\rho\sigma}\\[1ex] \tilde H^\text{(A)}_{\rho\sigma}\\[1ex] a_{\lambda pq}}\,,
\label{app: eq: Hessian matrix}
}
where the blocks are defined by the bilinear forms
\al{
\frac{1}{2}\tilde H^\text{(S)}{\mathcal M}_\text{SS}\tilde H^\text{(S)}&=
\frac{Y}{4}\Big[\varpi^\text{(S)}\!\cdot\!\varpi^\text{(S)}-2\,\Omega_\text{SS}{}_\mu{}^{mn}\bar A^\mu{}_{mn}
-2G^{\mu\rho}_{(1)}\bar A_\mu{}^{mn}\varpi^\text{(S)}_{\rho mn}+G^{\mu\rho\,\text{SS}}_{(2)}\bar A_\mu{}^{mn}\bar A_{\rho mn}\Big]\nn
&\quad+\frac{Z}{16\bar m^2}\Big[2\bar F_{\mu\nu ab}\bar F_{\rho\sigma}{}^{ab}\tilde H^{\text{(S)}\mu\rho}\tilde H^{\text{(S)}\nu\sigma}
+{\mathcal F}_{\mu\rho}\big(3\tilde H^{\text{(S)}\rho\sigma}\tilde H^\text{(S)}{}_\sigma{}^\mu-2\tilde H^{\text{(S)}\mu\rho}\tilde H^{\text{(S)}\sigma}{}_\sigma\big)\nn
&\qquad\qquad+\frac{1}{4}{\mathcal F}^2\big((\tilde H^{\text{(S)}\rho}{}_\rho)^2-\tilde H^\text{(S)}_{\rho\sigma}\tilde H^{\text{(S)}\sigma\rho}\big)\Big]\,,\\[2ex]
\frac{1}{2}\tilde H^\text{(A)}{\mathcal M}_\text{AA}\tilde H^\text{(A)}&=
\frac{Y}{4}\Big[\varpi^\text{(A)}\!\cdot\!\varpi^\text{(A)}-2\,\Omega_\text{AA}{}_\mu{}^{mn}\bar A^\mu{}_{mn}
+G^{\mu\rho\,\text{AA}}_{(2)}\bar A_\mu{}^{mn}\bar A_{\rho mn}\Big]\nn
&\quad+\frac{Z}{16\bar m^2}\Big[{\mathcal F}_{\mu\rho}\tilde H^{\text{(A)}\rho\sigma}\tilde H^\text{(A)}{}_\sigma{}^\mu
-\frac{1}{4}{\mathcal F}^2 \tilde H^\text{(A)}_{\rho\sigma}\tilde H^{\text{(A)}\sigma\rho}\Big]\,,\\[2ex]
\tilde H^\text{(S)}{\mathcal M}_\text{SA}\tilde H^\text{(A)}&=
\frac{Y}{4}\Big[2\,\varpi^\text{(S)}\!\cdot\!\varpi^\text{(A)}-2\,\Omega_\text{SA}{}_\mu{}^{mn}\bar A^\mu{}_{mn}
-2G^{\mu\rho}_{(1)}\bar A_\mu{}^{mn}\varpi^\text{(A)}_{\rho mn}+G^{\mu\rho\,\text{SA}}_{(2)}\bar A_\mu{}^{mn}\bar A_{\rho mn}\Big]\nn
&\quad+\frac{Z}{8\bar m^2}\,{\mathcal F}_{\mu\rho}\tilde H^{\text{(S)}\rho\sigma}\tilde H^\text{(A)}{}_\sigma{}^\mu\,,\\[2ex]
\tilde H^\text{(S)}{\mathcal M}_\text{Sa}\,a&=\frac{Y\bar m}{2}\Big[-\varpi^\text{(S)}\!\cdot\!a
+G^{\mu\rho}_{(1)}\bar A_\mu{}^{mn}a_{\rho mn}\Big]\nn
&\quad+\frac{Z}{4\bar m}D_\mu a_{\nu ab}\Big[\tilde H^{\text{(S)}\tau}{}_\tau \bar F^{\mu\nu ab}-2\tilde H^{\text{(S)}\mu\rho}\bar F_\rho{}^{\nu ab}
+2\tilde H^{\text{(S)}\nu\rho}\bar F_\rho{}^{\mu ab}\Big]\,,\\[2ex]
\tilde H^\text{(A)}{\mathcal M}_\text{Aa}\,a&=-\frac{Y\bar m}{2}\,\varpi^\text{(A)}\!\cdot\!a
=-\frac{Y\bar m}{4}a^{\mu\nu\rho}\p_\mu \tilde H^\text{(A)}_{\nu\rho}\,,\\[2ex]
\frac{1}{2}a\,{\mathcal M}_{aa}\,a&=\frac{Y\bar m^2}{4}a^{\mu mn}a_{\mu mn}
+\frac{Z}{4}a_{\mu ab}({\mathcal D}_T)^{abcd,\mu\nu}a_{\nu cd}\,.
}

\subsection{Hessians for the explicit background}
\label{app: sec: compact hessians}

For the configuration \labelcref{eq: background used} the invariants take the following forms:
\al{
&{\mathcal F}_{\mu\rho}=\bar F_{\mu\nu ab}\bar F_\rho{}^{\nu ab}=6\bar F^2\delta_{\mu\rho}\,,&
&{\mathcal F}^2=\bar F_{\mu\nu ab}\bar F^{\mu\nu ab}=24\bar F^2\,,\nn
&{\mathcal A}_{\mu\rho}=\bar A_\mu{}^{mn}\bar A_{\rho mn}=\frac{2\bar F}{c}\big(r^2\delta_{\mu\rho}-x_\mu x_\rho\big)\,,&
&{\mathcal A}^2=\bar A^{\mu mn}\bar A_{\mu mn}=\frac{6\bar Fr^2}{c}\,.
\label{app: eq: bg invariants}
}
Inserting these into the blocks of \cref{app: eq: Hessian matrix}, each part in $\Gamma_F$ boils down to 
\al{
&\frac{1}{2}\tilde H^\text{(S)}{\mathcal M}_\text{SS}\tilde H^\text{(S)}\bigg|_{\Gamma_F}=\frac{ZF^2}{16\bar m^2}\Big[-2\big(\tilde H^{\text{(S)}\mu}{}_\mu\big)^2+8\,\tilde H^{\text{(S)}\mu\nu}\tilde H^\text{(S)}{}_{\nu\mu}\Big]\,,\\
&\frac{1}{2}\tilde H^\text{(A)}{\mathcal M}_\text{AA}\tilde H^\text{(A)}\bigg|_{\Gamma_F}=0\,,\\
&\tilde H^\text{(S)}{\mathcal M}_\text{SA}\tilde H^\text{(A)}\bigg|_{\Gamma_F}=0\,,\\
&\tilde H^\text{(S)}{\mathcal M}_\text{Sa}\,a\bigg|_{\Gamma_F}
=\frac{ZF}{4\bar m}\Big[2\tilde H^{\text{(S)}}{}_\tau{}^\tau\,D^\mu a^\nu{}_{\mu\nu}
-4\tilde H^{\text{(S)}\mu\rho}\,D_\mu a_{\nu\rho\nu}+4\tilde H^{\text{(S)}\nu\rho}\,D_\mu a_{\nu\rho\mu}\Big]\,,\\
&\frac{1}{2}a\,{\mathcal M}_{aa}\,a\bigg|_{\Gamma_F}
=\frac{Z}{4}a_{\mu ab}({\mathcal D}_T)^{abcd,\mu\nu}a_{\nu cd}\,.
\label{app: eq: bg GammaF blocks}
}
Note here that $\tilde H^\text{(A)}{\mathcal M}_\text{AA}\tilde H^\text{(A)}|_{\Gamma_F}$ and $\tilde H^\text{(S)}{\mathcal M}_\text{SA}\tilde H^\text{(A)}|_{\Gamma_F}$ terms in $\Gamma_F$ vanish.
This is because one has ${\mathcal F}_{\mu\rho}\tilde H^{\text{(A)}\rho\sigma}\tilde H^\text{(A)}{}_\sigma{}^\mu=6\bar F^2\tilde H^\text{(A)}_{\rho\sigma}\tilde H^{\text{(A)}\sigma\rho}$, which cancels the ${\mathcal F}^2$ term, while ${\mathcal F}_{\mu\rho}\tilde H^{\text{(S)}\rho\sigma}\tilde H^\text{(A)}{}_\sigma{}^\mu\propto
\tilde H^{\text{(S)}\mu\sigma}\tilde H^\text{(A)}{}_{\sigma\mu}=0$. 
Hence on this background, $\tilde H^\text{(A)}$ does not couple to the gauge sector at all.
On the other hand, in $\Gamma_U$, one has
\al{
&\frac{1}{2}\tilde H^\text{(A)}{\mathcal M}_\text{AA}\tilde H^\text{(A)}\bigg|_{\Gamma_U}
=\frac{Y}{4}\Big[\varpi^\text{(A)}\!\cdot\!\varpi^\text{(A)}
-2\,\Omega_\text{AA}{}_\mu{}^{mn}\bar A^\mu{}_{mn}+G^{\mu\rho\,\text{AA}}_{(2)}\bar A_\mu{}^{mn}\bar A_{\rho mn}\Big]\,,\nn
&\tilde H^\text{(S)}{\mathcal M}_\text{SA}\tilde H^\text{(A)}\bigg|_{\Gamma_U}=\frac{Y}{4}\Big[2\varpi^\text{(S)}\!\cdot\!\varpi^\text{(A)}
-2\,\Omega_\text{SA}{}_\mu{}^{mn}\bar A^\mu{}_{mn}
-2G^{\mu\rho}_{(1)}\bar A_\mu{}^{mn}\varpi^\text{(A)}_{\rho mn}
+G^{\mu\rho\,\text{SA}}_{(2)}\bar A_\mu{}^{mn}\bar A_{\rho mn}\Big]\,,\nn
&\tilde H^\text{(A)}{\mathcal M}_\text{Aa}\,a\bigg|_{\Gamma_U}=-\frac{Y\bar m}{4}a^{\mu\nu\rho}\p_\mu \tilde H^\text{(A)}_{\nu\rho}\,.
}
The $\tilde H^\text{(S)}$--$\tilde H^\text{(A)}$ mixing term does not vanish, because ${\mathcal A}_{\mu\rho}$ in
\cref{app: eq: bg invariants} contains the piece $\propto x_\mu x_\rho$ and is therefore not
proportional to $\delta_{\mu\rho}$.

\subsection{Free parts}
\label{app: sec: free parts}

Setting $\bar A_\mu{}^{mn}=0$ (and hence $\bar F_{\mu\nu ab}=0$) in \cref{app: eq: Hessian matrix} leaves the free
part of the Hessian. It takes the compact form
\al{
\Gamma_k^{(2)}\bigg|_\text{free}=\int_x\bigg[\frac{Y}{4}\big(\varpi-\bar m a\big)_\mu{}^{mn}\big(\varpi-\bar m a\big)^\mu{}_{mn}
+\frac{Z}{4}a_{\mu ab}\big(-\p^2\delta^{\mu\nu}+\p^\mu\p^\nu\big)a_\nu{}^{ab}\bigg]\,,
\label{app: eq: free compact}
}
since all remaining terms of $\Gamma_U|_\text{quad}$ carry at least one power of $\bar A_\mu{}^{mn}$.
Block by block this reads
\al{
&\frac{1}{2}\tilde H^\text{(S)}{\mathcal M}_\text{SS}\tilde H^\text{(S)}\bigg|_\text{free}
=\frac{Y}{4}\,\varpi^\text{(S)}\!\cdot\!\varpi^\text{(S)}
=\frac{Y}{8}\Big[-\tilde H^\text{(S)}_{\mu\nu}\p^2\tilde H^{\text{(S)}\mu\nu}
+\tilde H^\text{(S)}_{\mu\nu}\p^\nu\p_\rho \tilde H^{\text{(S)}\rho\mu}\Big]\,,\\
&\frac{1}{2}\tilde H^\text{(A)}{\mathcal M}_\text{AA}\tilde H^\text{(A)}\bigg|_\text{free}
=\frac{Y}{4}\,\varpi^\text{(A)}\!\cdot\!\varpi^\text{(A)}
=-\frac{Y}{16}\tilde H^\text{(A)}_{\mu\nu}\p^2\tilde H^{\text{(A)}\mu\nu}\,,\\
&\tilde H^\text{(S)}{\mathcal M}_\text{SA}\tilde H^\text{(A)}\bigg|_\text{free}
=\frac{Y}{2}\,\varpi^\text{(S)}\!\cdot\!\varpi^\text{(A)}
=-\frac{Y}{4}\tilde H^\text{(A)}_{\mu\nu}\p^\nu\p_\rho \tilde H^{\text{(S)}\rho\mu}\,,\\
&\tilde H^\text{(S)}{\mathcal M}_\text{Sa}\,a\bigg|_\text{free}
=-\frac{Y\bar m}{2}\,\varpi^\text{(S)}\!\cdot\!a
=-\frac{Y\bar m}{2}\big(\p^n \tilde H^\text{(S)}{}_\mu{}^m\big)a^\mu{}_{mn}\,,\\
&\tilde H^\text{(A)}{\mathcal M}_\text{Aa}\,a\bigg|_\text{free}
=-\frac{Y\bar m}{2}\,\varpi^\text{(A)}\!\cdot\!a
=-\frac{Y\bar m}{4}a^{\mu\nu\rho}\p_\mu \tilde H^\text{(A)}_{\nu\rho}\,,\\
&\frac{1}{2}a\,{\mathcal M}_{aa}\,a\bigg|_\text{free}
=\frac{Z}{4}a_{\mu ab}\big(-\p^2\delta^{\mu\nu}+\p^\mu\p^\nu\big)a_\nu{}^{ab}+\frac{Y\bar m^2}{4}a^{\mu mn}a_{\mu mn}\,,
\label{app: eq: free blocks}
}
or, as a matrix form,
\al{
{\mathcal M}\bigg|_\text{free}=\pmat{
\dfrac{Y}{4}\Big[E^{(\mu\nu)}_{(\rho\sigma)}(-\p^2)+\delta^\mu_\sigma\p^\nu\p_\rho\Big]
& -\dfrac{Y}{4}\delta^\nu_\rho\,\p^\mu\p_\sigma
& +\dfrac{Y\bar m}{2}\delta^{\mu}_{\lambda}\delta^{\nu p}\,\p^{q}
\\[3ex]
\cdot & \dfrac{Y}{8}K^{[\mu\nu]}_{[\rho\sigma]}(-\p^2)
& +\dfrac{Y\bar m}{4}\delta^{\mu p}\delta^{\nu q}\,\p_\lambda
\\[3ex]
\cdot&\cdot&
\Big[\dfrac{Z}{2}\big(-\p^2\delta^\mu_\lambda+\p^\mu\p_\lambda\big)+\dfrac{Y\bar m^2}{2}\delta^\mu_\lambda\Big]K^{[mn]}_{[pq]}}\,.
\label{app: eq: free matrix}
}
Here, we define tensors
\al{
&E_{(\mu\nu)}^{(\rho\sigma)}=\frac{1}{2}\big(\delta_\mu^\rho\delta_\nu^\sigma+\delta_\mu^\sigma\delta_\nu^\rho\big)\,,&
&K_{[\mu\nu]}^{[\rho\sigma]}=\frac{1}{2}\big(\delta_\mu^\rho\delta_\nu^\sigma-\delta_\mu^\sigma\delta_\nu^\rho\big)\,,&
&I_{(\mu\nu)}^{(\rho\sigma)}=\frac{1}{4}\delta_{\mu\nu}\delta^{\rho\sigma}\,,
\label{eq:identitiestensors}
}
with symmetrization in $(\mu\nu)$, $(\rho\sigma)$ and antisymmetrization in $[mn]$, $[pq]$ understood.

\section{Simplified flow equation: the renormalized Hessian \texorpdfstring{$\Gamma^{(2)}_R$}{}}
\label{app: simplified flow}

Let us set up the simplified flow equation~\cite{Wetterich:2024sfe} to obtain the flow of $Z$ and $Y$.
Thus, we employ
\al{
&k\p_k \Gamma_k[\varphi] = k^{6}\,\Tr\bigg\{ \Big(1-\frac{1}{2}E[\varphi]\Big)
\Big(\Gamma^{(2)}_R[\varphi]+k^2\Big)^{-3}\bigg\} + \p_t\Gamma_k\Big|_\text{meas}\,,
\label{app: simplified flow eq}
}
with
\al{
&\Gamma^{(2)}_R[\varphi]=g^{-1/2}\,N^{-1}[\varphi]\,\Gamma^{(2)}_k[\varphi]\,\big(N^{T}\big)^{-1}[\varphi]\,,&
&E[\varphi]=-N^{-1}\p_t\big(N N^{T}\big)\big(N^T\big)^{-1}[\varphi]\,.
\label{app: GammaR def}
}
For the flat background \labelcref{app: eq: flat BG} one has $\bar g=\det (\bar g_{\mu\nu})=\det (\bar e_\mu{}^m \bar e_{\nu m})=1$, i.e., $\bar g^{-1/2}=1$.
The last term in \cref{app: simplified flow eq} reflects the measure contributions associated to the Faddeev--Popov determinants discussed below.

\subsection{Field basis: physical fluctuations instead of gauge fixing and ghosts}

For the present model the two local symmetries act on the fluctuations, namely, the $SO(4)$ local-Lorentz transformation and diffeomorphism as
\al{
&\delta_\epsilon \tilde H^{\text{(S)}}_{\mu\nu}=0\,,&
&\delta_\epsilon \tilde H^{\text{(A)}}_{\mu\nu}=-2\bar m\,\epsilon_{\mu\nu}\,,&
&\delta_\epsilon a_\mu{}^{mn}=-D_\mu \epsilon^{mn}\,,\nn
&\delta_\xi \tilde H^{\text{(S)}}_{\mu\nu}=\bar m\big(\p_\mu\xi_\nu+\p_\nu\xi_\mu\big)\,,&
&\delta_\xi \tilde H^{\text{(A)}}_{\mu\nu}=\bar m\big(\p_\mu\xi_\nu-\p_\nu\xi_\mu\big)\,,&
&\delta_\xi a_\mu{}^{mn}=\xi^\rho\p_\rho \bar A_\mu{}^{mn}+\bar A_\rho{}^{mn}\p_\mu\xi^\rho\,,
\label{app: eq: gauge transformations}
}
with $\epsilon^{mn}$ the local $SO(4)$ and $\xi^\mu$ the diffeomorphism parameters. These follow at
zeroth order in the fluctuations from
$\delta_\epsilon\tilde e_\mu{}^m=\epsilon^m{}_n\tilde e_\mu{}^n$,
$\delta_\xi\tilde e_\mu{}^m=\xi^\rho\p_\rho\tilde e_\mu{}^m+\tilde e_\rho{}^m\p_\mu\xi^\rho$ and the
corresponding relations for $\tilde A_\mu{}^{mn}$, using
$\tilde e_\mu{}^m=\bar m\,\delta_\mu^m+\frac{1}{2}\tilde H_{\mu\nu}\delta^{m\nu}$; in particular
$\delta_\xi \tilde H_{\mu\nu}=2\bar m\,\p_\mu\xi_\nu$, whose antisymmetric part does not vanish. The diffeomorphism
acting on $a_\mu{}^{mn}$ is the sum of a covariant piece and an $SO(4)$ transformation with the
field dependent parameter $\epsilon^{mn}=-\xi^\rho \bar A_\rho{}^{mn}$,
\al{
\delta_\xi a_\mu{}^{mn}=\xi^\rho \bar F_{\rho\mu}{}^{mn}+D_\mu\big(\xi^\rho \bar A_\rho{}^{mn}\big)\,.
\label{app: eq: diffeo on a}
}
Decomposing the symmetric vierbein
fluctuation and the gauge fluctuation into transverse and longitudinal parts,
\al{
&\tilde H^\text{(S)}_{\mu\nu}=f_{\mu\nu}+l_{\mu\nu}\,,&
&a_\mu{}^{mn}=a^T_\mu{}^{mn}+ D_\mu\phi^{mn}\,,\nn
& \p^\mu f_{\mu\nu}=0\,,\quad l_{\mu\nu}=\bar m\big(\p_\mu\xi_\nu+\p_\nu\xi_\mu\big)\,,&
& D^\mu a^T_\mu{}^{mn}=0\,,
\label{app: eq: TL decomposition}
}
the physical gauge fixing implies
\al{
\label{eq:SOfixed}
&\text{for $SO(4)$ (Landau gauge)}:\quad  D^\mu a_\mu{}^{mn}=0
\ \Leftrightarrow\ \bar D^2\phi^{mn}=0 \ \Leftrightarrow\ \phi^{mn}=0\,,\\
&\text{for diffeomorphisms}:\quad  \p^\mu \tilde H^\text{(S)}_{\mu\nu}=0 \ \Leftrightarrow\ l_{\mu\nu}=0\,.
}
In \cref{eq:SOfixed}, we assume that $-D^2$ has no zero modes on the adjoint scalars, and correspondingly that $\p^2\delta_\nu^\rho+\p_\nu\p^\rho$ has none on the vectors $\xi_\rho$. 
Since $-D^2$ is positive semi-definite, $\int_x\phi(-D^2)\phi=\int_x(D_\mu\phi)^2$, its zero modes are the covariantly constant $\phi$, $D_\mu\phi^{mn}=0$, whose integrability condition is $[\bar F_{\mu\nu},\phi]=0$.
For the background field \labelcref{eq: background used} the six matrices $\bar F_{\mu\nu}{}^{ab}$ span the whole of $so(4)$, whose commutant is trivial, so there is no covariantly constant $\phi$ and the assumption is satisfied; on flat space the diffeomorphism operator has no normalizable zero modes either. 
With the decomposition \labelcref{app: eq: TL decomposition} the gauge conditions are algebraic in $\phi$ and $\xi$, and the Jacobians of the change of variables belong to the measure term.
The trace in \cref{app: simplified flow eq} therefore runs over the field basis
\al{
\varphi=\big(\,f_{\mu\nu}\,,\ \tilde H^\text{(A)}_{\mu\nu}\,,\ a^{T}_{\mu}{}^{mn}\,\big)\,,
}
that is $6+6+18=30$ physical modes. All three carry the dimension of mass, being parts of
$\tilde H_{\mu\nu}=\tilde H^\text{(S)}_{\mu\nu}+\tilde H^\text{(A)}_{\mu\nu}$, with
$\tilde H^\text{(S)}_{\mu\nu}=f_{\mu\nu}+l_{\mu\nu}$, and of $a_\mu{}^{mn}$.
More specifically, $5$ transverse-traceless plus $1$ scalar degrees of freedom for $f$, $6$ for
$\tilde H^\text{(A)}$, and $4\times 6-6=18$ for the transverse $SO(4)$ gauge fluctuation.

The remaining $4+6=10$ gauge directions are $l_{\mu\nu}$ and $\phi^{mn}$.
The associated Faddeev--Popov determinants are given by
\al{
\det \frac{\delta\big(\p^\mu \tilde H^\text{(S)}_{\mu\nu}\,,\ D^\mu a_\mu{}^{mn}\big)}{\delta\big(\xi\,,\ \epsilon\big)}
=\det \pmat{\bar m\big(\p^2\delta_\nu^\rho+\p_\nu\p^\rho\big) & 0\\[1ex] \ast & -D^2}
= \det (-D^2)\cdot \det(\p^2\delta_\nu^\rho+\p_\nu\p^\rho)  \,,
\label{app: eq: FP triangular}
}
where the $k$-independent factor $\bar m$ of the diffeomorphism Jacobian has been dropped, since it
does not contribute to $\p_t$.
Its contributions are contained in $\p_t\Gamma_k|_\text{meas}$ of \cref{app: simplified flow eq} as
\al{
\p_t\Gamma_k\Big|_\text{meas}
=-\frac{k^6}{32\pi^2}\int_x\bigg[
\underbrace{\frac{6}{k^2}+\frac{\frac{1}{6}\tr_\text{adj}\big[\Omega_{\mu\nu}\Omega^{\mu\nu}\big]}{k^6}}_{SO(4)}
+\underbrace{\frac{4}{k^2}}_\text{diffeomorphisms}\bigg]\,.
\label{app: eq: measure counting}
}
The diffeomorphism parameters are singlets, so $\Omega_{\mu\nu}=[\p_\mu,\p_\nu]=0$ for them and they contribute no $\int_x{\mathcal F}^2$. In the adjoint of $SO(4)$ one has $\tr_\text{adj}\big[[X,\cdot\,][Y,\cdot\,]\big]=(4-2)\,\tr[XY]$ for antisymmetric $X$, $Y$, hence
\al{
&\tr_\text{adj}\big[\Omega_{\mu\nu}\Omega^{\mu\nu}\big]
=2\,\bar F_{\mu\nu}{}^m{}_n\bar F^{\mu\nu\,n}{}_m=-2\,{\mathcal F}^2\,,&
&{\mathcal F}^2=\bar F_{\mu\nu ab}\bar F^{\mu\nu ab}\,,
}
so that
\al{
\p_t\Gamma_k\Big|_\text{meas}=-\frac{10\,k^4}{32\pi^2}\int_x 1
+\frac{1}{96\pi^2}\int_x{\mathcal F}^2\,,
\label{app: eq: measure}
}
which contains neither $Z$ nor $Y$. Its contribution to the flow of $Z$ is
\al{
\p_t Z\Big|_\text{meas}=\frac{1}{12\pi^2}\,.
\label{app: eq: measure ptZ}
}

\subsection{Choice of \texorpdfstring{$N$}{N} and the anomalous dimensions}

The leading parts of the Hessian in the basis $(\tilde H^\text{(S)},\tilde H^\text{(A)},a)$ given in \cref{app: eq: Hessian matrix} are
\al{
\Gamma^{(2)}_k\Big|_\text{kin}=\pmat{
\frac{Y}{4}E^{(\mu\nu)}_{(\rho\sigma)}(-\p^2)+\cdots & 0 & 0\\[1ex]
0 & \frac{Y}{8}K^{[\mu\nu]}_{[\rho\sigma]}(-\p^2) & 0\\[1ex]
0&0& \frac{Z}{2}\delta^{\mu}_{\nu}K^{[mn]}_{[pq]}(-D^2)+\cdots}\,.
}
Therefore, the choice
\al{
N N^{T}=\text{diag}\bigg(\frac{Y}{4}E^{(\mu\nu)}_{(\rho\sigma)}\,,\
\frac{Y}{8}K^{[\mu\nu]}_{[\rho\sigma]}\,,\ \frac{Z}{2}\,\delta^\mu_\nu K^{[mn]}_{[pq]}\bigg)
\equiv \text{diag}\bigg( c_\text{S}\, E^{(\mu\nu)}_{(\rho\sigma)}\,,\
c_\text{A}K^{[\mu\nu]}_{[\rho\sigma]}\,,\ c_{a}\,\delta^\mu_\nu K^{[mn]}_{[pq]}\bigg)
\label{app: eq: N choice}
}
brings all diagonal blocks of $\Gamma^{(2)}_R$ to the canonical form ``$-D^2+\cdots$''. 
With this choice the matrix $E$ becomes the diagonal matrix of anomalous dimensions,
\al{
&E=\text{diag}\big(\eta_Y,\,\eta_Y,\,\eta_Z\big)\,,
}
where we have defined the anomalous dimensions of the two couplings,
\al{
&\eta_Y=-\p_t\ln Y\,,&
&\eta_Z=-\p_t\ln Z\,.
\label{app: eq: AD def}
}
Since the fluctuation is the dimensionful $\tilde H_{\mu\nu}$, the normalization
\labelcref{app: eq: N choice} contains no field value at all: it is $\sqrt{Y}$ for the vierbein and
$\sqrt{Z}$ for the gauge fluctuation, and the renormalized field is
\al{
H_{R\mu\nu}=\sqrt{Y}\,\tilde H_{\mu\nu}=\sqrt{Y}\,\bar m\,\frac{\tilde H_{\mu\nu}}{\bar m}\,,
\label{app: eq: HR identity}
}
the second form exhibiting the dimensionless ratio \labelcref{app: eq: field ren}. Only $Y$ and $Z$ flow, so that
\al{
-\p_t\ln\big(Y\bar m^2\big)=-\p_t\ln Y=\eta_Y
\label{app: eq: etam is etaY}
}
at fixed $\tilde e_\mu{}^m$. The weights $1-\eta_Y/2$ and $\eta_Z-\eta_Y$ appearing below are thus
the anomalous dimensions of the two couplings of \cref{app: eq: GammaFU tilde}.

\subsection{The renormalized Hessian}

The renormalized Hessian in the basis $(f, \tilde H^\text{(A)}, a^T)$ is
\al{
(\Gamma^{(2)}_R)_{IJ}
=(c_Ic_J)^{-1/2}({\mathcal M})_{IJ}
=\pmat{
\dfrac{4}{Y}{\mathcal M}_\text{SS} & \dfrac{4\sqrt{2}}{Y}{\mathcal M}_\text{SA} &
\dfrac{2\sqrt{2}}{\sqrt{ZY}}{\mathcal M}_\text{Sa}\\[2ex]
\cdot & \dfrac{8}{Y}{\mathcal M}_\text{AA} & \dfrac{4}{\sqrt{ZY}}{\mathcal M}_\text{Aa}\\[2ex]
\cdot&\cdot& \dfrac{2}{Z}{\mathcal M}_{aa}}\,,
\label{app: eq: GammaR matrix}
}
with the coefficients $c_I$ in \cref{app: eq: N choice} and the blocks ${\mathcal M}_{IJ}$ listed below \cref{app: eq: Hessian matrix}. 
Explicitly, the gauge fluctuation block becomes
\al{
\Gamma^{(2)}_R\Big|_{aa}=({\mathcal D}_T)^{abcd,\mu\nu}+\frac{Y\bar m^2}{Z}\,\delta^{\mu\nu}K^{[ab]}_{[cd]}
\ \ \xrightarrow[\ \bar D^\mu a^T_\mu=0\ ]{}\ \
-D^2\delta^{\mu\nu}+2\big(\bar F^{\mu\nu ad}\delta^{bc}-\bar F^{\mu\nu ac}\delta^{bd}\big)+\mu^2\,,
\label{app: eq: GammaR aa}
}
where we defined the renormalized mass of the $SO(4)$ gauge field
\al{
\mu^2\equiv \frac{Y\bar m^2}{Z}\,,
}
which arises from the vierbein kinetic term.
The blocks ${\mathcal M}_{IJ}$ are defined on the full fluctuation space $(\tilde H^\text{(S)},\tilde H^\text{(A)},a)$, since this is how the Hessian was computed. 
The physical gauge fixing~\cite{Wetterich:2016ewc,Wetterich:2016qee} allows us to project the fields on the physical subspace,
\al{
&\Gamma^{(2)}_R\Big|_\text{phys}=P\,\Gamma^{(2)}_R\,P\,,&
&P=\text{diag}\big(P^{(f)},\,{\mathbf 1},\,P^{(T)}\big)\,,
\label{app: eq: projector}
}
with $P^{(f)}$ and $P^{(T)}$ projecting on $\p^\mu f_{\mu\nu}=0$ and $\bar D^\mu a^T_\mu{}^{mn}=0$
respectively, so that $\Tr$ in \cref{app: simplified flow eq} is a trace over the $30$ physical modes.
In the expressions below we therefore write $f_{\mu\nu}$ and $a^T_\mu{}^{mn}$ for the projected fields;
the operators are the same as for $\tilde H^\text{(S)}$ and $a$, only the transversality conditions may be used
to simplify them.
The longitudinal modes $l_{\mu\nu}=\p_\mu\xi_\nu+\p_\nu\xi_\mu$ and $\phi^{mn}$ are not integrated
over, so that the propagator is the inverse of \cref{app: eq: projector} on the physical subspace and
no longitudinal line occurs anywhere below.

For the vierbein blocks the factor
$Y$ of $\Gamma_U$ cancels against $N^{-1}$, so that the $\Gamma_U$ part of $\Gamma^{(2)}_R$ depends
on the background field only through $\bar A_\mu{}^{mn}$, while in the $\Gamma_F$ part the inverse
powers of $\bar m$ combine with $Z/Y$ into the suppression $1/\mu^2$,
\al{
\frac{1}{2}f\,\Gamma^{(2)}_R\Big|_{ff}f
&=\Big[\varpi^{(f)}\!\cdot\!\varpi^{(f)}-2\,\Omega_{ff}{}_\mu{}^{mn}\bar A^\mu{}_{mn}
-2G^{\mu\rho}_{(1)}\bar A_\mu{}^{mn}\varpi^{(f)}_{\rho mn}+G^{\mu\rho\,ff}_{(2)}\bar A_\mu{}^{mn}\bar A_{\rho mn}\Big]
\nn
&\quad+\frac{1}{4\mu^{2}}\Big[2\bar F_{\mu\nu ab}\bar F_{\rho\sigma}{}^{ab}f^{\mu\rho}f^{\nu\sigma}
+{\mathcal F}_{\mu\rho}\big(3f^{\rho\sigma}f_\sigma{}^\mu-2f^{\mu\rho}f^\sigma{}_\sigma\big)
+\frac{1}{4}{\mathcal F}^2\big((f^\rho{}_\rho)^2-f_{\rho\sigma}f^{\sigma\rho}\big)\Big]\,,
\label{app: eq: GammaR ff}\\[2ex]
\frac{1}{2}\tilde H^\text{(A)}\,\Gamma^{(2)}_R\Big|_\text{AA}\tilde H^\text{(A)}
&=2\Big[\varpi^\text{(A)}\!\cdot\!\varpi^\text{(A)}-2\,\Omega_\text{AA}{}_\mu{}^{mn}\bar A^\mu{}_{mn}
+G^{\mu\rho\,\text{AA}}_{(2)}\bar A_\mu{}^{mn}\bar A_{\rho mn}\Big]\nn
&\quad+\frac{1}{2\mu^{2}}\Big[{\mathcal F}_{\mu\rho}\tilde H^{\text{(A)}\rho\sigma}\tilde H^\text{(A)}{}_\sigma{}^\mu
-\frac{1}{4}{\mathcal F}^2\tilde H^\text{(A)}_{\rho\sigma}\tilde H^{\text{(A)}\sigma\rho}\Big]\,,
}
where $\varpi^{(f)}$, $\Omega_{ff}$, $\Omega_{f\text{A}}$, $G^{ff}_{(2)}$, $G^{f\text{A}}_{(2)}$ denote
$\varpi^\text{(S)}$, $\Omega_\text{SS}$, $\Omega_\text{SA}$, $G^\text{SS}_{(2)}$, $G^\text{SA}_{(2)}$
with replacement $\tilde H^\text{(S)}\to f$, and 
\al{
f\, \Gamma^{(2)}_R\Big|_{f\text{A}} \,\tilde H^\text{(A)}
&=\sqrt{2}\Big[2\,\varpi^{(f)}\!\cdot\!\varpi^\text{(A)}
-2\,\Omega_{f\text{A}}{}_\mu{}^{mn}\bar A^\mu{}_{mn}
-2G^{\mu\rho}_{(1)}\bar A_\mu{}^{mn}\varpi^\text{(A)}_{\rho mn}
+G^{\mu\rho\,f\text{A}}_{(2)}\bar A_\mu{}^{mn}\bar A_{\rho mn}\Big]\nn
&\quad+\frac{1}{\sqrt{2}\,\mu^{2}}\,{\mathcal F}_{\mu\rho}f^{\rho\sigma}\tilde H^\text{(A)}{}_\sigma{}^\mu\,.
} 
The mixing with the gauge fluctuation depends only on $\mu$:
\al{
f\,\Gamma^{(2)}_R\Big|_{fa}\,a^T
&=\sqrt{2}\,\mu\Big[-\varpi^{(f)}\!\cdot\!a^T+G^{\mu\rho}_{(1)}\bar A_\mu{}^{mn}a^T_{\rho mn}\Big]\nn
&\quad+\frac{1}{\sqrt{2}\,\mu}\,D_\mu a^T_{\nu ab}\Big[f^\tau{}_\tau \bar F^{\mu\nu ab}
-2f^{\mu\rho}\bar F_\rho{}^{\nu ab}+2f^{\nu\rho}\bar F_\rho{}^{\mu ab}\Big]\,,\\[2ex]
\tilde H^\text{(A)}\,\Gamma^{(2)}_R\Big|_\text{Aa}\,a^T&=-2\mu\,\varpi^\text{(A)}\!\cdot\!a^T
=-\mu\,a^{T\mu\nu\rho}\p_\mu \tilde H^\text{(A)}_{\nu\rho}
=-2\mu\,\bar A_\mu{}^\nu{}_\sigma\,a^{T\mu\sigma\rho}\tilde H^\text{(A)}_{\nu\rho}\,.
\label{app: eq: GammaR Aa}
}
In the last step the transversality $\bar D^\mu a^T_\mu{}^{mn}=0$ was used after a partial integration,
$\p_\mu a^{T\mu\nu\rho}=-\bar A_\mu{}^\nu{}_\sigma a^{T\mu\sigma\rho}-\bar A_\mu{}^\rho{}_\sigma a^{T\mu\nu\sigma}$.
Hence the $\tilde H^\text{(A)}$--$a^T$ mixing is of order $\bar A$ and vanishes in the free theory, in accordance with \Cref{app: sec: free parts}. 
Similarly, the $\p^\nu\p_\rho$ part of the $ff$ block and the $f$--$\tilde H^\text{(A)}$ mixing are reduced to terms of order $\bar A$ by the transverse condition $\p^\mu f_{\mu\nu}=0$. 
In the free theory $\tilde H^\text{(A)}$ therefore decouples completely. 
The mass matrices entering the flow equation are $\bar{\mathbb E}_f=\bar{\mathbb E}_{\tilde H^\text{(A)}}=0$ and $\bar{\mathbb E}_{a}=\mu^2=Y\bar m^2/Z$.

\subsection{Extracting the flow kernel of \texorpdfstring{$Z$}{Z} and \texorpdfstring{$Y$}{Y}}

The flow equations for the two couplings $Z$ and $Y$ of \cref{eq: starting effective action tilde}
are read off from two independent projections:
\al{
&\p_t Z=\frac{1}{3}\frac{\delta}{\delta \bar F^2}\bigg(k\p_k\Gamma_k\bigg)
=8\,\frac{\delta}{\delta {\mathcal F}^2}\bigg(k\p_k\Gamma_k\bigg)\,,&
&\p_t Y = \frac{4}{\bar m^2}\,\frac{\delta}{\delta {\mathcal A}^2}\bigg(k\p_k\Gamma_k\bigg)\,,
\label{app: eq: projections}
}
where ${\mathcal F}^2=\bar F_{\mu\nu ab}\bar F^{\mu\nu ab}=24\bar F^2$ and
${\mathcal A}^2=\bar A_\mu{}^{mn}\bar A^\mu{}_{mn}$,
using 
\al{
&\Gamma_F=3Z\int_x \bar F^2\,,&
&\Gamma_U=\frac{Y\bar m^2}{4}\int_x \bar A_\mu{}^{mn}\bar A^\mu{}_{mn}\,,
}
on the background \labelcref{eq:tensorialstrucSimp} with the background gauge field of
\Cref{app: sec: bg gauge field}. Both projections are taken at fixed $\tilde e_\mu{}^m$, that is at
fixed $\bar m$. The coefficient of $\int_x{\mathcal A}^2$ is $Y\bar m^2/4$, the two powers of the
field value coming from the background vierbein itself, so that the second projection delivers
\al{
\bar m^2\,\p_t Y = 4\,\frac{\delta}{\delta {\mathcal A}^2}\bigg(k\p_k\Gamma_k\bigg)\,,
\label{app: eq: projection m2}
}
at fixed $\bar m$. We quote all results below in this form; the full flow equations follow in
\Cref{app: sec: full flow}.
On the explicit configuration \labelcref{eq: background used} the two invariants are independent functions of $x$,
\al{
&\bar F^2=\frac{16c^2}{(c+r^2)^4}\,,&
&\bar A_{\mu}{}^{mn}\bar A^\mu{}_{mn}=\frac{24 r^2}{(c+r^2)^2}=\frac{6\bar Fr^2}{c}\,,
}
so that they can indeed be separated.

The renormalized Hessian takes the following structure:
\al{
&\Gamma^{(2)}_R={\mathcal D}+V\,,&
&{\mathcal D}=\pmat{-\p^2 & 0 & {\mathcal W}\\[1ex]
0 & -\p^2 & 0\\[1ex]
{\mathcal W}^T & 0 & -D^2+\Delta{\mathbb E}_a+\mu^2}\,,&
&V=\pmat{\Delta{\mathbb E}_f&V_{f\text{A}}&V_{fa}\\[1ex]
\cdot&\Delta{\mathbb E}_\text{A}&V_{\text{A}a}\\[1ex]
\cdot&\cdot&0}\,.
\label{app: eq: D V split}
}
Here the $a^Ta^T$ entry is $Y=-D^2+\Delta{\mathbb E}_a+\mu^2$ with $\Delta{\mathbb E}_a
=2\big(\bar F^{\mu\nu ad}\delta^{bc}-\bar F^{\mu\nu ac}\delta^{bd}\big)$ of \labelcref{app: eq: GammaR aa},
$D_\mu$ is the $SO(4)$ covariant derivative in the adjoint representation and ${\mathcal W}$ is the $\bar A$-independent part of the $f$--$a^T$ mixing of \labelcref{app: eq: GammaR Aa},
\al{
&f\,{\mathcal W}\,a^T=-\sqrt2\,\mu\,\varpi^{(f)}\!\cdot\!a^T\,,&
&\big({\mathcal W}^Tf\big)_\mu{}^{mn}=-\frac{\mu}{\sqrt{2}}\big(\p^nf_\mu{}^m-\p^mf_\mu{}^n\big)\,,
\label{app: eq: W def}
}
and the constant mass terms $\bar{\mathbb E}_f=\bar{\mathbb E}_\text{A}=0$, $\bar{\mathbb E}_a=\mu^2$
are part of ${\mathcal D}$ as well. The endomorphism $\Delta{\mathbb E}_a$ is kept in ${\mathcal D}$
rather than in $V$ because the intertwining \labelcref{app: eq: a intertwining} is exact only for the
sum $-D^2\delta_{\mu\nu}+\Delta{\mathbb E}_{a\,\mu\nu}$: the flat transverse projector does not commute
with $\Delta{\mathbb E}_a$, and evaluating $\tr_{a^T}[\Delta{\mathbb E}_a^2]$ with it would give
$4{\mathcal F}^2$ instead of the correct $8{\mathcal F}^2$ of \labelcref{app: eq: gauge traces}, which
would spoil the one-loop $SO(4)$ coefficient \labelcref{app: eq: YM check}.
The background dependent part is collected in $V={\mathcal O}(\bar A,\bar F)$: the endomorphisms $\Delta{\mathbb E}_I$ of the diagonal blocks together with
\al{
&V_{fa}=\sqrt{2}\,\mu\,G^{\mu\rho}_{(1)}\bar A_\mu{}^{mn}a^T_{\rho mn}
+\frac{1}{\sqrt{2}\,\mu}D_\mu a^T_{\nu ab}\Big[f^\tau{}_\tau \bar F^{\mu\nu ab}-2f^{\mu\rho}\bar F_\rho{}^{\nu ab}
+2f^{\nu\rho}\bar F_\rho{}^{\mu ab}\Big]\,,\nn
&V_{\text{A}a}=-2\mu\,\bar A_\mu{}^\nu{}_\sigma\,a^{T\mu\sigma\rho}\tilde H^\text{(A)}_{\nu\rho}\,,
}
and $V_{f\text{A}}$, which is of order $\bar A$ by the same argument as below \cref{app: eq: GammaR Aa}. 

The $\bar A$-dependent $V$ is treated as a perturbative term within the flow equation.
With $G=({\mathcal D}+k^2)^{-1}$, we expand \cref{app: simplified flow eq} as
\al{
\p_t\Gamma_k
&= k^{6}\,\Tr\bigg\{ \Big(1-\frac{1}{2}E\Big)
\Big( G^{-1}+ V\Big)^{-3}\bigg\} + \p_t\Gamma_k\Big|_\text{meas}\nn
&=k^6\,\Tr\bigg[\Big(1-\frac{E}{2}\Big)\bigg(
G^3-\sum_{\substack{i+j=4\\ i,j\geq1}}G^iVG^j
+\sum_{\substack{i+j+l=5\\ i,j,l\geq1}}G^iVG^jVG^l+{\mathcal O}(V^3)\bigg)\bigg]
+\p_t\Gamma_k\Big|_\text{meas}\,.
\label{app: eq: V expansion}
}

\subsection{Contributions from diagonal blocks}

Here we consider the case in setting ${\mathcal W}=0$ and $V_{IJ}=0$ ($I\neq J$) in order to understand the basic structure of the flow equations.
Everything obtained in this subsection is a first slice only; it is superseded by \cref{app: eq: full flow} in \Cref{app: sec: full flow}, where the mixing and the off-diagonal blocks are kept.
In this subsection all endomorphisms are kept in $V$ and treated exactly by the heat kernel
\labelcref{app: eq: master}, which for the $a^T$ sector resums $\Delta{\mathbb E}_a$ and reproduces
\labelcref{app: eq: ptZ}; from \cref{app: eq: D V split} on, $\Delta{\mathbb E}_a$ sits in
${\mathcal D}$ instead. The approximated renormalized Hessian is given by
$\Gamma^{(2)}_R={\mathcal D}+V$ with
\al{
&{\mathcal D}\approx \pmat{-\p^2 & 0 & 0\\[1ex]
0 & -\p^2 & 0\\[1ex]
0 & 0 & -D^2+\mu^2}\,,&
&V\approx\pmat{\Delta{\mathbb E}_f&0&0\\[1ex]
0&\Delta{\mathbb E}_\text{A}&0\\[1ex]
0&0&\Delta{\mathbb E}_a}\,.
\label{app: eq: D V split app}
}
Then, one replaces $\Gamma_R\to\text{diag}(\Delta_f,\Delta_\text{A},\Delta_a)$ with
$\Delta_I=-D^2+\bar{\mathbb E}_I+\Delta{\mathbb E}_I$.
The trace in \cref{app: simplified flow eq} can be done with the heat kernel~\cite{Vassilevich:2003xt} using
\al{
&\big(\Delta_I+k^2\big)^{-3}=\frac{1}{2}\int_0^\infty\!\df s\,s^2\,e^{-s(\Delta_I+k^2)}\,,&
&\Omega_{\mu\nu}=[D_\mu,D_\nu]\,,
}
together with the flat-space expansion
\al{
\Tr \left[e^{-s\Delta_I} \right] =\frac{1}{16\pi^2s^2}\int_x \tr\Big[1-s\,\Delta{\mathbb E}
+s^2\Big(\frac{1}{2}\Delta{\mathbb E}^2+\frac{1}{12}\Omega_{\mu\nu}\Omega^{\mu\nu}\Big)+{\mathcal O}(s^3)\Big]\,.
}
Moreover, we may use 
\al{
\int_0^\infty\df s\,s^j e^{-s(k^2+\bar{\mathbb E})}=j!\,(k^2+\bar{\mathbb E})^{-(j+1)}\,,
}
one obtains the formula
\al{
\p_t\Gamma_k
&=k^6\,\Tr\bigg[\Big(1-\frac{E}{2}\Big)G^3\bigg] +\p_t\Gamma_k\Big|_\text{meas}
\nn
&=\frac{k^6}{32\pi^2}\int_x\sum_I\Big(1-\frac{E_I}{2}\Big)\tr_I\bigg[
\frac{1}{k^2+\bar{\mathbb E}_I}
-\frac{\Delta{\mathbb E}_I}{(k^2+\bar{\mathbb E}_I)^2}
+\frac{\Delta{\mathbb E}_I^2+\frac{1}{6}\Omega_{\mu\nu}\Omega^{\mu\nu}}{(k^2+\bar{\mathbb E}_I)^3}\bigg]
+\p_t\Gamma_k\Big|_\text{meas}\,.
\label{app: eq: master}
}
Here $I=\{f, \text{A}, a^T\}$ in which $\text{A}$ denotes $\tilde H^\text{(A)}$.

\subsubsection{The gauge fluctuation sector}

For the $(3,3)$-block in \cref{app: eq: D V split app}, i.e., the $a^T$ sector, one has
\al{
&(\Delta{\mathbb E}_a)^{\mu\nu}_{\ \ [ab][cd]}=2\big(\bar F^{\mu\nu}{}_{a}{}_{d}\delta_{bc}-\bar F^{\mu\nu}{}_{a}{}_{c}\delta_{bd}\big)\,,&
&E_a=\eta_Z\,,
}
and $\Omega_{\mu\nu}$ is the field strength in (spacetime vector)\,$\otimes$\,(adjoint of $SO(4)$).
For the background field \labelcref{eq: background used}, writing ${\mathcal F}^2\equiv \bar F_{\mu\nu ab}\bar F^{\mu\nu ab}=24\bar F^2$, an explicit evaluation on the full $4\times 6=24$ dimensional space gives
\al{
&\tr\,[\Delta{\mathbb E}_a]=0\,,&
&\tr\,[\Delta{\mathbb E}_a^2]=8\,{\mathcal F}^2\,,&
&\tr\,[\Omega_{\mu\nu}\Omega^{\mu\nu}]=-8\,{\mathcal F}^2\,,
\label{app: eq: gauge traces}
}
while on the adjoint scalar (the $6$ longitudinal modes) $\Delta{\mathbb E}=0$ and
$\tr_\text{adj}[\Omega_{\mu\nu}\Omega^{\mu\nu}]=-2{\mathcal F}^2$.
The transverse trace is obtained by subtracting the latter,
\al{
&\tr_T[{\mathbf 1}]=18\,,&
&\tr_T\Big[\Delta{\mathbb E}_a^2+\frac{1}{6}\Omega_{\mu\nu}\Omega^{\mu\nu}\Big]
=8{\mathcal F}^2-\frac{1}{6}\cdot 6\,{\mathcal F}^2=7\,{\mathcal F}^2\,,
}
so that one obtains the contribution from the transverse-$SO(4)$ gauge field as
\al{
\p_t\Gamma_k\Big|_{a^T}=\frac{k^6}{32\pi^2}\Big(1-\frac{\eta_Z}{2}\Big)\int_x\bigg[
\frac{18}{k^2+\mu^2}+\frac{7\,{\mathcal F}^2}{(k^2+\mu^2)^3}\bigg]\,.
\label{app: eq: gauge sector flow}
}

Adding the measure term \labelcref{app: eq: measure}, one reads off
\al{
\p_t Z\Big|_{a^T+\text{meas}}
=8\,\frac{\delta}{\delta{\mathcal F}^2}\Big(\p_t\Gamma_k\Big)\bigg|_{a^T+\text{meas}}
&=\frac{7}{4\pi^2}\Big(1-\frac{\eta_Z}{2}\Big)\frac{k^6}{(k^2+\mu^2)^3}
+\frac{1}{12\pi^2}\nn
& = \vcenter{\hbox{\includegraphics[width=27.6mm]{dia01.pdf}}}
+ 
\vcenter{\hbox{\includegraphics[width=27.6mm]{dia02.pdf}}}
\,.
\label{app: eq: ptZ}
}

For $\mu^2\to0$ and $\eta_Z\to0$ this gives
\al{
\p_t Z=\frac{7}{4\pi^2}+\frac{1}{12\pi^2}=\frac{1}{4\pi^2}\frac{22}{3}\,,
\label{app: eq: YM check}
}
which agrees with the standard one-loop Yang-Mills coefficient for $SO(4)$~\cite{Gross:1973id,Politzer:1973fx} in our normalization.

\subsubsection{Vierbein fluctuation sector}

Here $\bar{\mathbb E}_f=\bar{\mathbb E}_\text{A}=0$, and since $f_{\mu\nu}$ and $\tilde H^\text{(A)}_{\mu\nu}$
carry no frame index the derivative is $\p_\mu$, so that $\Omega_{\mu\nu}=[\p_\mu,\p_\nu]=0$,
\al{
&\Gamma^{(2)}_R\Big|_{ff}=-\p^2+\Delta{\mathbb E}_f\,,&
&\Gamma^{(2)}_R\Big|_\text{AA}=-\p^2+\Delta{\mathbb E}_\text{A}\,.
}
We abbreviate
\al{
&{\mathcal A}_{\mu\rho}=\bar A_\mu{}^{mn}\bar A_{\rho mn}\,,\quad {\mathcal A}^2={\mathcal A}^\mu{}_\mu\,,&
&{\mathcal F}_{\mu\rho}=\bar F_{\mu\nu ab}\bar F_\rho{}^{\nu ab}\,,\quad {\mathcal F}^2=\bar F_{\mu\nu ab}\bar F^{\mu\nu ab}\,,
}
and use the tensors $E$, $K$, $I$ defined in \Cref{app: sec: free parts}. The terms
$G^{\mu\rho}_{(2)}\bar A_\mu\!\cdot\!\bar A_\rho$ of $\Gamma_U$ give
\al{
&\big(\Delta{\mathbb E}_f\big)^{(\mu\nu)}_{(\rho\sigma)}\bigg|_{{\mathcal O}(\bar A^2)}
={\mathcal A}^2\Big(I^{(\mu\nu)}_{(\rho\sigma)}-\frac{1}{4}E^{(\mu\nu)}_{(\rho\sigma)}\Big)
-\frac{1}{2}\Big(\delta^{\mu\nu}{\mathcal A}_{\rho\sigma}+{\mathcal A}^{\mu\nu}\delta_{\rho\sigma}\Big)
+\frac{3}{2}\,\delta^\nu_\rho\,{\mathcal A}^\mu{}_\sigma\,,\nn
&\big(\Delta{\mathbb E}_\text{A}\big)^{[\mu\nu]}_{[\rho\sigma]}\bigg|_{{\mathcal O}(\bar A^2)}
=\frac{1}{2}{\mathcal A}^2\,K^{[\mu\nu]}_{[\rho\sigma]}+\delta^\nu_\rho\,{\mathcal A}^\mu{}_\sigma\,,
\label{app: eq: E A2}
}
and the $\bar F^2$ terms of $\Gamma_F$ give
\al{
&\big(\Delta{\mathbb E}_f\big)^{(\mu\nu)}_{(\rho\sigma)}\bigg|_{{\mathcal O}(\bar F^2)}
=\frac{1}{\mu^2}\bigg[\bar F^\mu{}_{\rho ab}\bar F^\nu{}_\sigma{}^{ab}
+\frac{3}{2}\delta^\nu_\rho{\mathcal F}^\mu{}_\sigma
-\frac{1}{2}\Big(\delta^{\mu\nu}{\mathcal F}_{\rho\sigma}+{\mathcal F}^{\mu\nu}\delta_{\rho\sigma}\Big)
+\frac{1}{2}{\mathcal F}^2\Big(I^{(\mu\nu)}_{(\rho\sigma)}-\frac{1}{4}E^{(\mu\nu)}_{(\rho\sigma)}\Big)\bigg]\,,\nn
&\big(\Delta{\mathbb E}_\text{A}\big)^{[\mu\nu]}_{[\rho\sigma]}\bigg|_{{\mathcal O}(\bar F^2)}
=\frac{1}{\mu^2}\bigg[\delta^\nu_\rho{\mathcal F}^\mu{}_\sigma
+\frac{1}{4}{\mathcal F}^2K^{[\mu\nu]}_{[\rho\sigma]}\bigg]\,,
\label{app: eq: E F2}
}
with symmetrization in $(\mu\nu)$, $(\rho\sigma)$ and antisymmetrization in $[\mu\nu]$, $[\rho\sigma]$.
Both are of second order in the background, so $\Delta{\mathbb E}^2$ is quartic and drops out of the
projections on $\int_x{\mathcal F}^2$ and $\int_x{\mathcal A}^2$. With $\Omega_{\mu\nu}=0$,
\cref{app: eq: master} reduces to
\al{
\p_t\Gamma_k\bigg|_{f,\tilde H^\text{(A)}}=\frac{k^6}{32\pi^2}\Big(1-\frac{\eta_Y}{2}\Big)\int_x\bigg[
\frac{12}{k^2}-\frac{\tr_{12}\big[\Delta{\mathbb E}\big]}{k^4}\bigg]\,,
\label{app: eq: H master}
}
where $\tr_{12}=\tr_6\big|_f+\tr_6\big|_\text{A}$.

The six modes in $f_{\mu\nu}$ are transverse, so their trace carries the projector built from
$P_{\mu\nu}=\delta_{\mu\nu}-q_\mu q_\nu/q^2$ in momentum space,
\al{
&\Pi^{(\mu\nu)}_{(\rho\sigma)}=\frac{1}{2}\big(P^\mu_\rho P^\nu_\sigma+P^\mu_\sigma P^\nu_\rho\big)\,,&
&\tr_6 X=\Pi^{(\rho\sigma)}_{(\mu\nu)}X^{(\mu\nu)}_{(\rho\sigma)}\,.
}
With an orthonormal basis $f_i$ of that subspace, $\sum_i(f_i)_{\mu\nu}(f_i)_{\rho\sigma}=\Pi$, one needs
\al{
&\tr\Pi=6\,,&
&\delta^{\mu\nu}\Pi_{(\mu\nu)}^{(\rho\sigma)}\delta_{\rho\sigma}=\tr P=3\,,&
&\Pi_{(\mu\alpha)}^{(\alpha\nu)}=2P_{\mu\nu}\,,&
&\Pi^{(\rho\sigma)}_{(\mu\nu)}\delta^\nu_\rho\delta^\mu_\sigma=6\,.
\label{app: eq: Pi identities}
}
\Cref{app: eq: E A2} gives
\al{
\tr_{6}\big[\Delta{\mathbb E}_f\big]\bigg|_{{\mathcal O}(\bar A^2)}
=\underbrace{\frac{{\mathcal A}^2}{4}\big(3-6\big)}_{{\mathcal A}^2(I-\frac14E)}
\underbrace{-\,{\mathcal A}_{\rho\sigma}P^{\rho\sigma}}_{-\frac12(\delta{\mathcal A}+{\mathcal A}\delta)}
+\underbrace{3\,{\mathcal A}_{\mu\nu}P^{\mu\nu}}_{\frac32\delta^\nu_\rho{\mathcal A}^\mu{}_\sigma}
=\frac{5}{4}{\mathcal A}^2-2\,\frac{q^\mu q^\nu{\mathcal A}_{\mu\nu}}{q^2}\,.
}
Terms in which a derivative acts on the background are dropped, so the integrand depends on $q$ only
through $q^2$ and $q_\mu q_\nu\to\frac14\delta_{\mu\nu}q^2$ is exact under the momentum integral, giving
$\frac34{\mathcal A}^2$. 
Note that the transversality condition is covariant; $\Pi$ is the leading term of $\Pi_{\bar D}={\mathbf 1}-\bar D(\bar D^2)^{-1}\bar D$ and the difference is of higher order than the
terms retained.

The $\tilde H^\text{(A)}$ modes are not projected. 
With $\tr K=6$ and $\sum_i(h_i)_{\mu\alpha}(h_i)^\alpha{}_\nu=-\frac32\delta_{\mu\nu}$, \labelcref{app: eq: E A2} gives
$3{\mathcal A}^2-\frac32{\mathcal A}^2$.
For the background \labelcref{eq: background used},
\al{
&{\mathcal F}_{\mu\rho}=\frac{1}{4}{\mathcal F}^2\delta_{\mu\rho}\,,&
&\bar F_{\mu\rho ab}\bar F_{\nu\sigma}{}^{ab}
=\frac{{\mathcal F}^2}{12}\big(\delta_{\mu\nu}\delta_{\rho\sigma}-\delta_{\mu\sigma}\delta_{\rho\nu}\big)\,,
}
so the ${\mathcal F}$ traces are $q$ independent. In units of $\bar F^2={\mathcal F}^2/24$ the four terms of
\cref{app: eq: E F2} give
\al{
&\mu^2\tr_6\big[\Delta{\mathbb E}_f\big]\bigg|_{{\mathcal O}(\bar F^2)}=\big(-6+54-18-9\big)\bar F^2=21\,\bar F^2\,,&
&\mu^2\tr_6\big[\Delta{\mathbb E}_\text{A}\big]\bigg|_{{\mathcal O}(\bar F^2)}=\big(-36+36\big)\bar F^2=0\,.
}
To summarize, one has
\al{
&\tr_{6}\big[\Delta{\mathbb E}_f\big]\bigg|_{{\mathcal O}(\bar A^2)}=\frac{3}{4}{\mathcal A}^2\,,&
&\tr_{6}\big[\Delta{\mathbb E}_\text{A}\big]\bigg|_{{\mathcal O}(\bar A^2)}=\frac{3}{2}{\mathcal A}^2\,,\nn
&\tr_{6}\big[\Delta{\mathbb E}_f\big]\bigg|_{{\mathcal O}(\bar F^2)}=\frac{7}{8}\frac{{\mathcal F}^2}{\mu^2}\,,&
&\tr_{6}\big[\Delta{\mathbb E}_\text{A}\big]\bigg|_{{\mathcal O}(\bar F^2)}=0\,,
\label{app: eq: H E traces}
}
from which $\tr_{12}[\Delta{\mathbb E}]=\frac94{\mathcal A}^2+\frac78{\mathcal F}^2/\mu^2$. 
Inserting this into \cref{app: eq: H master} and using the projections \labelcref{app: eq: projections}, one obtains
\al{
&\p_t Z\Big|_{f}=-\Big(1-\frac{\eta_Y}{2}\Big)\frac{7}{32\pi^2\,w}
 = \vcenter{\hbox{\includegraphics[width=21.2mm]{dia07.pdf}}}\,,
\label{app: eq: ptZ H}\\[1ex]
&\bar m^2\,\p_t Y\Big|_{f,\tilde H^\text{(A)}}=-\frac{9\,k^2}{32\pi^2}\Big(1-\frac{\eta_Y}{2}\Big)
 = \vcenter{\hbox{\includegraphics[width=20.8mm]{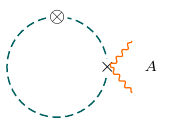}}}
+ \vcenter{\hbox{\includegraphics[width=20.9mm]{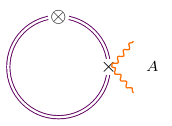}}}\,,
\label{app: eq: ptm2}
}
with $w=\mu^2/k^2$. \Cref{app: eq: ptZ H,app: eq: ptm2} are the $w\to0$ limit of the vierbein sector;
\cref{app: eq: OV result} extends them to finite $w$ by keeping the mixing ${\mathcal W}$ in the
propagators.

The traces \labelcref{app: eq: H E traces} run over the six physical modes $f_{\mu\nu}$, as required by
\cref{app: eq: projector}. They are evaluated with $\bar A_\mu{}^{mn}$ treated as a constant matrix. Since
$P^{(f)}$ depends on $q$ it does not commute with the position operator that the background carries,
so that $\Tr_6[(P\Gamma^{(2)}_RP+k^2)^{-3}]$ contains at second order in the background, besides the
insertion of $\Delta{\mathbb E}_f$ retained here, further terms; they are worked out in
\cref{app: eq: cw}. The $SO(4)$ results \labelcref{app: eq: gauge traces,app: eq: ptZ} are not
affected, the intertwining
$(-D^2\delta_{\mu\nu}+\Delta{\mathbb E}_a)D^\nu\phi=D_\mu(-D^2\phi)$ being exact.

\subsection{Diagonalizing \texorpdfstring{${\mathcal D}$}{D}}
\label{app: sec: D0}

To evaluate the full contribution, one has to compute the inverse of $G^{-1}=(\mathcal D + k^2)$ which is given in the basis $(f_{\mu\nu},\tilde H^\text{(A)}_{\mu\nu},a^T_\mu{}^{mn})$ as
\al{
G^{-1}={\mathcal D}+k^2=\pmat{L+k^2&0&{\mathcal W}\\[1ex] 0&L+k^2&0\\[1ex] {\mathcal W}^T&0&Y+k^2}\,,
\label{app: eq: D plus k2}
}
where we defined $ L\equiv-\p^2$ and $Y=-D^2+\mu^2$. The $f$ block carries the projector of \cref{app: eq: projector}; the second order terms generated
because $P^{(f)}$ does not commute with the background are treated separately and give $c_{ff}$ and
$c_\text{mix}$ in \cref{app: eq: cw}.

On the six transverse symmetric modes
$\varpi^{(f)}\!\cdot\!\varpi^{(f)}=\frac{1}{2}f_{\mu\nu}(-\p^2)f^{\mu\nu}$, hence
\al{
&{\mathcal W}{\mathcal W}^T=\mu^2 L\,,&
&{\mathcal W}^T{\mathcal W}=\mu^2 L\,P^\parallel\,,&
&\big[{\mathcal W},L\big]=0\,,
\label{app: eq: W identity}
}
where ${\mathcal W}^T$ is the transpose taken with $\p^T=-\p$. The second relation defines
\al{
&P^\parallel=\frac{{\mathcal W}^T{\mathcal W}}{\mu^2L}\,,&
&P^\perp={\mathbf 1}-P^\parallel\,,
\label{app: eq: Ppar def}
}
the projector of the eighteen transverse gauge modes on the six directions that ${\mathcal W}$
connects to $f_{\mu\nu}$. Converting the
frame indices of $a^T_\mu{}^{mn}$ into spacetime indices with $\bar e_\mu{}^m=\delta_\mu^m$,
\cref{app: eq: W def} reads in momentum space
\al{
&\big({\mathcal W}^Tf\big)_{\mu\nu\rho}=-\frac{i\mu}{\sqrt{2}}\big(q_\rho f_{\mu\nu}-q_\nu f_{\mu\rho}\big)\,,&
&\big({\mathcal W}a^T\big)_{\mu\nu}=\sqrt{2}\,i\mu\,q^\sigma a^T_{(\mu\nu)\sigma}\,,
}
both of which are automatically transverse, so that \labelcref{app: eq: Ppar def} becomes
\al{
&\big(P^\parallel a^T\big)_{\mu\nu\rho}
=\frac{1}{q^2}\Big(q_\rho\,q^\sigma a^T_{(\mu\nu)\sigma}-q_\nu\,q^\sigma a^T_{(\mu\rho)\sigma}\Big)\,,&
&a^T_{(\mu\nu)\sigma}=\frac{1}{2}\big(a^T_{\mu\nu\sigma}+a^T_{\nu\mu\sigma}\big)\,.
\label{app: eq: Ppar explicit}
}
It is idempotent and Hermitian, with
\al{
&\tr P^\parallel=6\,,& &{\mathcal W}P^\perp=0\,,
}
so that twelve gauge modes are spectators. Note that ${\mathcal W}$, $P^\parallel$ and $P^\perp$ carry
no background field.

The momentum space expressions \labelcref{app: eq: Ppar explicit} use the flat transversality
$q^\mu a^T_\mu{}^{mn}=0$, which is the $\bar A_\mu{}^{mn}=0$ form of the gauge condition
$\bar D^\mu a^T_\mu{}^{mn}=0$ of \labelcref{app: eq: TL decomposition}. The two differ at order $\bar A$:
since ${\mathcal W}$ carries no background field, ${\mathcal W}^Tf$ obeys
$\p^\mu({\mathcal W}^Tf)_\mu{}^{mn}=0$ by $\p^\mu f_{\mu\nu}=0$, but not
$D^\mu({\mathcal W}^Tf)_\mu{}^{mn}=0$. The transversality of $f_{\mu\nu}$ itself is exact, being
$\p^\mu \tilde H^\text{(S)}_{\mu\nu}=0$. As for $[{\mathcal W},Y]$ below, this order $\bar A$ mismatch is of the same
order as $V$ and is assigned to it. Neither ${\mathcal D}$ nor $V$ is separately covariant --
${\mathcal W}$ is the $\bar A$ independent part of the mixing and $V_{fa}$ its remainder -- and background
gauge covariance of the result is recovered order by order provided nothing is dropped at a given
order.

This is avoided altogether by evaluating traces the way the gauge sector of
\cref{app: eq: gauge traces} does, on the full $4\times6=24$ dimensional space with the six
longitudinal modes subtracted, rather than by inserting a projector. On that space
$P^\parallel={\mathcal W}^T{\mathcal W}/(\mu^2L)$ is an exact rank six projector without any
transversality assumption, and ${\mathcal W}^Tf$ has no overlap with the longitudinal modes.

The inverse of \labelcref{app: eq: D plus k2} follows from the Schur complement and is exact,
\al{
&G=\pmat{
S^{-1}&0&-S^{-1}{\mathcal W}\,\tilde Y^{-1}\\[2ex]
0&\tilde L^{-1}&0\\[2ex]
-\tilde Y^{-1}{\mathcal W}^TS^{-1}&0&
\tilde Y^{-1}+\tilde Y^{-1}{\mathcal W}^TS^{-1}{\mathcal W}\tilde Y^{-1}}\,,
\label{app: eq: schur}
}
where
\al{
\tilde L = L + k^2\,,&
&\tilde Y=Y+k^2\,,&
&S=\tilde L-{\mathcal W}\tilde Y^{-1}{\mathcal W}^T\,.
}
For $\mathcal W=0$, $G$ in \cref{app: eq: schur} is reduced to $\mathcal D+k^2$ in \cref{app: eq: D V split app}.

\subsection{Full result}
\label{app: sec: full result}

\subsubsection{$V=0$ case}
We now keep the mixing ${\mathcal W}$, but set $V_{IJ}=0$.
Thus we evaluate the first contribution in \cref{app: eq: V expansion},
\al{
\p_t\Gamma_k\bigg|_{V=0}=k^6\,\Tr\bigg[\Big(1-\frac{E}{2}\Big) G^3\bigg]+\p_t\Gamma_k\Big|_\text{meas}\,.
\label{app: eq: V0 start}
}
The matrix $E=\text{diag}(\eta_Y,\eta_Y,\eta_Z)$ is proportional to the unit
matrix on each of the three blocks, so that one has
\al{
\Tr\bigg[\Big(1-\frac{E}{2}\Big)G^3\bigg]
&=\Big(1-\frac{\eta_Y}{2}\Big)\bigg(\Tr_f\big[G^3\big]_{ff}+\Tr_\text{A}\big[G^3\big]_\text{AA}\bigg)
+\Big(1-\frac{\eta_Z}{2}\Big)\Tr_{a^T}\big[G^3\big]_{a^Ta^T}\nn
&=\Big(1-\frac{\eta_Z}{2}\Big)\Tr\big[G^3\big]
+\frac{\eta_Z-\eta_Y}{2}\bigg(\Tr_f\big[G^3\big]_{ff}+\Tr_\text{A}\big[G^3\big]_\text{AA}\bigg)\,.
\label{app: eq: weight split}
}
Here $\Tr$ runs over the thirty modes and over spacetime, $\Tr_I$ is its restriction to the block $I=\{f,\text{A},a^T\}$
and $\tr_I$ the trace over the indices of $I$ alone, so that
$\Tr_I=\int_x\int_q\tr_I$ and $\Tr=\sum_I\Tr_I$. After the angular average over $\hat q$ the loop
integration is $\int_q=\frac{1}{16\pi^2}\int_0^\infty\df z\,z$ with $z=q^2$, which is the variable used
in all $z$-integrals below. In these, $\tilde L$, $\tilde Y_0$ and $\Delta$ stand for their momentum
space values $z+k^2$, $z+\mu^2+k^2$ and $(z+k^2)^2+\mu^2k^2$.
Because $k^2$ enters $G^{-1}={\mathcal D}+k^2$ additively, so that $\p_{k^2}G=-G^2$ and then
\al{
&\Tr_I\big[G^3\big]_{II}=\frac{1}{2}\,\p_{k^2}^2\,\Tr_I\,G_{II}\,,&
&\Tr\big[G^3\big]=\frac{1}{2}\,\p_{k^2}^2\,\Tr\,G=\frac{1}{2}\,\p_{k^2}^3\,\Tr\ln\big(G^{-1}\big)\,.
\label{app: eq: G3 from log}
}
The last step uses that $k^2$ enters $G^{-1}={\mathcal D}+k^2$ additively. This is not the case for the
individual blocks: $k^2$ enters $S=\tilde L-{\mathcal W}\tilde Y^{-1}{\mathcal W}^T$ through
$\tilde L$ and $\tilde Y$ at the same time, so that
$\frac{1}{2}\p^3_{k^2}\Tr_f\ln S\neq\Tr_f[G^3]_{ff}$ and the first relation must be used for the
blocks. The factorization below is therefore applied to the full $\Tr\ln(G^{-1})$, not term by term.
The blocks $G_{ff}=S^{-1}=(\tilde L-{\mathcal W}\tilde Y^{-1}{\mathcal W}^T)^{-1}$ and
$G_\text{AA}=\tilde L^{-1}$ are given by \cref{app: eq: schur}, and the determinant of
\cref{app: eq: D plus k2} factorizes accordingly,
\al{
\Tr\ln\big(G^{-1}\big)=\Tr_{a^T}\ln\tilde Y+\Tr_\text{A}\ln\tilde L
+\Tr_f\ln\big(\tilde L-{\mathcal W}\tilde Y^{-1}{\mathcal W}^T\big)\,.
\label{app: eq: det factorization}
}
Inserting \cref{app: eq: weight split,app: eq: G3 from log,app: eq: det factorization} into \cref{app: eq: V0 start}, one obtains
\al{
\p_t\Gamma_k\bigg|_{V=0}
&=\frac{k^6}{2}\Big(1-\frac{\eta_Z}{2}\Big)\p_{k^2}^3\bigg[
\Tr_{a^T}\ln\tilde Y
+\Tr_\text{A}\ln\tilde L
+\Tr_f\ln\big(\tilde L-{\mathcal W}\tilde Y^{-1}{\mathcal W}^T\big)\bigg]\nn
&\quad+\frac{k^6}{4}\big(\eta_Z-\eta_Y\big)\p_{k^2}^2\bigg[
\Tr_f\big(\tilde L-{\mathcal W}\tilde Y^{-1}{\mathcal W}^T\big)^{-1}+\Tr_\text{A}\,\tilde L^{-1}\bigg]
+\p_t\Gamma_k\Big|_\text{meas}\,.
\label{app: eq: V0 assembled}
}

Let us now evaluate term by term.

\vspace{3ex}
\paragraph{$\Tr_{a^T}\ln\tilde Y$} where $\tilde Y=-D^2+\Delta{\mathbb E}_a+\mu^2+k^2$. 
With $\tr_T[{\mathbf 1}]=18$ and
$\tr_T[\Delta{\mathbb E}_a^2+\frac{1}{6}\Omega_{\mu\nu}\Omega^{\mu\nu}]=7{\mathcal F}^2$ in
\cref{app: eq: gauge traces}, \cref{app: eq: master} with $\bar{\mathbb E}=\mu^2$ gives
\al{
\frac{1}{2}\p_{k^2}^3\,\Tr_{a^T}\ln\tilde Y=\Tr_{a^T}\big[\tilde Y^{-3}\big]
=\frac{1}{32\pi^2}\int_x\bigg[\frac{18}{k^2+\mu^2}+\frac{7\,{\mathcal F}^2}{(k^2+\mu^2)^3}\bigg]\,,
\label{app: eq: V0 gauge}
}
which together with the measure term is \labelcref{app: eq: ptZ}, and reproduces the one-loop $SO(4)$
coefficient \labelcref{app: eq: YM check} for $\mu\to0$.
This is the coefficient of order $V^0$ in the expansion \labelcref{app: eq: V expansion}. 
With $\big[D^2,D_\mu\big]\phi=\big(D^\nu \bar F_{\nu\mu}\big)\phi+2\,\bar F_{\nu\mu}D^\nu\phi$ and $D^\nu \bar F_{\nu\mu}=0$ for the background \labelcref{eq: background used}, the longitudinal subspace
$D_\mu\phi$ is invariant under the full $a^T$ operator,
\al{
\big(-D^2\delta_{\mu\nu}+\Delta{\mathbb E}_{a\,\mu\nu}\big)D^\nu\phi=D_\mu\big(-D^2\phi\big)\,,
\qquad \Delta{\mathbb E}_{a\,\mu\nu}=-2\bar F_{\mu\nu}\,,
\label{app: eq: a intertwining}
}
but not under $-D^2$ alone. The transverse traces of \labelcref{app: eq: gauge traces} therefore refer
to the full $a^T$ operator, and $\Delta{\mathbb E}_a$ must be kept together with $-D^2$, as in
\labelcref{app: eq: D V split}. Splitting it off into $V$ and evaluating it on the eighteen modes
selected by the flat transverse projector would give $\tr[P^{(T)}\Delta{\mathbb E}_aP^{(T)}
\Delta{\mathbb E}_a]=4{\mathcal F}^2$ instead of $8{\mathcal F}^2$, the missing half sitting in the
transverse--longitudinal mixing, which is absent only in the covariant decomposition
$a_\mu=a^T_\mu+D_\mu\phi$.

\vspace{3ex}
\paragraph{$\Tr_\text{A}\ln\tilde L$} where $\tilde L=-\p^2+k^2$. 
It carries no background field,
\al{
\frac{1}{2}\p_{k^2}^3\,\Tr_\text{A}\ln\tilde L=\Tr_\text{A}\big[\tilde L^{-3}\big]
=\frac{1}{32\pi^2}\int_x\frac{6}{k^2}\,.
\label{eq:TrlnL}
}
Therefore, we do not consider this hereafter.

\vspace{3ex}
\paragraph{$\Tr_f\ln\big(\tilde L-{\mathcal W}\tilde Y^{-1}{\mathcal W}^T\big)$.} 
The endomorphism $\Delta{\mathbb E}_a$ contributes to $S$ as well. Since $\tilde Y_0$ is a scalar,
expanding $\tilde Y^{-1}$ in it gives
$S=S_0+\tilde Y_0^{-2}{\mathcal W}\Delta{\mathbb E}_a{\mathcal W}^T
-\tilde Y_0^{-3}{\mathcal W}\Delta{\mathbb E}_a^2{\mathcal W}^T+\cdots$, the term linear in
$\Delta{\mathbb E}_a$ carrying a single power of $\bar F$ and belonging to a different invariant. At order
${\mathcal F}^2$, using $\tr_f[{\mathcal W}X{\mathcal W}^T]=\mu^2L\,\tr_a[XP^\parallel]$ and
$\tr_a[\Delta{\mathbb E}_a^2P^\parallel]
=\tr_a[P^\parallel\Delta{\mathbb E}_aP^\parallel\Delta{\mathbb E}_a]=\frac{3}{2}{\mathcal F}^2$, one obtains
\al{
&\Tr_f\ln S\bigg|_{\Delta{\mathbb E}_a^2}=\frac{H_E(w)}{16\pi^2}\int_x{\mathcal F}^2\,,&
&\Tr_fS^{-1}\bigg|_{\Delta{\mathbb E}_a^2}=\frac{J_E(w)}{16\pi^2k^2}\int_x{\mathcal F}^2\,.
}
Here the threshold functions are given by
\al{
&H_E(w)=-\frac{3\mu^2}{2}\int_0^\infty\!\!\df z\,\frac{z^2}{\Delta\,\tilde Y_0^2}
-\frac{3\mu^4}{4}\int_0^\infty\!\!\df z\,\frac{z^3}{\Delta^2\tilde Y_0^2}
=\frac{3}{8}\bigg[\frac{\arctan\sqrt{w}}{\sqrt{w}}-\ln(1+w)-1\bigg]\,,&&\nn
&J_E(w)=\frac{3\mu^2k^2}{2}\int_0^\infty\!\!\df z\,\frac{z^2}{\Delta^2\tilde Y_0}
+\frac{3\mu^4k^2}{2}\int_0^\infty\!\!\df z\,\frac{z^3}{\Delta^3\tilde Y_0}
=\frac{3}{8}\bigg[1-\frac{\arctan\sqrt{w}}{\sqrt{w}}\bigg]\,,&&
\label{app: eq: HE JE}
}
both vanishing linearly for $w\to0$. This is the ${\mathcal W}$ dressing of the
$\Delta{\mathbb E}_a^2$ trace whose undressed part is contained in \cref{app: eq: V0 gauge}.
Applying the derivatives $\p_{k^2}$, it contributes to $\p_t Z$ as
\al{
\p_t Z\bigg|_{\Delta{\mathbb E}_a^2}
&=\Big(1-\frac{\eta_Z}{2}\Big)\frac{3}{256\pi^2}
\bigg[\frac{3\arctan\sqrt{w}}{\sqrt{w}}+\frac{16w^3+51w^2+56w-3}{(1+w)^3}\bigg]\nn
&\quad+\frac{3\big(\eta_Z-\eta_Y\big)}{256\pi^2}
\bigg[\frac{8w^2+13w+3}{(1+w)^2}-\frac{3\arctan\sqrt{w}}{\sqrt{w}}\bigg]\nn
& = \vcenter{\hbox{\includegraphics[width=24.0mm]{dia05.pdf}}}
\,.
\label{app: eq: ptZ Ea2}
}
Both lines in \cref{app: eq: ptZ Ea2} vanish for $w\to0$; for $w\to\infty$ the first tends to $3/(16\pi^2)$ and the second to
$3/(32\pi^2)$.

There is no correction to the ${\mathcal A}^2$ term due to $\Delta{\mathbb E}_a$ being
of order $\bar F$.
At zeroth order in $\bar A_\mu{}^{mn}$ one has $[{\mathcal W},\tilde Y]=0$, so that with
${\mathcal W}{\mathcal W}^T=\mu^2L$ in \cref{app: eq: W identity}
\al{
&\tilde L-{\mathcal W}\tilde Y^{-1}{\mathcal W}^T\bigg|_{\bar A=0}=\tilde L-\frac{\mu^2L}{\tilde L+\mu^2}
=\frac{\Delta}{\tilde L+\mu^2}\,,& &\Delta=\tilde L^2+\mu^2k^2
= (-\p^2 + k^2)^2 + \mu^2 k^2  \,,
\label{app: eq: S zeroth}
}
which contains no background field and contributes only to $\int_x 1$. 
The background dependence follows from
\al{
\tilde Y^{-1}=\frac{1}{\tilde L+\mu^2}
+\frac{1}{\tilde L+\mu^2}\big(D^2-\p^2\big)\frac{1}{\tilde L+\mu^2}+\dots\,,
\label{app: eq: Y expansion}
}
inserted into $\Tr\ln$ and expanded to second order. This is the only place where
$[{\mathcal W},\tilde Y]\neq0$ enters. 
Writing $\tilde Y=\tilde Y_0+\delta$ with $\tilde Y_0=-\p^2+\mu^2+k^2$ and
\al{
&\delta=\delta_1+\delta_2\,,&
&\delta_1\,a_\nu=-2\big[\bar A^\mu,\p_\mu a_\nu\big]-\big[\p^\mu \bar A_\mu,a_\nu\big]\,,&
&\delta_2\,a_\nu=-\big[\bar A^\mu,\big[\bar A_\mu,a_\nu\big]\big]\,,
}
one has $\tilde L-{\mathcal W}\tilde Y^{-1}{\mathcal W}^T=S_0+S_1+S_2$ with
\al{
&S_0=\Delta/\tilde Y_0\,,&
&S_1={\mathcal W}\tilde Y_0^{-1}\delta_1\tilde Y_0^{-1}{\mathcal W}^T\,,&
&S_2={\mathcal W}\tilde Y_0^{-1}\big(\delta_2-\delta_1\tilde Y_0^{-1}\delta_1\big)\tilde Y_0^{-1}{\mathcal W}^T\,.
}
Then, the contribution from $f$ at the $\bar A^2$ order reads
\al{
&\Tr_f\ln \big(\tilde L-{\mathcal W}\tilde Y^{-1}{\mathcal W}^T\big)\Big|_{{\mathcal O}(\bar A^2)}=\Tr_f\big[S_0^{-1}S_2\big]
-\frac{1}{2}\Tr_f\big[S_0^{-1}S_1S_0^{-1}S_1\big]\,.
\label{app: eq: S expansion}
}
Both $S_1$ and $S_2$ carry a factor $\mu^2$ through ${\mathcal W}{\mathcal W}^T=\mu^2L$.
\Cref{app: eq: S expansion} is a two point function of the background field. It has to be evaluated
on \labelcref{eq: background used} itself; a plane wave $\bar A_\mu{}^{mn}\propto\epsilon_\mu{}^{mn}e^{ipx}$
does not suffice for either invariant, because the two point function contains further invariants
besides ${\mathcal A}^2$ and ${\mathcal F}^2$ which a single polarization cannot separate. Near $r=0$
\labelcref{eq: background used} is linear,
$\bar A_\nu{}^{ab}=B_{\nu\rho}{}^{ab}x^\rho$ with
$B_{\nu\rho}{}^{ab}=\sqrt{\bar F/c}\,(\delta_\rho^a\delta_\nu^b-\delta_\rho^b\delta_\nu^a)$, and
$\bar F_{\mu\nu}{}^{ab}=2B_{\nu\mu}{}^{ab}$ while ${\mathcal A}^2$ vanishes. The vertices carry the
position operator,
\al{
&\delta_1=-2\,\big[B^\mu{}_\rho,\;\cdot\;\big]\,\hat x^\rho\,\p_\mu\,,&
&\delta_2=-\big[B^\mu{}_\rho,\big[B_{\mu\sigma},\;\cdot\;\big]\big]\,\hat x^\rho\hat x^\sigma\,,
}
with $\hat x^\rho=i\p/\p q_\rho$ and $\p_\mu=iq_\mu$ in momentum space. Commuting all $\hat x$ to the
right by $\hat x^\rho F(\hat q)=F(\hat q)\hat x^\rho+i\p F/\p q_\rho$, a term with $n$ remaining
factors $\hat x$ contributes $\int_x x^{\rho_1}\!\cdots x^{\rho_n}$ times a $q$-integral. For $n=0$
the density carries no $x$ and gives the coefficient of $\int_x{\mathcal F}^2$, since $\bar F_{\mu\nu}{}^{ab}$
is constant. For $n=1$ the integral is odd and drops. For $n=2$ the $q$-integral is proportional to
$\delta^{\rho\sigma}$, so that the term is proportional to $\int_x r^2$, which is the second invariant,
$\int_x{\mathcal A}^2=\frac{6\bar F}{c}\int_x r^2$ of \labelcref{app: eq: bg invariants}. In the first case the vertices act as
\al{
&\delta_1\to 2\,\big[B^\mu{}_\rho,\;\cdot\;\big]\,\frac{\p}{\p q_\rho}\,q_\mu\,,&
&\delta_2\to\big[B^\mu{}_\rho,\big[B_{\mu\sigma},\;\cdot\;\big]\big]\,
\frac{\p}{\p q_\rho}\frac{\p}{\p q_\sigma}\,,
}
each derivative acting on everything to its right. Applied to $\Tr_{a}\ln\tilde Y$ this reproduces the
heat kernel result \labelcref{app: eq: V0 gauge} exactly.

The $f$ index space drops out of \labelcref{app: eq: S expansion} because
${\mathcal W}^T{\mathcal W}=\mu^2LP^\parallel$ of \labelcref{app: eq: Ppar def} gives
\al{
\tr_f\big[{\mathcal W}X{\mathcal W}^T\big]=\mu^2L\,\tr_a\big[XP^\parallel\big]\,.
}
For $p=0$ the angular averages over $\hat q$ are, for the background \labelcref{eq: background used},
\al{
&\big\langle\tr_a\big[\delta_2P^\parallel\big]\big\rangle
=\frac{1}{L}\big\langle\tr_a\big[\delta_1^2P^\parallel\big]\big\rangle=\frac{{\mathcal A}^2}{2}\,,&
&\big\langle\tr_a\big[\delta_1P^\parallel\delta_1P^\parallel\big]\big\rangle=0\,,
}
the last one exactly, so that the $S_1S_1$ term of \labelcref{app: eq: S expansion} drops. The two
remaining traces combine into
$\frac{1}{2}{\mathcal A}^2(1-L/\tilde Y_0)=\frac{1}{2}{\mathcal A}^2(\mu^2+k^2)/\tilde Y_0$ and
\al{
\Tr_f\ln (\tilde L-{\mathcal W}\tilde Y^{-1}{\mathcal W}^T)\bigg|_{{\mathcal A}^2}
&=\frac{1}{32\pi^2}\bigg(\int_x{\mathcal A}^2\bigg)\int_0^\infty\!\!\df z\;
\frac{\mu^2\big(\mu^2+k^2\big)\,z^2}{\Delta\,\tilde Y_0^2}\nn
&\equiv\frac{\Lambda(w)}{16\pi^2}\int_x{\mathcal A}^2\,,
\label{app: eq: Trln S A2}
}
where
\al{
\Lambda(w)=\frac{k^2(1+w)}{2}\bigg(1-\frac{\arctan\sqrt{w}}{\sqrt{w}}\bigg)\,.
}
For the $\mathcal A^2$ term, one obtains, using $w=\mu^2/k^2$,
\al{
\frac{k^6}{2}\p_{k^2}^3 \Tr_f\ln\big(\tilde L-{\mathcal W}\tilde Y^{-1}{\mathcal W}^T\big)\bigg|_{{\mathcal A}^2}
&=\frac{3\,k^2}{512\pi^2}\bigg[\frac{1-w}{\sqrt{w}}\arctan\sqrt{w}
-\frac{3+2w+3w^2}{3(1+w)^2}\bigg]\int_x{\mathcal A}^2\nn
&= \vcenter{\hbox{\includegraphics[width=23.5mm]{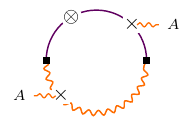}}}\,,
\label{app: eq: ptm2 iii}
}
which vanishes as $w^2$ for $w\to0$, as required by the factor $\mu^2$ of $S_1$ and $S_2$. 

For the $\mathcal F^2$ term, we write
\al{
\Tr_f\ln \big(\tilde L-{\mathcal W}\tilde Y^{-1}{\mathcal W}^T\big)\bigg|_{{\mathcal F}^2}=\frac{H(w)}{16\pi^2}\int_x{\mathcal F}^2\,.
}
Here, $H$ is the dimensionless threshold function depending only on $w=\mu^2/k^2$ such that
\al{
H(w)&=\frac{\mu^2}{32}\int_0^\infty\!\!\df z\;\frac{z}{\tilde Y_0^3\,\Delta^2}
\Big[2k^2\big(\mu^2+k^2\big)^3+11k^2\big(\mu^2+k^2\big)^2z+\big(\mu^2+k^2\big)\big(13k^2+\mu^2\big)z^2+\big(k^2+6\mu^2\big)z^3-3z^4\Big]\nn
&=\frac{1}{64}\bigg[\Big(1+\frac{8}{w}\Big)\ln(1+w)-\frac{9\arctan\sqrt{w}}{\sqrt{w}}+1\bigg]\nn
&=\frac{11}{1920}w^2-\frac{1}{168}w^3+{\mathcal O}(w^4)\,,
}
which vanishes as $w^2$ for $w\to0$.
Since $\p_{k^2}w=-w/k^2$, three derivatives give
\al{
\frac{k^6}{2}\p_{k^2}^3 \Tr_f\ln\big(\tilde L-{\mathcal W}\tilde Y^{-1}{\mathcal W}^T\big)\bigg|_{{\mathcal F}^2}
&=\frac{k^6}{32\pi^2}\,\p^3_{k^2}H\int_x{\mathcal F}^2
=-\frac{1}{32\pi^2}\Big[6w\,H'+6w^2H''+w^3H'''\Big]\int_x{\mathcal F}^2\nn
&=-\frac{1}{16384\pi^2}\bigg[\frac{27\arctan\sqrt{w}}{\sqrt{w}}
+\frac{16w^3+11w^2-72w-27}{(1+w)^3}\bigg]\int_x{\mathcal F}^2\nn
&= \vcenter{\hbox{\includegraphics[width=23.5mm]{dia03.pdf}}}\,,
\label{app: eq: ptZ iii}
}
so that $\p_t Z|_\text{(iii)}$ behaves as $-11w^2/(320\pi^2)$ for $w\to0$ and tends to
$-1/(128\pi^2)$ for $w\to\infty$.

\vspace{3ex}
\paragraph{$\Tr_f\big(\tilde L-{\mathcal W}\tilde Y^{-1}{\mathcal W}^T\big)^{-1}$ and $\Tr_\text{A}\,\tilde L^{-1}$.}
The latter carries no background field at all, the same as \cref{eq:TrlnL}. 
The former is evaluated on \cref{eq: background used} in the same way as $H$:
\al{
\Tr_f\big(\tilde L-{\mathcal W}\tilde Y^{-1}{\mathcal W}^T\big)^{-1}\bigg|_{{\mathcal F}^2} 
=\frac{J(w)}{16\pi^2k^2}\int_x{\mathcal F}^2\,.
}
Here, we defined
\al{
J(w)&=-\frac{\mu^2k^2}{32}\int_0^\infty\!\!\df z\;\frac{z}{\tilde Y_0^3\,\Delta^3}
\Big[2k^2\big(\mu^2+k^2\big)^4+13k^2\big(\mu^2+k^2\big)^3z+24k^2\big(\mu^2+k^2\big)^2z^2\nn
&\hspace{7em}+\big(\mu^2+k^2\big)\big(14k^2+5\mu^2\big)z^3-2\big(k^2-\mu^2\big)z^4-3z^5\Big]\nn
&=\frac{1}{64}\bigg[\frac{13}{w}\ln(1+w)-\Big(4-\frac{24}{w}\Big)\frac{\arctan\sqrt{w}}{\sqrt{w}}
-1-\frac{24}{w}\bigg] \nn
&=-\frac{11}{1920}w+{\mathcal O}(w^2)\,,
}
so that the second line of \cref{app: eq: V0 assembled} adds
\al{
\frac{k^6}{4}\p^2_{k^2}\big[J(w)/k^2\big]
=\frac{1}{4}\big(2J+4wJ'+w^2J''\big)
&=\frac{1}{256}\bigg[\frac{6+13w+6w^2-2w^3}{w(1+w)^2}
-\frac{3(2+w)\arctan\sqrt{w}}{w^{3/2}}\bigg]\nn
&= \vcenter{\hbox{\includegraphics[width=23.5mm]{dia03.pdf}}}\,,
\label{app: eq: ptZ etadiff}
}
which vanishes as $-11w/1280$ for $w\to0$ and tends to $-1/128$ for $w\to\infty$.

The terms with two remaining $\hat x$, that is the part proportional to $\int_x r^2$, give
\al{
\Tr_f\big(\tilde L-{\mathcal W}\tilde Y^{-1}{\mathcal W}^T\big)^{-1}\bigg|_{{\mathcal A}^2}=\frac{\hat J(w)}{16\pi^2}\int_x{\mathcal A}^2\,,
}
where the threshold function is
\al{
\hat J(w)&=-\frac{\mu^2\big(\mu^2+k^2\big)}{2}\int_0^\infty\!\!\df z\;
\frac{z^2}{\tilde Y_0\,\Delta^2}\nn
&=\frac{1+w}{4}\bigg[\frac{\ln(1+w)}{w}-\frac{\arctan\sqrt{w}}{\sqrt{w}}\bigg]\nn
&=-\frac{w}{24}+{\mathcal O}(w^2)\,.
}
One obtains
\al{
\frac{k^6}{4}\p^2_{k^2}\hat J(w)&=\frac{k^{2}}{4}\big(2w\hat J'+w^2\hat J''\big)
=\frac{k^2}{64}\bigg[\frac{w-1}{1+w}-\frac{3w-1}{\sqrt{w}}\arctan\sqrt{w}\bigg]\nn
&= \vcenter{\hbox{\includegraphics[width=23.5mm]{dia03.pdf}}}\,,
\label{app: eq: ptm2 etadiff}
}
which vanishes as $-k^2w/48$ for $w\to0$ and grows as $-3\pi k^2\sqrt{w}/128$ for
$w\to\infty$.

To summarize, \cref{app: eq: V0 assembled} gives
\al{
&\p_t Z\bigg|_{V=0}=\Big(1-\frac{\eta_Z}{2}\Big)\bigg\{\frac{7}{4\pi^2}\frac{1}{(1+w)^3}
-\frac{1}{2048\pi^2}\bigg[\frac{27\arctan\sqrt{w}}{\sqrt{w}}
+\frac{16w^3+11w^2-72w-27}{(1+w)^3}\bigg]\nn
&\qquad\qquad\qquad\quad
+\frac{3}{256\pi^2}\bigg[\frac{3\arctan\sqrt{w}}{\sqrt{w}}
+\frac{16w^3+51w^2+56w-3}{(1+w)^3}\bigg]\bigg\}+\frac{1}{12\pi^2}\nn
&\qquad \qquad \qquad
+\frac{\eta_Z-\eta_Y}{512\pi^2}\bigg[\frac{6+13w+6w^2-2w^3}{w(1+w)^2}
-\frac{3(2+w)\arctan\sqrt{w}}{w^{3/2}}\bigg]\nn
&\qquad\qquad\qquad
+\frac{3\big(\eta_Z-\eta_Y\big)}{256\pi^2}\bigg[\frac{8w^2+13w+3}{(1+w)^2}
-\frac{3\arctan\sqrt{w}}{\sqrt{w}}\bigg]\,,\\
&\bar m^2\,\p_t Y\bigg|_{V=0}=\Big(1-\frac{\eta_Z}{2}\Big)\frac{3\,k^2}{128\pi^2}
\bigg[\frac{1-w}{\sqrt{w}}\arctan\sqrt{w}-\frac{3+2w+3w^2}{3(1+w)^2}\bigg]\nn
&\qquad\qquad\qquad
+\frac{k^2\big(\eta_Z-\eta_Y\big)}{256\pi^2}
\bigg[\frac{w-1}{1+w}-\frac{3w-1}{\sqrt{w}}\arctan\sqrt{w}\bigg]\,.
\label{app: eq: V0 result}
}

\subsubsection{Terms linear in \texorpdfstring{$V$}{V}}

We evaluate the second term of \cref{app: eq: V expansion},
\al{
\p_t\Gamma_k\bigg|_{{\mathcal O}(V)}=-\,k^6\,\Tr\bigg[\Big(1-\frac{E}{2}\Big)
\sum_{\substack{i+j=4\\ i,j\geq1}}G^iVG^j\bigg]\,.
\label{app: eq: OV start}
}
The diagonal entries $\Delta{\mathbb E}_f$ and $\Delta{\mathbb E}_\text{A}$ enter at first order. 
With $V$ in the $ff$ block only, one has
\al{
\Big[\big(G^{-1}+V\big)^{-3}\Big]_{ff}\bigg|_{{\mathcal O}(V)}
=-\sum_{\substack{i+j=4\\ i,j\geq1}}\big[G^i\big]_{ff}\,\Delta{\mathbb E}_f\,\big[G^j\big]_{ff}\,,
\label{eq:Vff}
}
and correspondingly for AA, where $\tilde H^\text{(A)}$ does not mix and $\big[G^i\big]_\text{AA}
=\tilde L^{-i}$,
\al{
\Big[\big(G^{-1}+V\big)^{-3}\Big]_\text{AA}\bigg|_{{\mathcal O}(V)}
=-\sum_{\substack{i+j=4\\ i,j\geq1}}\big[G^i\big]_\text{AA}\,\Delta{\mathbb E}_\text{A}\,
\big[G^j\big]_\text{AA}=-\frac{3\,\Delta{\mathbb E}_\text{A}}{\tilde L^4}\,.
}
Note that $\big[G^i\big]_{ff}\big[G^j\big]_{ff}\neq\big[G^{i+j}\big]_{ff}$ because $G$ is not block diagonal, and that $\p_z G\neq-G^2$ because ${\mathcal W}\propto\mu\sqrt z$ depends on $z$; the replacement $\sum_{i+j=4}\to3G^4$ and a partial integration in $z$ are therefore not allowed in \cref{eq:Vff}. 
Using \cref{app: eq: schur} at $\bar A_\mu{}^{mn}=0$, one has
\al{
&\big[G\big]_{ff}=\frac{\tilde Y}{\Delta}\,,&
&\big[G^2\big]_{ff}=\frac{\sigma\tilde Y-\Delta}{\Delta^2}\,,&
&\big[G^3\big]_{ff}=\frac{\sigma^2\tilde Y-2\sigma\Delta+\Delta\tilde L}{\Delta^3}\,,
\label{app: eq: G ff powers}
}
where we introduced $\sigma=\tilde L+\tilde Y$.
Here it may be worth mentioning that on the two dimensional $f$--$P^\parallel a^T$ subspace, $G^{-1}$ obeys its characteristic equation, so
that $G^2=(\sigma/\Delta)\,G-1/\Delta$ and all powers follow from $G^n=p_nG+q_n$ with $p_1=1$,
$q_1=0$ and
\al{
&p_{n+1}=\frac{\sigma}{\Delta}p_n+q_n\,,& &q_{n+1}=-\frac{p_n}{\Delta}\,,&
&\big[G^n\big]_{ff}=p_n\frac{\tilde Y}{\Delta}+q_n\,,& &\big[G^n\big]_{fa}=-p_n\frac{\mu\sqrt{z}}{\Delta}\,,
}
with $\tilde Y=\tilde L+\mu^2$ and $\Delta=\tilde L^2+\mu^2k^2$.

For the contribution from the $f$ propagation, one finds
\al{
{\mathcal Q}(w)&\equiv k^4\int_0^\infty\!\!\df z\,z\!\!\sum_{\substack{i+j=4\\ i,j\geq1}}\!\!
\big[G^i\big]_{ff}\big[G^j\big]_{ff}\nn
&=k^4\int_0^\infty\!\!\df z\,z\;
\frac{3\sigma^2\tilde Y^2-6\sigma\tilde Y\Delta+2\tilde L\tilde Y\Delta+\Delta^2}{\Delta^4}\nn
&=\frac{7+8w}{16}+\frac{1+3w}{16}\,\frac{\arctan\sqrt{w}}{\sqrt{w}}\,.
\label{app: eq: calQ}
}
Because $G$ is not block diagonal, $V_{ff}$ also contributes to the $a^Ta^T$ diagonal block through the
mixing path $a^T\to f\to a^T$, and that contribution carries the weight $\eta_Z$ instead of $\eta_Y$,
\al{
{\mathcal Q}_\text{mix}(w)&\equiv k^4\int_0^\infty\!\!\df z\,z\!\!\sum_{\substack{i+j=4\\ i,j\geq1}}\!\!
\big[G^i\big]_{a^Tf}\big[G^j\big]_{fa^T}\nn
&=k^4\int_0^\infty\!\!\df z\,z\;\frac{\mu^2z\,\big(3\sigma^2-2\Delta\big)}{\Delta^4}\nn
&=\frac{1+3w}{16(1+w)}+\frac{3w-1}{16}\,\frac{\arctan\sqrt{w}}{\sqrt{w}}\,,
\label{app: eq: calQZ}
}
with ${\mathcal Q}_\text{mix}\to0$ for $w\to0$ and
${\mathcal Q}+{\mathcal Q}_\text{mix}=3k^4\int_0^\infty\df z\,z\,[G^4]_{ff}$, the value that cyclicity would give
for a single weight. 

For $\tilde H^\text{(A)}$ there is no mixing and the corresponding integral is $\frac12$ with weight $\eta_Y$
only. \Cref{app: eq: OV start} therefore becomes
\al{
\p_t\Gamma_k\bigg|_{{\mathcal O}(V)}=-\frac{k^2}{16\pi^2}\int_x\bigg\{
\bigg[\Big(1-\frac{\eta_Y}{2}\Big){\mathcal Q}(w) +\Big(1-\frac{\eta_Z}{2}\Big){\mathcal Q}_\text{mix}(w)\bigg]
\tr_6\big[\Delta{\mathbb E}_f\big]
+\Big(1-\frac{\eta_Y}{2}\Big)\frac{1}{2}\,\tr_6\big[\Delta{\mathbb E}_\text{A}\big]\bigg\}\,.
}
The ${\mathcal F}^2$ part comes from $\tr_6[\Delta{\mathbb E}_f]$ alone, the ${\mathcal A}^2$ part from
both traces; see \cref{app: eq: H E traces}.
From \Cref{app: eq: H E traces,app: eq: projections}, one finds
\al{
&\p_t Z\bigg|_{{\mathcal O}(V)}=-\frac{7}{16\pi^2\,w}
\bigg[\Big(1-\frac{\eta_Y}{2}\Big){\mathcal Q}+\Big(1-\frac{\eta_Z}{2}\Big){\mathcal Q}_\text{mix}\bigg]
= \vcenter{\hbox{\includegraphics[width=21.2mm]{dia07.pdf}}}
+ \vcenter{\hbox{\includegraphics[width=14.6mm]{dia08.pdf}}}\,,\\
&\bar m^2\,\p_t Y\bigg|_{{\mathcal O}(V)}=-\frac{3\,k^2}{16\pi^2}
\bigg[\Big(1-\frac{\eta_Y}{2}\Big)\big(1+{\mathcal Q}\big)
+\Big(1-\frac{\eta_Z}{2}\Big){\mathcal Q}_\text{mix}\bigg]
= \vcenter{\hbox{\includegraphics[width=20.8mm]{dia16.pdf}}}
+ \vcenter{\hbox{\includegraphics[width=20.9mm]{dia15.pdf}}}\,,
\label{app: eq: OV result}
}
which reduce to \cref{app: eq: ptZ H,app: eq: ptm2} for $w\to0$. 
The $f$ traces entering here are those of \cref{app: eq: H E traces}, used as the free-slice traces of the direct
$\Delta{\mathbb E}_f$ insertion. 
\Cref{app: eq: OV result} is therefore the direct endomorphism contribution only. The projected trace
contains at the same order further second order terms, generated because $P^{(f)}$ does not commute
with the position operator carried by the background; they are derived in \cref{app: eq: cw}.

\subsubsection{Terms quadratic in \texorpdfstring{$V$}{V}}

We evaluate the third term of \cref{app: eq: V expansion}.
\al{
\p_t\Gamma_k\bigg|_{O(V^2)}
&=k^6\,\Tr\bigg[\Big(1-\frac{E}{2}\Big)\bigg(\sum_{\substack{i+j+l=5\\ i,j,l\geq1}}G^iVG^jVG^l\bigg)\bigg]\,.
\label{app: eq: V2 start}
}
Here, for the part of the weight proportional to the unit matrix cyclicity is unrestricted, so that one writes
\al{
\sum_{\substack{i+j+l=5\\ i,j,l\geq1}}\Tr\big[G^iVG^jVG^l\big]
=3\,\Tr\big[G^4VGV\big]+3\,\Tr\big[G^3VG^2V\big]
=-\frac{1}{4}\,\p_{k^2}^3\,\Tr\big[(GV)^2\big]\,.
\label{app: eq: V2 cyclic}
}
Since $V$ is already of first order in the background, $G$ may be taken at
$\bar A_\mu{}^{mn}=0$, where it is the matrix \labelcref{app: eq: schur} with $\tilde Y\to\tilde L+\mu^2$. Its
diagonal entries are
\al{
&g_f=\frac{\tilde L+\mu^2}{\Delta}\,,& &g_\text{A}=\frac{1}{\tilde L}\,,&
&g_a=\frac{\tilde L}{\Delta}P^\parallel+\frac{P^\perp}{\tilde L+\mu^2}\,,&
&g_{fa}=-\frac{{\mathcal W}}{\Delta}\,,
\label{app: eq: dressed g}
}
with $\Delta=\tilde L^2+\mu^2k^2$. Since ${\mathcal W}$, $P^\parallel$ and $P^\perp$ carry no $k^2$,
$G$ decomposes into five channels with $k^2$ independent operators,
\al{
G=\frac{\tilde Y_0}{\Delta}\,\Pi_f+\frac{1}{\tilde L}\,\Pi_\text{A}
+\frac{\tilde L}{\Delta}\,\Pi_\parallel+\frac{1}{\tilde Y_0}\,\Pi_\perp
-\frac{1}{\Delta}\,\Pi_{\mathcal W}\equiv\sum_{\alpha=\{f,\text{A},\parallel,\perp,{\mathcal W}\}}\gamma_\alpha\Pi_\alpha\,,
\label{app: eq: G channels}
}
where $\Pi_f$ and $\Pi_\text{A}$ are the unit operators on the $f$ and $\tilde H^\text{(A)}$ blocks,
$\Pi_\parallel=P^\parallel$ and $\Pi_\perp=P^\perp$ those of \labelcref{app: eq: Ppar def} on $a^T$,
and $\Pi_{\mathcal W}$ carries ${\mathcal W}$ and ${\mathcal W}^T$ in the $fa$ and $af$ positions.
The gammas are
\al{
&\gamma_f=\tilde Y_0/\Delta\,,&
&\gamma_\text{A}=1/\tilde L\,,&
&\gamma_\parallel=\tilde L/\Delta\,,&
&\gamma_\perp=1/\tilde Y_0\,,&
&\gamma_{\mathcal W}=-1/\Delta\,,
}
\Cref{app: eq: G channels} is exact and equivalent to \cref{app: eq: dressed g}. 
Consequently, one gives
\al{
&\Tr\big[(GV)^2\big]=\int_x\int_q\sum_{\alpha\beta=\{f,\text{A},\parallel,\perp,{\mathcal W}\}}\gamma_\alpha\gamma_\beta\,T_{\alpha\beta}\,,&
&T_{\alpha\beta}=\tr\big[\Pi_\alpha V\Pi_\beta V\big]\,,
\label{app: eq: V2 channels}
}
where the index traces $T_{\alpha\beta}$ carry no $k^2$, so that $\p_{k^2}^3$ acts on the products $\gamma_\alpha\gamma_\beta$ alone and the momentum integral factorizes from the index algebra. 
For a pair of scalar channels, the kernel is
\al{
{\mathcal K}_{\alpha\beta}=-\frac{1}{4}\,\p_{k^2}^3\big[\gamma_\alpha\gamma_\beta\big]\,.
\label{app: eq: V2 kernel new}
}
The channels
$\Pi_\parallel$, $\Pi_\perp$ resolve the $a^T$ propagator, and $\Pi_{\mathcal W}$ produces the cross
terms that arise because $G$ is not block diagonal.

From \cref{app: eq: eg expansion} with $G^{\mu\rho}_{(1)}=-f^{\mu\rho}+\frac{1}{2}f^\sigma{}_\sigma\delta^{\mu\rho}$, the entries of $V$ are
\al{
&f\,V_{fa}\,a^T=\sqrt{2}\,\mu\,G^{\mu\rho}_{(1)}\bar A_\mu{}^{mn}a^T_{\rho mn}
+\frac{1}{\sqrt{2}\,\mu}D_\mu a^T_{\nu ab}\Big[f^\tau{}_\tau \bar F^{\mu\nu ab}-2f^{\mu\rho}\bar F_\rho{}^{\nu ab}
+2f^{\nu\rho}\bar F_\rho{}^{\mu ab}\Big]
\equiv f\,V^\text{(A)}_{fa}\,a^T + f\,V^{(F)}_{fa}\,a^T\,,\nn
&\tilde H^\text{(A)}V_{\text{A}a}a^T=-2\mu\,\bar A_\mu{}^\nu{}_\sigma\,a^{T\mu\sigma\rho}\tilde H^\text{(A)}_{\nu\rho}\,,
}
while $V_{f\text{A}}$ follows from ${\mathcal M}_\text{SA}$ in \Cref{app: sec: free parts} with
$\tilde H^\text{(S)}\to f$ and $\p^\mu f_{\mu\nu}=0$, so that only the terms with $\Omega_\text{SA}$ and
$G_{(1)}$ remain. 
Since $\Delta{\mathbb E}_a$ is part of ${\mathcal D}$ by \cref{app: eq: D V split}, its square is already contained in \cref{app: eq: V0 gauge} and is
not counted again here. 
What remains is its cross term with $V^{(F)}_{fa}$, which is the leading term of the expansion of $G$ in $\Delta{\mathbb E}_a$ and is not part of the pure $a^T$ trace. 
The diagonal vierbein blocks enter as well: $\Delta{\mathbb E}_\text{A}$ has a part of first order in $\bar A$, namely $-8\,\Omega_\text{AA}{}_\mu{}^{mn}\bar A^\mu{}_{mn}$, whereas the
corresponding part of $\Delta{\mathbb E}_f$, built from $\Omega_{ff}$ and $G^{\mu\rho}_{(1)}\bar A_\mu{}^{mn}\varpi^{(f)}_{\rho mn}$, vanishes identically on transverse $f_{\mu\nu}$, so that indeed $\Delta{\mathbb E}_f={\mathcal O}(\bar A^2,\bar F^2)$ and only $\Delta{\mathbb E}_\text{A}$ has to be kept here.

For the background \labelcref{eq: background used}, the two invariants are independent, and pairs of $\bar A$'s may be averaged over the direction of $x$, i.e., ${\mathcal A}_{\mu\rho}\to\frac{1}{4}{\mathcal A}^2\delta_{\mu\rho}$; see \cref{app: eq: bg invariants} for the definition of $\mathcal A_{\mu\rho}$. 
It is equivalent to the average over the direction of $q$. With $z=q^2$ the nonvanishing index traces \labelcref{app: eq: V2 channels} are then, in the ${\mathcal F}^2$ sector,
\al{
&T_{f\parallel}=\tr\big[V^{(F)}_{fa}P^\parallel V^{(F)}_{af}\big]
=\frac{7}{8}\,\frac{z}{\mu^2}\,{\mathcal F}^2\,,\nn
&T_{\parallel{\mathcal W}}
=2\,{\rm Re}\,\tr\big[P^\parallel\Delta{\mathbb E}_a{\mathcal W}^TV^{(F)}_{fa}\big]
=2z\,{\mathcal F}^2\,,\nn
&T_{{\mathcal W}{\mathcal W}}=2\,{\rm Re}\,\tr\big[\big({\mathcal W}^TV^{(F)}_{fa}\big)^2\big]
=\frac{7}{4}\,z^2{\mathcal F}^2\,,
\label{app: eq: V traces F}
}
and in the ${\mathcal A}^2$ sector,
\al{
&T_{f\text{A}}=\tr\big[V_{f\text{A}}V_{\text{A}f}\big]=\frac{z}{4}\,{\mathcal A}^2\,,&
&T_\text{AA}=\tr\big[\Delta{\mathbb E}_\text{A}^2\big]=\frac{z}{2}\,{\mathcal A}^2\,,\nn
&T_{f\parallel}=\tr\big[V^{(A)}_{fa}P^\parallel V^{(A)}_{af}\big]=\frac{7}{8}\,\mu^2{\mathcal A}^2\,,&
&T_{f\perp}=\tr\big[V^{(A)}_{fa}P^\perp V^{(A)}_{af}\big]=\frac{7}{4}\,\mu^2{\mathcal A}^2\,,\nn
&T_{\text{A}\parallel}=\tr\big[V_{\text{A}a}P^\parallel V_{a\text{A}}\big]
=\frac{3}{8}\,\mu^2{\mathcal A}^2\,,&
&T_{\text{A}\perp}=\tr\big[V_{\text{A}a}P^\perp V_{a\text{A}}\big]
=\frac{9}{8}\,\mu^2{\mathcal A}^2\,,\nn
&T_{\text{A}{\mathcal W}}=2\,{\rm Re}\,\tr\big[V_{\text{A}a}{\mathcal W}^TV_{f\text{A}}\big]
=-\frac{1}{4}\,\mu^2z\,{\mathcal A}^2\,,&
&T_{{\mathcal W}{\mathcal W}}=2\,{\rm Re}\,\tr\big[\big({\mathcal W}^TV^{(A)}_{fa}\big)^2\big]
=-\frac{7}{4}\,\mu^4z\,{\mathcal A}^2\,.
\label{app: eq: V traces A}
}
The entries containing $\Pi_{\mathcal W}$ are the cross terms, the factor $2\,{\rm Re}$ coming from its $fa$ and $af$ entries. 
$T_{\parallel{\mathcal W}}$ in \cref{app: eq: V traces F} still involves $\Delta{\mathbb E}_a$, but through the path $f\to a^T\to f$ which cannot reach the longitudinal modes because ${\mathcal W}P^\perp=0$, so that the flat projector is adequate there. 
The traces were evaluated on the thirty physical modes in \cref{app: eq: Hessian matrix} using the covariant transversality $\bar D^\mu a^T_\mu{}^{mn}=0$, which is what generates $V_{\text{A}a}$ in the first place.

Inserting \cref{app: eq: V2 channels} into \cref{app: eq: V2 cyclic},
\cref{app: eq: V2 start} becomes
\al{
\p_t\Gamma_k\bigg|_{O(V^2)}=-\frac{k^6}{64\pi^2}\int_x\int_0^\infty\!\!\df z\,z\;\p_{k^2}^3
\bigg\{\bigg[\frac{7z}{4\mu^2\Delta}+\frac{z\big(7z-8\tilde L\big)}{2\Delta^2}\bigg]{\mathcal F}^2
+\bigg[\frac{z\big(\tilde L+2\mu^2\big)}{2\tilde L\Delta}+\frac{z}{2\tilde L^2}
+\frac{6\mu^2}{\Delta}+\frac{9\mu^2}{4\tilde L\tilde Y_0}\bigg]{\mathcal A}^2\bigg\}\,,
}
where $\tilde L\tilde Y_0=\Delta+\mu^2z$ was used to collapse the sums of
\cref{app: eq: V traces F,app: eq: V traces A}. The $z$ integrals are elementary and define the two
threshold functions
\al{
\Phi_{\mathcal F}(w)&=-8k^6\int_0^\infty\!\!\df z\,z\;\p_{k^2}^3
\bigg[\frac{7z}{4\mu^2\Delta}+\frac{z\big(7z-8\tilde L\big)}{2\Delta^2}\bigg]\nn
&=\frac{9\arctan\sqrt{w}}{\sqrt{w}}+\frac{28+39w+15w^2-4w^3}{w(1+w)^2}\,,\\
\Phi_{\mathcal A}(w)&=-16k^4\int_0^\infty\!\!\df z\,z\;\p_{k^2}^3
\bigg[\frac{z\big(\tilde L+2\mu^2\big)}{2\tilde L\Delta}+\frac{z}{2\tilde L^2}
+\frac{6\mu^2}{\Delta}+\frac{9\mu^2}{4\tilde L\tilde Y_0}\bigg]\nn
&=\frac{3(1+17w)\arctan\sqrt{w}}{\sqrt{w}}
+\frac{29+304w+327w^2+112w^3}{(1+w)^2}\,,
\label{app: eq: V2 thresholds}
}
so that the projections \labelcref{app: eq: projections} give
\al{
&\p_t Z\bigg|^{\eta=0}_{V^2}=\frac{\Phi_{\mathcal F}(w)}{64\pi^2}
= \vcenter{\hbox{\includegraphics[width=27.6mm]{dia09.pdf}}}
+ \vcenter{\hbox{\includegraphics[width=25.8mm]{dia12.pdf}}}
+ \vcenter{\hbox{\includegraphics[width=24.0mm]{dia13.pdf}}}\,,\\
&\bar m^2\,\p_t Y\bigg|^{\eta=0}_{V^2}=\frac{k^2\,\Phi_{\mathcal A}(w)}{256\pi^2}
= \vcenter{\hbox{\includegraphics[width=27.1mm]{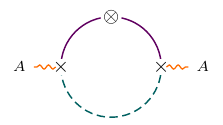}}}
+ \vcenter{\hbox{\includegraphics[width=27.1mm]{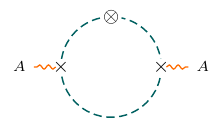}}}
+ \vcenter{\hbox{\includegraphics[width=27.1mm]{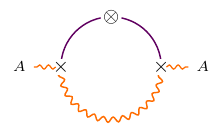}}}
\nn
&\qquad\qquad\qquad\qquad\qquad\qquad
+ \vcenter{\hbox{\includegraphics[width=27.1mm]{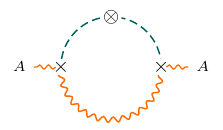}}}
+ \vcenter{\hbox{\includegraphics[width=25.3mm]{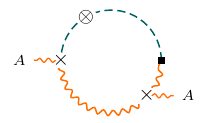}}}
+ \vcenter{\hbox{\includegraphics[width=23.5mm]{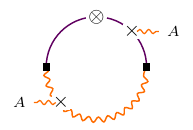}}}\,,
\label{app: eq: V2 result}
}
at $\eta_Z=\eta_Y=0$. 
Let us here take into account the weight in \cref{app: eq: weight split}.
Writing $1-\frac{E}{2}=(1-\frac{\eta_Z}{2})+\frac{1}{2}(\eta_Z-\eta_Y)P$ with $P=\Pi_f+\Pi_\text{A}$,
the first part corresponds to \cref{app: eq: V2 cyclic}, while the second one requires the sum
explicitly as
\al{
\Tr\bigg[P\!\!\sum_{\substack{i+j+l=5\\ i,j,l\geq1}}\!\!G^iVG^jVG^l\bigg]
=\!\!\sum_{\substack{i+j+l=5\\ i,j,l\geq1}}\!\!\Tr\big[G^lPG^iVG^jV\big]\,.
\label{app: eq: V2 weighted}
}
This is again of the form \labelcref{app: eq: V2 channels}: $G$ is block diagonal with respect to
$f\oplus P^\parallel a^T$, $\tilde H^\text{(A)}$ and $P^\perp a^T$, and on the first of these it is the
$2\times2$ matrix
\al{
&g=\frac{1}{\Delta}\pmat{\tilde Y_0&-\mu\sqrt{z}\\[1ex] -\mu\sqrt{z}&\tilde L}\,,&
&\pi_f=\pmat{1&0\\[1ex]0&0}\,,
}
in the basis $(f,\,\hat{\mathcal W}^Tf)$ with $\hat{\mathcal W}={\mathcal W}/(\mu\sqrt{z})$.
Therefore, $G^lPG^i$ and $G^j$ are again linear combinations of the operators of \labelcref{app: eq: G channels}, with the off-diagonal one now appearing in a symmetric and an antisymmetric version because $g^l\pi_fg^i$ is not symmetric.
The index traces are those of \cref{app: eq: V traces F,app: eq: V traces A}, supplemented by $\tr[\Pi_{\mathcal W}^-V\Pi_{\mathcal W}^-V]=\tr[\Pi_{\mathcal W}V\Pi_{\mathcal W}V]$ for the antisymmetric one, all its mixed traces vanishing. 
The $z$ integrals are again elementary and define
\al{
\Phi^\eta_{\mathcal F}(w)&=128\,k^6\int_0^\infty\!\!\df z\,z\!\!
\sum_{\substack{i+j+l=5\\ i,j,l\geq1}}\!\!
\frac{\tr\big[G^lPG^iVG^jV\big]_{{\mathcal F}^2}}{{\mathcal F}^2}
=\frac{(45w-1)\arctan\sqrt{w}}{w^{3/2}}+\frac{57+57w-16w^2}{w(1+w)}\,,\nn
\Phi^\eta_{\mathcal A}(w)&=64\,k^4\int_0^\infty\!\!\df z\,z\!\!
\sum_{\substack{i+j+l=5\\ i,j,l\geq1}}\!\!
\frac{\tr\big[G^lPG^iVG^jV\big]_{{\mathcal A}^2}}{{\mathcal A}^2}
=\frac{(7+9w)\arctan\sqrt{w}}{\sqrt{w}}+\frac{25+173w+112w^2}{1+w}\,,
\label{app: eq: V2 eta}
}
the integrands being rational in $z$ with the denominators $\Delta^5$ and
$\tilde L^5\tilde Y_0^3\Delta^4$, so that the complete ${\mathcal O}(V^2)$ contribution reads
\al{
&\p_t Z\bigg|_{V^2}=\Big(1-\frac{\eta_Z}{2}\Big)\frac{\Phi_{\mathcal F}(w)}{64\pi^2}
+\big(\eta_Z-\eta_Y\big)\frac{\Phi^\eta_{\mathcal F}(w)}{512\pi^2}\,,\nn
&\bar m^2\,\p_t Y\bigg|_{V^2}=k^2\bigg[\Big(1-\frac{\eta_Z}{2}\Big)\frac{\Phi_{\mathcal A}(w)}{256\pi^2}
+\big(\eta_Z-\eta_Y\big)\frac{\Phi^\eta_{\mathcal A}(w)}{512\pi^2}\bigg]\,.
\label{app: eq: V2 total}
}

Finally, we collect the remaining second order terms of
$\Tr_6[(P\Gamma^{(2)}_RP+k^2)^{-3}]$. 
To this end, on the ten symmetric modes we split
\al{
&\Gamma^{(2)}_R\Big|_{SS}=M_0+\Gamma^{(1)}+\Delta{\mathbb E}_f\,,&
&\Gamma^{(1)}=\hat x^\rho\,U_\rho(q)+C\,,
\label{app: eq: Gamma1}
}
with $M_0$ the part at $\bar A_\mu{}^{mn}=0$ and $\Gamma^{(1)}$, $\Delta{\mathbb E}_f$ of first and second
order in the background. Writing the first order terms
$-2\Omega_{ff}{}_\mu{}^{mn}\bar A^\mu{}_{mn}-2G^{\mu\rho}_{(1)}\bar A_\mu{}^{mn}\varpi^{(f)}_{\rho mn}$ in \cref{app: eq: GammaR ff} as $\int_x x^\lambda H_i\,W_\lambda{}^{ij\mu}\,\p_\mu H_j$ with
$H_i$ a basis of the ten symmetric modes, one has
\al{
&U_\lambda{}^{ij}=i\,q^\mu\big(W_\lambda{}^{ij\mu}-W_\lambda{}^{ji\mu}\big)\,,&
&C^{ij}=-W_\lambda{}^{ji\lambda}\,,
\label{app: eq: U and C}
}
the endomorphism $C$ arising when $\p_\mu$ acts on $\bar A_\nu{}^{ab}=B_{\nu\rho}{}^{ab}x^\rho$ instead of
on the fluctuation. It is of order $\bar F$ and $\hat x$ free.

The projector $P^{(f)}$ depends on $q$ and therefore does not commute with $\hat x=i\p/\p q$, so the
constrained trace has to be taken with $P^{(f)}$ inserted between all factors. Expanding
$\Tr_6[(\Gamma^{(2)}_R|_{ff}+k^2)^{-3}]$ to second order in the background gives one insertion of
$\Delta{\mathbb E}_f$ with the weight $\sum_{i+j=4}$ and two insertions of $\Gamma^{(1)}$ with the
weight $\sum_{i+j+l=5}$, in both cases with the ${\mathcal W}$ dressed propagators $[G^n]_{ff}$ of
\labelcref{app: eq: G ff powers}. Commuting all $\hat x$ to the right as in the $V=0$ case, only the
terms without a leftover $\hat x$ contribute to $\int_x{\mathcal F}^2$. This leaves four structures:
$\tr[C\dots C\dots]$ with no derivative, $\tr[U\dots C\dots]$ with one $\p/\p q$, $\tr[U\dots U\dots]$
with two, and the part of $\Delta{\mathbb E}_f|_{{\mathcal O}(\bar A^2)}$ in which both factors of $x$ are
differentiated. Subtracting the $\Delta{\mathbb E}_f$ insertion that is already contained in
\labelcref{app: eq: OV result} leaves
\al{
c(w)=-\frac{k^6}{2\pi^2}\int_0^\infty\!\!\df z\,z\;
\frac{\varrho(z,w)-\varrho_{\Delta{\mathbb E}}(z,w)}{{\mathcal F}^2}\,,
\label{app: eq: c integral}
}
where $\varrho$ is the ${\mathcal F}^2$ density of $\Tr_6[(P\Gamma^{(2)}_RP+k^2)^{-3}]$ at second
order in the background, built from the four structures above with the propagators
${\mathcal G}_n=P^{(f)}[G^n]_{ff}P^{(f)}$, and $\varrho_{\Delta{\mathbb E}}$ the same with
$\Delta{\mathbb E}_f$ alone and $\bar A_\mu{}^{mn}$ treated as a constant matrix, that is with the traces
\labelcref{app: eq: H E traces}. The difference is the rational function $N(z,w)/(z\,\Delta^6)$ with
$N$ of degree eight in $z$.

Exactly as for ${\mathcal Q}$ and ${\mathcal Q}_\text{mix}$ the correction splits according to the
weight it carries: with the propagators combined cyclically,
$\sum_j(4-j)[G^{5-j}]_{ff}\dots[G^j]_{ff}$, it is the full trace and carries $1-\eta_Z/2$, while with
them kept apart, $\sum_{i+j+l=5}[G^l]_{ff}[G^i]_{ff}\dots[G^j]_{ff}$, it is the $ff$ block trace and
carries $1-\eta_Y/2$. Writing $c=c_{ff}+c_\text{mix}$ for the latter and the difference, the integrals
give
\al{
&c_{ff}(w)=\frac{1}{512\pi^2}\bigg[\frac{41+155w+120w^2}{1+w}
-\frac{9(1+5w)\arctan\sqrt{w}}{\sqrt{w}}\bigg]
= \vcenter{\hbox{\includegraphics[width=27.6mm]{dia10.pdf}}}\,,\nn
&c_\text{mix}(w)=\frac{1}{1024\pi^2}\bigg[\frac{(33+75w)\arctan\sqrt{w}}{\sqrt{w}}
-\frac{33+98w+53w^2}{(1+w)^2}\bigg]
= \vcenter{\hbox{\includegraphics[width=24.0mm]{dia11.pdf}}}\,,
\label{app: eq: cw}
}
entering the flow as $-(1-\eta_Y/2)c_{ff}-(1-\eta_Z/2)c_\text{mix}$.

\subsection{Full flow equations}
\label{app: sec: full flow}

Collecting the three orders of \labelcref{app: eq: V expansion} in terms of the threshold functions
introduced above,
\al{
\p_t Z&=\Big(1-\frac{\eta_Z}{2}\Big)\bigg[\frac{7}{4\pi^2(1+w)^3}
+\frac{k^6}{4\pi^2}\p_{k^2}^3\big(H+H_E\big)
-\frac{7\,{\mathcal Q}_\text{mix}}{16\pi^2w}-c_\text{mix}
+\frac{\Phi_{\mathcal F}}{64\pi^2}\bigg]+\frac{1}{12\pi^2}\nn
&\quad-\Big(1-\frac{\eta_Y}{2}\Big)\bigg[\frac{7\,{\mathcal Q}}{16\pi^2w}+c_{ff}\bigg]
+\big(\eta_Z-\eta_Y\big)\bigg[\frac{k^6}{8\pi^2}\p_{k^2}^2\frac{J+J_E}{k^2}
+\frac{\Phi^\eta_{\mathcal F}}{512\pi^2}\bigg]\,,\\[1ex]
\bar m^2\,\p_t Y&=\Big(1-\frac{\eta_Z}{2}\Big)\bigg[\frac{k^6}{8\pi^2}\p_{k^2}^3\Lambda
-\frac{3k^2{\mathcal Q}_\text{mix}}{16\pi^2}+\frac{k^2\Phi_{\mathcal A}}{256\pi^2}\bigg]
-\Big(1-\frac{\eta_Y}{2}\Big)\frac{3k^2}{16\pi^2}\big(1+{\mathcal Q}\big)\nn
&\quad+\big(\eta_Z-\eta_Y\big)\bigg[\frac{k^6}{16\pi^2}\p_{k^2}^2\hat J
+\frac{k^2\Phi^\eta_{\mathcal A}}{512\pi^2}\bigg]\,,
\label{app: eq: full flow}
}
where the threshold functions are, with $T(w)=\arctan\sqrt{w}/\sqrt{w}$,
\al{
&H=\frac{1}{64}\bigg[\Big(1+\frac{8}{w}\Big)\ln(1+w)-9\,T+1\bigg]\,,&
&H_E=\frac{3}{8}\Big[T-\ln(1+w)-1\Big]\,,\nn
&J=\frac{1}{64}\bigg[\frac{13}{w}\ln(1+w)-\Big(4-\frac{24}{w}\Big)T-1-\frac{24}{w}\bigg]\,,&
&J_E=\frac{3}{8}\Big[1-T\Big]\,,\nn
&\hat J=\frac{1+w}{4}\bigg[\frac{\ln(1+w)}{w}-T\bigg]\,,&
&\Lambda=\frac{k^2(1+w)}{2}\Big[1-T\Big]\,,\nn
&{\mathcal Q}=\frac{7+8w}{16}+\frac{1+3w}{16}\,T\,,&
&{\mathcal Q}_\text{mix}=\frac{1+3w}{16(1+w)}+\frac{3w-1}{16}\,T\,,\nn
&c_{ff}=\frac{1}{512\pi^2}\bigg[\frac{41+155w+120w^2}{1+w}-9(1+5w)\,T\bigg]\,,&
&c_\text{mix}=\frac{1}{1024\pi^2}\bigg[(33+75w)\,T-\frac{33+98w+53w^2}{(1+w)^2}\bigg]\,,\nn
&\Phi_{\mathcal F}=9\,T+\frac{28+39w+15w^2-4w^3}{w(1+w)^2}\,,&
&\Phi_{\mathcal A}=3(1+17w)\,T+\frac{29+304w+327w^2+112w^3}{(1+w)^2}\,,\nn
&\Phi^\eta_{\mathcal F}=\frac{45w-1}{w}\,T+\frac{57+57w-16w^2}{w(1+w)}\,,&
&\Phi^\eta_{\mathcal A}=(7+9w)\,T+\frac{25+173w+112w^2}{1+w}\,.
\label{app: eq: threshold summary}
}
Inserting the closed forms and collecting the three weights $1-\eta_Z/2$, $1-\eta_Y/2$ and $\eta_Z-\eta_Y$ gives
\cref{eq:flowZ,eq:flowY} of the main text with the threshold functions \labelcref{eq: threshold functions},
\al{
&{\mathcal I}_Z=\frac{7}{4\pi^2(1+w)^3}+\frac{k^6}{4\pi^2}\p_{k^2}^3\big(H+H_E\big)
-\frac{7\,{\mathcal Q}_\text{mix}}{16\pi^2w}-c_\text{mix}+\frac{\Phi_{\mathcal F}}{64\pi^2}\,,\\
&{\mathcal I}_m=-\frac{7\,{\mathcal Q}}{16\pi^2w}-c_{ff}\,,\\
&{\mathcal I}_\eta=\frac{k^6}{8\pi^2}\p_{k^2}^2\frac{J+J_E}{k^2}+\frac{\Phi^\eta_{\mathcal F}}{512\pi^2}
\,,\\
&{\mathcal J}_Z=\frac{k^4}{8\pi^2}\p_{k^2}^3\Lambda-\frac{3{\mathcal Q}_\text{mix}}{16\pi^2}
+\frac{\Phi_{\mathcal A}}{256\pi^2}\,,\\
&{\mathcal J}_m=-\frac{3}{16\pi^2}\big(1+{\mathcal Q}\big)\,,\\
&{\mathcal J}_\eta=\frac{k^4}{16\pi^2}\p_{k^2}^2\hat J+\frac{\Phi^\eta_{\mathcal A}}{512\pi^2}\,.
\label{app: eq: I and J}
}
Note that the measure term $1/(12\pi^2)$ is the only contribution without an $\eta$ weight. 

The second of \labelcref{app: eq: full flow} is $\bar m^2\,\p_t Y=Bk^2$ with $B$ of
\cref{eq:Bterm}. Dividing by the field value, $\bar m^2=Zwk^2/Y$, gives the flow of the second
coupling of the truncation \labelcref{app: eq: GammaFU tilde} at fixed $\tilde e_\mu{}^m$,
\al{
&\p_t Y=\frac{Bk^2}{\bar m^2}=\frac{Y}{Zw}\,B\,,&
&\eta_Y=-\frac{B}{Zw}=-\frac{g^2B}{w}\,,
\label{app: eq: flowY}
}
where we used $w=Y\bar m^2/(Zk^2)$ of \cref{app: eq: mu2 def}. This holds for arbitrary $\bar m$, since
the projection \labelcref{app: eq: projections} divides out the field value. Together with the
first of \labelcref{app: eq: full flow} these are \cref{eq:flowZ,eq:flowY} of the main text.

\section{Another way to extract the flow equation for \texorpdfstring{$Y$}{Y}}
\label{app: sec: m2 from H}

Instead of \cref{app: eq: projections} one may set $\bar A_\mu{}^{mn}=0$ and read $Y$ off the
kinetic term \labelcref{eq: GammaU A0} of the vector fields, using \cref{eq: ptm2 from H}. As in
\cref{app: eq: projection m2} we quote the result as $\bar m^2\,\p_t Y$. This requires an inhomogeneous
background, since the background \labelcref{app: eq: tilde split} is constant at
$\tilde H_{\mu\nu}=0$ and the spin connection then vanishes. 
We therefore replace the flat background vierbein by
\al{
\tilde e_\mu{}^m=\bar m\,\delta_\mu^m+\frac{1}{2}\bar{\tilde H}_{\mu\nu}\delta^{m\nu}\,,
\label{app: eq: bg vierbein H}
}
with a background fluctuation $\bar{\tilde H}_{\mu\nu}$ carrying the dimension of mass, as in
\cref{app: eq: tilde split}.
The spin connection is linear in $\p\bar{\tilde H}/\bar m$ and
\al{
&\Gamma_U\bigg|_{\bar A=0}^{\bar{\tilde H}^\text{(A)}}=\frac{Y}{16}\int_x
\p_\mu \bar{\tilde H}^\text{(A)}_{\nu\rho}\,\p^\mu \bar{\tilde H}^{\text{(A)}\nu\rho}\,,&
&\Gamma_U\bigg|_{\bar A=0}^{\bar f}=\frac{Y}{8}\int_x\p_\mu \bar f_{\nu\rho}\,\p^\mu \bar f^{\nu\rho}\,,
\label{app: eq: GammaU H expansion}
}
up to terms of third order in $\bar{\tilde H}$. The flow of $Y$ follows from the $p^2$ part of the second
order of the flow in this background, \cref{eq: ptm2 from H}.

The second of \labelcref{app: eq: GammaU H expansion} is not suitable for the projection within the current truncation scheme. 
The action \labelcref{eq: starting effective action tilde} yields $\bar \omega_\mu{}^{mn}\bar\omega^\mu{}_{mn}$.
However, at quadratic order the spin connection admits two other contractions, which
correspond to the second and third invariant in \cref{app: eq: U invariants},
\al{
&\big(\bar\omega^\nu{}_{\nu\rho}\big)^2\,,&
&\bar\omega_{\mu\nu\rho}\bar\omega^{\nu\mu\rho}\,.
\label{app: eq: omega invariants}
}
On a transverse $\bar f_{\mu\nu}$ these three different terms contain the same tensorial structure of \cref{app: eq: GammaU H expansion}, so that the coefficient of
$\p_\mu \bar f_{\nu\rho}\p^\mu \bar f^{\nu\rho}$ measures a combination of them. Moreover the metric depends
on $\bar f_{\mu\nu}$ already at first order, so that a curvature term induced by the flow contributes at
the same order $p^2\bar f^2$ and differs only in the trace of $\bar f$.
On the other hand, for $\bar{\tilde H}^\text{(A)}_{\mu\nu}$ these issues do not happen: for transverse
$\bar{\tilde H}^\text{(A)}$ the two terms in \cref{app: eq: omega invariants} vanish,
and the background metric contains $\bar{\tilde H}^\text{(A)}$ only quadratically, so that an induced curvature term
is a total derivative at this order. We therefore use a transverse $\bar{\tilde H}^\text{(A)}_{\mu\nu}$.

Both \cref{app: eq: projections} and \labelcref{app: eq: bg vierbein H} are projections on the
background, and they measure the same coefficient because $\Gamma_U$ depends on $\bar e_\mu{}^m$ and
$\bar A_\mu{}^{mn}$ only through $\omega_\mu{}^{mn}+\bar A_\mu{}^{mn}$. 
A local background $SO(4)$ rotation with $\epsilon^{mn}=\frac{1}{2\bar m}\bar{\tilde H}^{\text{(A)}mn}$ maps the background
$(\bar{\tilde H}^\text{(A)},\bar A=0)$ to $(0,\bar A_\mu=\p_\mu\epsilon)$, for which
\al{
{\mathcal A}^2=\p_\mu\epsilon^{mn}\p^\mu\epsilon_{mn}
=\frac{1}{4\bar m^2}\,\p_\mu \bar{\tilde H}^\text{(A)}_{\nu\rho}\,\p^\mu \bar{\tilde H}^{\text{(A)}\nu\rho}\,,
\label{app: eq: A2 vs omega2}
}
consistent with \cref{app: eq: GammaU H expansion}. 
The two backgrounds are gauge equivalent and give the same $Y$ in the exact theory. Comparing the
flows obtained from them would test the background $SO(4)$ covariance of the truncation, since the
cutoff and the mode decomposition are defined with respect to the background. This requires the
Hessian around a nonflat vierbein, where $\varpi$ and $\Omega$ no longer vanish, and is not carried
out here.

What can be done with the present Hessian is to compare the coefficient of $\int_x{\mathcal A}^2$ on
two configurations with flat vierbein. The gauge equivalent partner of
\labelcref{app: eq: bg vierbein H}, $\bar A_\mu=\p_\mu\epsilon$, still satisfies
\cref{app: eq: flat BG}. In the linearized form $\bar A_\nu{}^{ab}=B_{\nu\rho}{}^{ab}x^\rho$ it has
$B$ symmetric in $(\nu\rho)$, so that $\bar F_{\mu\nu}{}^{ab}={\mathcal O}(\bar A^2)$ while
${\mathcal A}^2\neq0$, whereas \cref{eq: background used} has $B$ antisymmetric and
$\bar F_{\mu\nu}{}^{ab}=2B_{\nu\mu}{}^{ab}$. These two are not gauge equivalent, since ${\mathcal F}^2$
is gauge invariant. At order $V$ the two give the same answer.
\Cref{app: eq: E A2} is built from ${\mathcal A}^2$
and ${\mathcal A}_{\mu\rho}$ alone, so that the traces are of the form
$\alpha\,{\mathcal A}^\mu{}_\mu+\beta\,P^{\mu\nu}{\mathcal A}_{\mu\nu}$, and under the momentum
integral $q_\mu q_\nu\to\frac{z}{4}\delta_{\mu\nu}$ leaves only ${\mathcal A}^\mu{}_\mu={\mathcal A}^2$.
\Cref{app: eq: H E traces} is therefore independent of the tensor structure of
${\mathcal A}_{\mu\rho}$, and ${\mathcal Q}$, ${\mathcal Q}_\text{mix}$ of
\labelcref{app: eq: calQ,app: eq: calQZ} contain no background at all, so that
\cref{app: eq: OV result} holds unchanged,
\al{
\bar m^2\,\p_t Y\bigg|_{{\mathcal O}(V)}=-\frac{3\,k^2}{16\pi^2}
\bigg[\Big(1-\frac{\eta_Y}{2}\Big)\big(1+{\mathcal Q}\big)
+\Big(1-\frac{\eta_Z}{2}\Big){\mathcal Q}_\text{mix}\bigg]\,.
}
In particular ${\mathcal J}_m$ is the same for both, and so is the $w\to0$ value
$-\frac{9k^2}{32\pi^2}\big(1-\eta_Y/2\big)$.

The traces have been evaluated on the gauge equivalent background of
\labelcref{app: eq: A2 vs omega2}. In the linearized form it reads
\al{
&\bar A_\nu{}^{ab}=c^{ab}\,x_\nu\,,& &c^{ac}c^{bc}=\delta^{ab}\,,
\label{app: eq: Bsym}
}
with $c^{ab}$ antisymmetric as an element of $so(4)$. This is
$B_{\nu\rho}{}^{ab}=\delta_{\nu\rho}c^{ab}$, which is symmetric in $(\nu\rho)$, so that
$\bar F_{\mu\nu}{}^{ab}={\mathcal O}(\bar A^2)$, while pairs of $\bar A$'s may again be averaged over the
direction of $x$, ${\mathcal A}_{\mu\rho}\to\frac{1}{4}{\mathcal A}^2\delta_{\mu\rho}$, as for
\labelcref{eq: background used}. With
\al{
&I_1=B_{\mu\rho}{}^{ab}B^{\mu\rho}{}_{ab}\,,&
&I_2=B_{\mu\rho}{}^{ab}B^{\rho\mu}{}_{ab}\,,&
&s=\frac{I_2}{I_1}\,,
\label{app: eq: s def}
}
every index trace is exactly linear in $s$, with $s=-1$ for \labelcref{eq: background used} and
$s=+1$ for \labelcref{app: eq: Bsym}. In units of ${\mathcal A}^2$ the traces
\labelcref{app: eq: V traces A} become
\al{
&T_{f\text{A}}=\frac{z}{16}\big(9+5s\big)\,,&
&T_\text{AA}=\frac{z}{2}\,,&
&T_{f\parallel}=\frac{7}{8}\mu^2\,,&
&T_{f\perp}=\frac{7}{4}\mu^2\,,\nn
&T_{\text{A}\parallel}=\frac{\mu^2}{16}\big(7+s\big)\,,&
&T_{\text{A}\perp}=\frac{\mu^2}{16}\big(17-s\big)\,,&
&T_{\text{A}{\mathcal W}}=-\frac{\mu^2z}{8}\big(5+3s\big)\,,&
&T_{{\mathcal W}{\mathcal W}}=\frac{\mu^4z}{16}\big(15s-13\big)\,,
\label{app: eq: V traces s}
}
and the angular averages entering \cref{app: eq: Trln S A2} are
\al{
&\big\langle\tr_a\big[\delta_2P^\parallel\big]\big\rangle
=\frac{1}{L}\big\langle\tr_a\big[\delta_1^2P^\parallel\big]\big\rangle=\frac{{\mathcal A}^2}{2}\,,&
&\big\langle\tr_a\big[\delta_1P^\parallel\delta_1P^\parallel\big]\big\rangle
=c_3\,{\mathcal A}^2\,,& &c_3=\frac{5}{64}\big(1+s\big)\,.
\label{app: eq: c3}
}
The first two are independent of $s$, so that the order $V$ result
\labelcref{app: eq: OV result} and hence ${\mathcal J}_m$ are the same for both backgrounds.
The $S_1S_1$ term of \cref{app: eq: S expansion}, which drops for
\labelcref{eq: background used}, now survives and gives
\al{
&\Lambda=\frac{k^2(1+w)}{2}\big(1-T\big)+\frac{c_3k^2}{4}\Big[3-3T-\ln(1+w)\Big]\,,\nn
&\hat J=\frac{1+w}{4}\bigg[\frac{\ln(1+w)}{w}-T\bigg]
+\frac{c_3}{4}\bigg[1-3T+\frac{2\ln(1+w)}{w}\bigg]\,,
\label{app: eq: Lambda s}
}
while \labelcref{app: eq: V traces s} replaces the threshold functions
\labelcref{app: eq: V2 thresholds,app: eq: V2 eta} for $s=+1$ by
\al{
\Phi_{\mathcal A}&=\frac{492+3877w+7387w^2+5507w^3+1505w^4}{8(1+w)^3}
+\frac{84+699w+225w^2}{8}\,T\,,\nn
\Phi^\eta_{\mathcal A}&=\frac{376+2243w+3132w^2+1265w^3}{8(1+w)^2}
+\frac{200+309w+225w^2}{8}\,T\,.
\label{app: eq: PhiA sym}
}
For $w\to0$ both tend to $72$ instead of $32$, and the contributions of $\Lambda$ and $\hat J$
drop out. One then finds ${\mathcal J}_Z=-{\mathcal J}_m=9/(32\pi^2)$ and
${\mathcal J}_\eta={\mathcal J}_Z/2$, so that
\al{
\bar m^2\,\p_t Y\bigg|_{w\to0}^{s=+1}=0
}
identically in $\eta_Z$ and $\eta_Y$, instead of
$-\frac{5k^2}{32\pi^2}\big(1-\eta_Y/2\big)$.

The $s$ dependence reflects a degeneracy of invariants. The vierbein term of
\cref{eq: starting effective action tilde} is built from $\tilde U_\mu{}^{mn}$, which carries one spacetime
index and an antisymmetric pair of frame indices. With this index structure there are exactly three
independent invariants quadratic in $\tilde U$,
\al{
&\tilde U^{\mu mn}\tilde U_{\mu mn}\,,& &\tilde U^{\mu mn}\tilde U_{m\mu n}\,,&
&\tilde U^{\mu}{}_{\mu n}\tilde U^{\nu}{}_{\nu}{}^{n}\,,
\label{app: eq: U invariants}
}
of which the truncation contains only the first. For $\bar A_\mu{}^{mn}=0$ the last two reduce to the
two contractions \labelcref{app: eq: omega invariants} of the spin connection. On the flat
background vierbein all three reduce to
quadratic forms in $\bar A_\mu{}^{mn}$, and a single configuration cannot separate them. The coefficient
of $\int_x{\mathcal A}^2$ is therefore a fixed linear combination of their flows rather than the flow
of $Y$ alone, and the combination is selected by the background. With
${\mathcal F}^2=2I_1\big(1-s\big)$ and ${\mathcal A}^2=\frac{r^2}{4}I_1$, the two configurations used
here are the purely antisymmetric $B$, which carries no pure gauge part, and the purely symmetric
one, which carries no field strength. The traces sensitive to the degeneracy are those involving
$\tilde H^\text{(A)}$ and those involving ${\mathcal W}$ and $P^\parallel$, whereas
$T_{f\parallel}+T_{f\perp}$ and $T_{\text{A}\parallel}+T_{\text{A}\perp}$, where the projectors add
up to the unit operator, are independent of $s$. The situation is the same as for
$R_{\mu\nu\rho\sigma}^2$, $R_{\mu\nu}^2$ and $R^2$, which all reduce to $R^2$ on a maximally
symmetric background.

This is not a violation of gauge invariance. The only objects that are not manifestly covariant are
${\mathcal W}$ and $P^\parallel$, which carry no background field and use the flat transversality
$q^\mu a^T_\mu{}^{mn}=0$ in place of $\bar D^\mu a^T_\mu{}^{mn}=0$. That error is of order $\bar A$ and
cannot enter the terms quadratic in $V$; it is confined to the $V=0$ part, where it stays below one
percent of ${\mathcal J}_Z$ and ${\mathcal J}_\eta$ and vanishes for $w\to0$.

Collecting, the flow for either background reads
\al{
\bar m^2\,\p_t Y=k^2\bigg[\Big(1-\frac{\eta_Z}{2}\Big){\mathcal J}_Z
+\Big(1-\frac{\eta_Y}{2}\Big){\mathcal J}_m+\big(\eta_Z-\eta_Y\big){\mathcal J}_\eta\bigg]\,,
\label{app: eq: ptm2 s}
}
where the dependence on the background is linear in $s$. The function ${\mathcal J}_m$ of
\cref{eq: threshold functions} is unchanged, while
\al{
&{\mathcal J}_Z={\mathcal J}_Z\bigg|_{s=-1}+\frac{1+s}{2}\,\Delta{\mathcal J}_Z\,,&
&{\mathcal J}_\eta={\mathcal J}_\eta\bigg|_{s=-1}+\frac{1+s}{2}\,\Delta{\mathcal J}_\eta\,,
}
with the first terms given by \cref{eq: threshold functions} and
\al{
\Delta{\mathcal J}_Z&=\frac{1}{8192\pi^2}
\bigg[\frac{995+4732w+9281w^2+7940w^3+2436w^4}{(1+w)^3}
+3\big(95+388w+300w^2\big)T(w)\bigg]\,,\nn
\Delta{\mathcal J}_\eta&=\frac{1}{8192\pi^2}
\bigg[\frac{337+1293w+1704w^2+738w^3}{(1+w)^2}
+3\big(101+158w+150w^2\big)T(w)\bigg]\,.
\label{app: eq: DeltaJ}
}
For $w\to0$ these tend to $5/(32\pi^2)$ and $5/(64\pi^2)$, which turns
${\mathcal J}_Z=1/(8\pi^2)$ and ${\mathcal J}_\eta=1/(16\pi^2)$ into $9/(32\pi^2)$ and
$9/(64\pi^2)$. The flow of $Y$ follows as in
\cref{app: eq: flowY}, with $B$ built from these threshold functions.

\section{Induced term linear in $F$}
\label{app: sec: EH}

The truncation \labelcref{eq: starting effective action tilde} contains no term linear in the field
strength
\al{
\Gamma_\text{linear}=-\frac{M^2}{2\bar m^2}\int_x\tilde e\;\tilde e^{\mu}{}_m\tilde e^{\nu}{}_n\,\tilde F_{\mu\nu}{}^{mn}\,.
\label{app: eq: EH term}
}
Such a term does not exist in ordinary Yang-Mills theories.
Within the present setup \labelcref{eq: starting effective action tilde}, nonetheless, the flow generates \cref{app: eq: EH term}.

To derive the flow equation for $M^2$, we set $\tilde e_\mu{}^m=\bar m\,\delta_\mu^m$.
\Cref{app: eq: EH term} reduces to
\al{
\Gamma_\text{linear}\bigg|_{\tilde e_\mu{}^m=\bar m\delta_\mu^m}=-\frac{M^2}{2}\int_x{\mathcal R}\,,
}
with ${\mathcal R}=\bar F_{\mu\nu}{}^{\mu\nu}$. At the order ${\mathcal B}$, that is at first order in the
background, this is the only invariant, so that $\p_tM^2$ is read off from
\al{
&\p_t M^2=-2\,\frac{\delta}{\delta{\mathcal R}}\Big(\p_t\Gamma_k\Big)\,,
\label{app: eq: EH projection}
}
where ${\mathcal R}=\bar F_{\mu\nu}{}^{\mu\nu}=12\bar F$ follows from \cref{eq: background used} in
\Cref{app: sec: bg gauge field}.

Only terms without a leftover $\hat x$ contribute, since $\int_x x^\rho=0$. 
In the $SO(4)$ sector, \cref{app: eq: master} gives $-\tr[\Delta{\mathbb E}_a]/(k^2+\mu^2)^2$, which vanishes because
$\Delta{\mathbb E}_a$ is traceless, and the measure \labelcref{app: eq: measure} carries no term linear in $\bar F$. 
The Einstein--Hilbert term is therefore generated by the vierbein sector alone, as it must be since \cref{app: eq: EH term} needs the vierbein. 
Four index traces enter, all proportional to ${\mathcal R}$ and independent of the direction of $q$,
\al{
&\tr_6\big[P^{(f)}CP^{(f)}\big]={\mathcal R}\,,&
&\tr_6\big[C_\text{A}\big]=-\frac{3}{2}\,{\mathcal R}\,,\nn
&2\,{\rm Re}\,\tr\big[{\mathcal W}^TV^{(F)}_{fa}\big]=\frac{3}{2}\,z\,{\mathcal R}\,,&
&\tr_a\big[\Delta{\mathbb E}_aP^\parallel\big]=\frac{1}{2}\,{\mathcal R}\,,
\label{app: eq: EH traces}
}
where $C$ is the endomorphism \labelcref{app: eq: U and C} and $C_\text{A}$ its counterpart in the
$\tilde H^\text{(A)}$ block, obtained from $-8\,\Omega_\text{AA}{}_\mu{}^{mn}\bar A^\mu{}_{mn}$ in the same way.
The first three enter through the ${\mathcal O}(V)$ term \labelcref{app: eq: OV start}, the first two
with the propagator structures ${\mathcal Q}$, ${\mathcal Q}_\text{mix}$ and $3\tilde L^{-4}$ in 
\Cref{app: sec: full result} and the third through the off-diagonal entry $[G^n]_{a^Tf}$. 
The fourth enters already at $V=0$, through the term of $\Tr_f\ln S$ and $\Tr_fS^{-1}$ linear in
$\Delta{\mathbb E}_a$,
\al{
&\Tr_f\ln S\bigg|_{{\mathcal O}(\bar F)}=\frac{1}{16\pi^2}\bigg(\int_x{\mathcal R}\bigg)
\int_0^\infty\!\!\df z\,z\;\frac{\mu^2z}{2\,\Delta\,\tilde Y_0}\,,\nn
&\Tr_fS^{-1}\bigg|_{{\mathcal O}(\bar F)}=-\frac{1}{16\pi^2}\bigg(\int_x{\mathcal R}\bigg)
\int_0^\infty\!\!\df z\,z\;\frac{\mu^2z}{2\,\Delta^2}
=\frac{1}{64\pi^2}\bigg(\int_x{\mathcal R}\bigg)\Big[1-(1+w)\,T(w)\Big]\,.
}
The first integral is logarithmically divergent, only its $k^2$ derivatives being finite. What enters
\labelcref{app: eq: V0 assembled} is
\al{
&\frac{k^6}{2}\p_{k^2}^3\,\Tr_f\ln S\bigg|_{{\mathcal O}(\bar F)}=-\frac{1}{512\pi^2}
\bigg(\int_x{\mathcal R}\bigg)\bigg[3w\,T(w)+\frac{w(7w+13)}{(1+w)^2}\bigg]\,,\nn
&\frac{k^6}{4}\p_{k^2}^2\,\Tr_fS^{-1}\bigg|_{{\mathcal O}(\bar F)}=-\frac{1}{1024\pi^2}
\bigg(\int_x{\mathcal R}\bigg)\bigg[(3w-1)\,T(w)+\frac{3w+1}{1+w}\bigg]\,.
}
Collecting the two weights and doing the $z$ integrals,
\al{
\p_t M^2&=\frac{k^2}{256\pi^2}\bigg\{\Big(1-\frac{\eta_Z}{2}\Big)
\bigg[\frac{3(2w-3)\arctan\sqrt{w}}{\sqrt{w}}
+\frac{16w^3+2w^2-55w-47}{(1+w)^2}\bigg]\nn
&\qquad\qquad+\big(\eta_Z-\eta_Y\big)\bigg[\frac{8w^2-6w-15}{1+w}
-\frac{\arctan\sqrt{w}}{\sqrt{w}}\bigg]\bigg\}\nn
&= \vcenter{\hbox{\includegraphics[width=20.8mm]{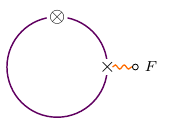}}}
+ \vcenter{\hbox{\includegraphics[width=20.8mm]{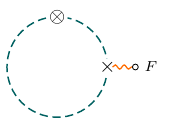}}}
+ \vcenter{\hbox{\includegraphics[width=19.3mm]{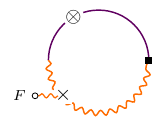}}}
+ \vcenter{\hbox{\includegraphics[width=19.3mm]{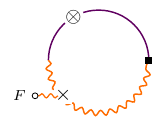}}}\,.
\label{app: eq: EH flow}
}
For $w\to 0$ and $w\to \infty$, it becomes
\al{
&\p_t M^2\ \xrightarrow{\ w\to0\ }\ -\frac{k^2}{32\pi^2}
\bigg[7\Big(1-\frac{\eta_Z}{2}\Big)+2\big(\eta_Z-\eta_Y\big)\bigg]\,,&
&\p_t M^2\ \xrightarrow{\ w\to\infty\ }\ \frac{k^2w}{32\pi^2}
\bigg[2\Big(1-\frac{\eta_Z}{2}\Big)+\big(\eta_Z-\eta_Y\big)\bigg]\,,
}
respectively.
For $w\lesssim2.01$ one has $\p_tM^2<0$, so that $M^2$ grows towards the infrared: a Planck mass is
induced by the fluctuations~\cite{Sakharov:1967pk,Adler:1982ri,Zee:1978wi,Visser:2002ew}. Since the flow drives $w$ to zero, this is the relevant regime, and
$\p_tM^2\to-7k^2/(32\pi^2)$ there. The truncation \labelcref{eq: starting effective action tilde} does not
feed $M^2$ back into $\p_tZ$ and $\p_tm^2$; that would require enlarging it by
\labelcref{app: eq: EH term}.

\section{Plots of threshold functions}
\label{sec:Plots of threshold functions}

\begin{figure}
\centering
\includegraphics[width=0.45\textwidth]{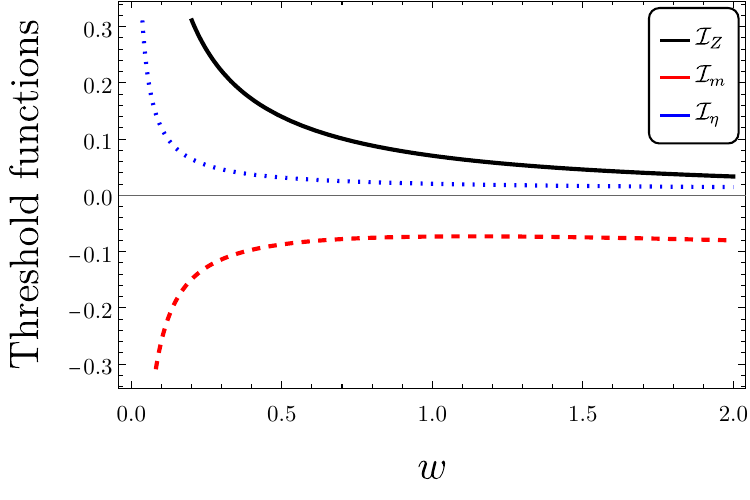}
\hspace{5ex}
\includegraphics[width=0.45\textwidth]{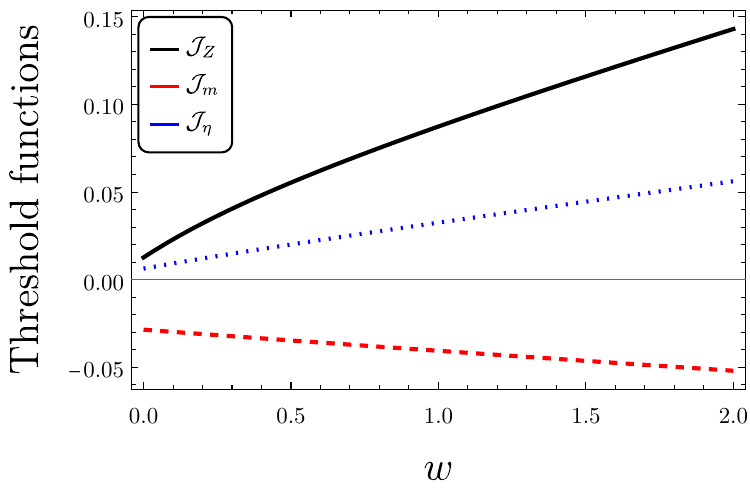}
\caption{
Plots of the threshold functions \labelcref{eq: threshold functions} as functions of $w$.
}
\label{fig:thresholds}
\end{figure}

We display the threshold functions \labelcref{eq: threshold functions} as functions of $w$ in \Cref{fig:thresholds}.

\end{appendix}

\bibliographystyle{JHEP} 
\bibliography{refs}
\end{document}